%% file: paper.tex
\RequirePackage[hidelinks=true,colorlinks=true,linkcolor=teal, citecolor=blue, bookmarks=true,breaklinks=true]{hyperref}
\documentclass[]{agujournal2019}
\usepackage{lineno}
\usepackage[inline]{trackchanges} 

\usepackage{moreverb}
\usepackage{graphicx,overpic,natbib}
\usepackage{bm,url,color,colortbl,xcolor,soul}
\usepackage{multirow}
\usepackage{booktabs} 
\usepackage{float}
\usepackage{wrapfig}
\usepackage{amsmath}
\usepackage{amssymb}

\usepackage{xr}
\ifdefined\DeclareUnicodeCharacter\DeclareUnicodeCharacter{2212}{-}\fi 
\usepackage{pifont}
\newcommand{\xmark}{\ding{55}}
\usepackage{cprotect}
\usepackage[capitalize,nameinlink]{cleveref}
\usepackage{enumitem}
\newcommand\BibTeX{{\rmfamily B\kern-.05em \textsc{i\kern-.025em b}\kern-.08em
T\kern-.1667em\lower.7ex\hbox{E}\kern-.125emX}}
\newcommand{\Fig}[1]{Figure~\ref{#1}}
\newcommand{\Tab}[1]{Table~\ref{#1}}

\newcommand{\EQ}{\begin{equation}}
\newcommand{\EN}{\end{equation}}

\newcommand{\nccn}{$N_{\rm CCN}$\,}
\newcommand{\ngccn}{$N_{\rm GCCN}$\,}
\newcommand{\wls}{$w_{\text{LS}}$\,}

\usepackage{listings}

\graphicspath{{./fig/}{./png/}}

\bibpunct{(}{)}{;}{a}{}{,}

\draftfalse

\journalname{JGR: Atmospheres}

\begin{document}

\title{
Impact of giant CCN on warm rain formation in marine shallow cumuli suppressed by counteracting processes
}
\input{authors.tex}
\correspondingauthor{Xiang-Yu Li}{xiangyu.li@pnnl.gov}
\correspondingauthor{Hailong Wang}{hailong.wang@pnnl.gov}

 \begin{keypoints}
 \item LES with Lagrangian microphysics successfully reproduce observed droplet size distributions in marine shallow cumuli.
\item GCCN do not accelerate warm-rain formation in shallow cumulus and can slightly slow growth of large raindrops due to rapid water uptake.
\item  Large-scale vertical velocity is the primary driver for vertical development  of shallow cumuli.
 \end{keypoints}

\begin{abstract}
Shallow cumuli are challenging to represent in atmospheric models due to their small spatial scales, and key drivers of warm rain formation and aerosol-cloud interactions (ACI) in those clouds are not fully understood. 
This study examines warm rain formation and ACI across scales in summertime precipitating shallow cumuli observed during the Aerosol Cloud meTeorology Interactions oVer the western ATlantic Experiment (ACTIVATE). The evolution of droplet size distributions and initiation and intensification of rain under different aerosol conditions are investigated using large-eddy simulations with Lagrangian microphysics, which represents details of aerosol-cloud interaction more explicitly than traditional Eulerian bulk and bin microphysics and reduces direct numerical diffusion in particle/mass space. The observed cloud properties, especially the drop size distributions at multiple levels, are also used to evaluate the simulations.
The effects of giant cloud condensation nuclei (GCCN) and aerosol concentration on rain formation are analyzed. The results suggest that GCCN do not significantly enhance rain formation, likely due to their shorter in-cloud exposure time in shallow cumulus. However, a slight slowdown in large raindrop growth is observed, likely due to the faster wet growth of GCCN, contrary to the common belief that GCCN accelerate warm rain formation. In addition, large-scale vertical velocity and background aerosol concentration are shown to have a dominant influence on the vertical development of precipitating marine shallow cumuli.   
\end{abstract}

\section*{Plain Language Summary}
Shallow cumulus clouds over the marine boundary layer are key to weather and climate, yet their small size and rapid evolution make them difficult to represent in models. We investigate how “warm rain” (rain formed without ice) begins and intensifies in these clouds, and how aerosols modulate that process. Using observations from the ACTIVATE field campaign over the western Atlantic, we constrain and evaluate high‑resolution large‑eddy simulations coupled to Lagrangian microphysics, which explicitly track droplet growth and collisions and reproduce observed droplet size distributions at multiple heights. We test the influence of giant cloud condensation nuclei (GCCN)—very large aerosol particles often thought to accelerate warm‑rain formation. In precipitating shallow cumuli, GCCN do not substantially enhance rain initiation. Their short residence time within these clouds and rapid uptake of water lead to a slight slowdown in the growth of the largest raindrops, counter to common expectations. Instead, the dominant controls on cloud vertical development and precipitation are the large‑scale upward motion (vertical velocity) and the background aerosol concentration. These results clarify the microphysical and dynamical pathways to warm rain in marine shallow cumulus and provide guidance for improving their representation in weather and climate models.

\section{Introduction}

Marine precipitating shallow cumulus clouds represent a critical component of
the global climate system, influencing radiative forcing and hydrological cycles and contributing
significantly to global precipitation patterns \citep{wood_stratocumulus_2012}. Understanding the
mechanisms governing their development and precipitation efficiency remains
fundamental to improving climate model predictions and reducing uncertainties
in future climate projections \citep{vial_interpretation_2013,mulmenstadt2020reducing,stier2024multifaceted}.
The formation and evolution of marine precipitating shallow cumuli are governed
by complex interactions between boundary layer thermodynamics, cloud
microphysical processes, and large-scale atmospheric dynamics
\citep{stevens_atmospheric_2005}. Among these controlling factors,
large-scale vertical velocity (\wls)---encompassing both synoptic-scale subsidence and
mesoscale ascent patterns---has emerged as a primary driver of cumulus
development, organization, and precipitation efficiency
\citep{back_geographic_2006, zuidema_trade_2012}. 

Recent observational campaigns, including the Rain in Cumulus over the Ocean
(RICO) experiment (Atlantic Ocean off the Caribbean islands of Antigua and Barbuda, from 15
November 2004 to 24 January 2005) \citep{rauber_rain_2007} and the Barbados Cloud Observatory studies, have provided
more insights into the relationship between large-scale forcing and
shallow cumulus properties \citep{stevens_barbados_2016}. Previous studies have
revealed that variations in large-scale vertical velocity on the order of
1--10~cm~s$^{-1}$ can dramatically alter cloud liquid water path, droplet size
distributions, and precipitation rates \citep{wang_large-eddy_2008}. Furthermore, large-scale ascent motions have been shown to
promote deeper cloud development, enhanced collision-coalescence processes, and
increased precipitation efficiency compared to subsidence-dominated
environments \citep{chandrakar_are_2024}. 
The precise mechanisms and
quantitative impact of \wls on the transition to precipitating
shallow convection remain an active area of research. 

The coupling between large-scale vertical motion and cloud microphysical
processes operates through multiple pathways. Enhanced large-scale ascent or reduced large-scale subsidence
increases boundary layer moisture content and reduces the strength of capping
inversions, facilitating deeper convective development and prolonged cloud
lifetimes. Simultaneously, the resulting liquid water path (LWP) influences
collision-coalescence rates and a possible transition from non-precipitating to
precipitating clouds \citep{Wang2009ModelingCells, wood_stratocumulus_2012, Chandrakar2022EvolutionMicrophysics}. These interactions are
further complicated by aerosol-cloud interactions, which can either suppress or
enhance precipitation depending on the background aerosol loading and large-scale
environmental conditions.

The impact of giant cloud condensation nuclei (GCCN) on rapid warm rain onset in
marine clouds has been a longstanding open question. 
GCCN, often defined as particles with dry radii exceeding $\sim$1 $\mu$m
\citep{feingold_impact_1999}, are hypothesized to
accelerate warm rain initiation through multiple pathways. First, their large
size enables activation at very low supersaturations, producing
embryonic raindrops that bypass the bottleneck of traditional condensational growth phase. Second, these large
droplets exhibit enhanced collision-coalescence efficiency that potentially triggers the
``lucky droplet'' mechanism wherein a few large droplets grow rapidly through
preferential collection \citep{langmuir_production_1948,Telford1955ATHEORY, 
Kostinski2005FluctuationsCoalescence}.
Marine GCCN originate from diverse sources, including sea spray generated by
wave breaking and bubble bursting \citep{
andreas_sea_1998, lewis2004sea, clarke_ultrafine_2006}, mineral dust transported from continental
sources \citep{prospero_long_2002}, and biological particles
such as pollen, bacteria, and organic debris \citep{bigg_ice_1973,
morris_primary_2011}. Sea salt particles represent the
dominant GCCN population in marine environments, with their size distribution
following a power-law relationship that extends into the supermicron range
\citep{murphy_influence_1998, clarke_size_2004}. However, temporal and
spatial variability in GCCN concentrations is substantial, ranging from $<$0.01
cm$^{-3}$ in remote marine regions to $>$10 cm$^{-3}$ in coastal areas or
during dust events \citep{hudson_cloud_1991, schlosser_relationships_2020, egonzalez_relationships_2022}.

GCCN particles are assumed to
facilitate rapid warm rain formation by enhancing both the droplet nucleation and
collision-coalescence processes as the dry radius of GCCN ($\ge 1\,  \mu$m) is
much larger than the typical size of CCN (100 nm). However, the two to three orders
smaller magnitude of GCCN number concentration $N_{\rm GCCN}$ ($\sim 0.1 - 1\,
{\rm cm}^{-3}$) compared to the background CCN ($N_{\rm CCN}\sim 100\, {\rm
cm}^{-3}$) makes this size-dependent enhancement uncertain and inconclusive
\citep{feingold_impact_1999}. On the other hand, the $N_{\rm GCCN}-R_p$
(precipitation rate) relation is modulated by $N_{\rm GCCN}-N_{\rm CCN}$
relation according to numerical studies \citep{feingold_impact_1999,
lu_study_2005, kogan_effects_2012}. GCCN enhance $R_p$ the most at moderate
\nccn ($50-250\, {\rm cm}^{-3}$) with larger \ngccn being required for larger
\nccn. In such conditions, larger droplets from GCCN can efficiently collect
large-enough cloud droplets from CCN. GCCN were found to have little impact on $R_p$ in both
clean (\nccn $< 50 \, {\rm cm}^{-3}$) and more polluted conditions (\nccn $> 250 \,
{\rm cm}^{-3}$). In clean conditions, drizzle forms anyway. In polluted
conditions, cloud droplets from CCN are too small to be efficiently collected
by large droplets from GCCN \citep{feingold_impact_1999}. However,
\citet{cheng_influence_2009} found enhancement of precipitation rate due to
GCCN even at \nccn $=1000 \, {\rm cm}^{-3}$ for precipitating trade wind cumuli
using large-eddy simulations. 
\citet{blyth_production_2013} found GCCN are
unimportant for the production of rain in shallow marine cumulus clouds
observed during RICO field experiment. However, \citet{hudson_relative_2011}
found evidence for GCCN influencing rain production during the same campaign.
Using sophisticated Lagrangian cloud
microphysics in a LES framework, \citet{dziekan_impact_2021} found GCCN
significantly increase precipitation in stratocumuli for low and moderate \nccn
but have a smaller impact on precipitation formation in cumuli.
\citet{chandrakar_are_2024} also found limited effect of GCCN on rain
initiation in warm cumuli. The weak sensitivity to GCCN is due to the limited cloud exposure time available ($\mathcal{O}$(10 min) for individual rising thermals) to reach their equilibrium size and significantly impact rain formation in cumulus clouds.  
The role of aerosol scavenging in modulating GCCN effects has received
increasing attention in recent years \citep{chate_scavenging_2003,
andronache_estimated_2003, dadashazar_relationships_2017}. All else being
equal, GCCN are more likely than smaller CCN to nucleate cloud droplets that
can grow to raindrop sizes. However, GCCN might take a long time to activate
due to faster wet growth oar large solute \citep{chuang1997kinetic} \citep{khain_warm_2022, chandrakar_are_2024}. As precipitation develops, scavenged GCCN through cloud nucleation move out of cloud base with raindrops. On the other hand, falling
raindrops scavenge aerosol particles through impaction, interception, and
diffusion processes \citep{pruppacher_microphysics_2010}. These precipitation
scavenging processes preferentially remove larger particles, including GCCN,
creating a negative feedback that limits their continued influence on
precipitation development \citep{marinescu_impacts_2017}. Furthermore, the
spatiotemporal heterogeneity of precipitation in shallow cumuli creates complex
patterns of aerosol depletion and replenishment that may significantly impact
GCCN availability for subsequent cloud formation
\citep{glassmeier_aerosol_2021}.

Marine shallow cumuli present a particularly challenging environment for
understanding GCCN effects due to their inherent spatial and temporal
variability \citep{stevens_dynamics_2005, nuijens_shallow_2009}. These clouds
are characterized by short lifetimes (typically $<$1 hour), strong turbulent
mixing, and highly variable updraft velocities \citep{siebesma_large_2003}. The interaction between cloud-scale dynamics and
microphysical processes creates a complex feedback system where GCCN effects
may be amplified or suppressed depending on the specific environmental
conditions \citep{seifert_aerosol_2012}.
Despite decades of research, fundamental questions regarding GCCN effectiveness
remain open, particularly concerning the relative importance of aerosol
scavenging versus other competing processes in marine precipitating shallow
cumuli. This knowledge gap has important implications for understanding natural
precipitation variability and for assessing the potential impacts of aerosol
modifications on cloud-precipitation systems \citep{rosenfeld_flood_2008}.

In this study, we tackle the longstanding challenge of aerosol-cloud interactions (ACI), involving GCCN, associated with marine precipitating shallow cumuli. Specifically, we aim to address the following questions:
\begin{enumerate}
  \item What are the key dynamical drivers of the development of marine precipitating shallow cumuli?
  \item How well does detailed Lagrangian microphysics scheme in LES at different resolutions capture the observed variation of drop size distributions with altitude?
  \item Are GCCN important for precipitation in marine shallow cumuli? What is their impact on precipitation development relative to changes in the total background CCN concentration?
\end{enumerate}
This is achieved by combining comprehensive observational data from the ACTIVATE \citep{sorooshian_nasa_2025} and the state-of-the-art LES with Lagrangian microphysics \citep{chandrakar_impact_2021}.  
ACTIVATE is a comprehensive 3-year observational campaign designed to
advance the understanding of ACI under various marine boundary layer meteorological conditions, which constitutes the
largest source of uncertainty in quantifying anthropogenic radiative forcing \citep{Bellouin2020BoundingChange}.
The experiment employed a coordinated dual-aircraft observational strategy,
conducting 162 joint flights over the northwest Atlantic Ocean between
2020-2022, which provides unprecedented statistics of simultaneous characterization of trace gases, aerosol particles, cloud properties, and meteorological variables throughout the marine boundary layer (MBL) to improve process-level understanding of ACI and their representation in Earth system models \citep{li_process_2024, li_prediction_2024, tang_understanding_2024,sorooshian_nasa_2025}. The LES with Lagrangian microphysics enables detailed representation of spatiotemporal evolution of particle size distributions, which is crucial for quantifying ACI.  

\section{Data and methods}
\label{sec:data}

\subsection{Observations and reanalysis data}
\label{sec:obs}

The observations and reanalysis data used in this study are the same as in \citet{li_process_2024}. Here we only provide a high-level summary of them. The ACTIVATE campaign provides spatially coordinated measurements of meteorological
states, trace gases, aerosol, and cloud properties \citep{Sorooshian2019AerosolcloudmeteorologyCoast, sorooshian_spatially_2023}. The
high-flying ($\sim$9 km altitude) King Air conducted meteorological measurements using
dropsondes \citep{Li2022Large-EddyForcings} as well as aerosol and cloud retrievals using remote sensing instruments.
The low-flying Falcon aircraft performed in-situ measurements of water vapor \citep{Diskin2002Open-pathHygrometer}, trace gases, aerosol, and cloud properties.
A comprehensive list of instruments deployed during the ACTIVATE
campaign is provided in \citet{sorooshian_spatially_2023}.

We analyze a precipitating case from the ACTIVATE 2021 summer
field campaign that occurred on 02 June 2021, which was also investigated in \citet{li_process_2024, crosbie_measurement_2024}.
The case features precipitating cumulus clouds. The cloud top height (CTH) reaches approximately 4 km according to the High Spectral Resolution Lidar (HSRL)
CTH measurements from the high-flying aircraft as well as the maximum
altitude of the above-cloud-top flight legs of the low-flying aircraft. The CTH
exhibits pronounced spatiotemporal variations, as demonstrated by the time
series of HSRL-CTH and the corresponding frequency distribution \citep{li_process_2024}.
We selected this case for the coordinated observations and evidence of precipitation, including FCDP+2D-S-derived rain rates of up to approximately $23\,\mathrm{mm\,h^{-1}}$ over the flight and forward-camera imagery \citep{li_process_2024}.
These characteristics present greater challenges for LES simulation compared to the
well-defined cold-air outbreak clouds \citep{Li2023Large-EddyInteraction} typically observed over the western North Atlantic Ocean region in winter.

A Scanning Mobility Particle Sizer (SMPS, TSI model 3085 differential mobility
analyzer and TSI model 3776 condensation particle counter, 1/60 Hz) and a Laser
Aerosol Spectrometer (LAS, TSI model 3340) were employed, respectively, to measure aerosol
particles with diameters ($d$) between $3-100\, \rm{nm}$ and larger than $100\,
\rm{nm}$ below cloud base. The measurement uncertainty is within $\pm10-20\%$ over the
submicron aerosol size range \citep{Moore2021SizingIndex}. The measured
aerosol size distributions were fitted with four overlapping lognormal size modes as shown in \cref{fig:dNdlnD_68412_68880_4modes_0602}.
The corresponding fitted
parameters are listed in \Tab{tab:fit}. The modes have no sharp size boundaries.
Our LES uses these fitted lognormal
size distributions as aerosol input.

The bulk hygroscopicity parameter ($\bar{\kappa}$) of aerosol particles for each lognormal size
mode was estimated from individual $\kappa$ values and mass fractions of each chemical component $m_i$
following the volume mixing rule \citep{Petters2007AActivity}. The mass fractions $m_i$ were
measured using an Aerodyne High Resolution Time-of-Flight Aerosol Mass
Spectrometer (HR-ToF-AMS) \citep{DeCarlo2008FastCampaign} with measurement uncertainties up to
$50\%$.
The estimated bulk
hygroscopicity parameter $\bar{\kappa}$ for aerosol particles larger than $60\, \rm{nm}$
in diameter $d$ is given in the caption of \Tab{tab:fit}, which was applied to the second and
third modes of the lognormal distributions. For the first mode, we employed the smallest
value of the organic component $\kappa=0.014$ as a low-hygroscopicity proxy. We adopt this approach to estimating $\bar{\kappa}$ for two reasons.
First, measuring mass fractions of aerosol particles with $d\le 60\, \rm{nm}$ presents
significant challenges and large uncertainties. Therefore, we utilize the estimated
$\kappa$ value of organic components from existing literature. Second, we selected
the smallest $\kappa$ value of the organic component based on agreement between simulated cloud microphysical properties and in-situ measurements.
The influence of first-mode hygroscopicity on activation and the small-droplet DSD remains uncertain.

The cloud droplet size distribution, $N_c$, effective radius $r_{\rm eff}$, and liquid water content (LWC) were
measured using the fast cloud droplet probe (FCDP). The FCDP measures cloud droplets with diameters ranging from $3-50\, \mu{\rm m}$ with measurement uncertainties of
less than $20\%$ \citep{Baumgardner2017CloudChallenges, Knop2021ComparisonTunnel}.
Cloud particles larger than $50\, \mu{\rm m}$ were measured using
the 2D Stereo probe (2D-S) \citep{Lawson2006TheProbe} with a resolution of $11.4\, \mu{\rm m}$/pixel \citep{Voigt2010In-situCampaign, Bansmer2018DesignTunnel}.
The 2D-S probe covers
a size range of $28.5-1464.9\, \mu{\rm m}$.

Since the idealized LES cannot capture large-scale atmospheric
motions, we utilize the fifth generation European
Centre for Medium-Range Weather Forecasts (ERA5) reanalysis (hourly model-level and single-level data with 31 km horizontal grid spacing) to provide large-scale forcings (i.e., moisture and temperature
advective tendencies and wind profiles) and surface heat fluxes to drive the
LES \citep{Li2022Large-EddyForcings,Li2023Large-EddyInteraction}.
The super-particle simulations apply large-scale vertical motion, wind nudging, and surface fluxes. The separate bulk-microphysics tests examine the thermodynamic advective tendencies.

\subsection{Numerical experiment design for the LES with Super-particle microphysics}

\begin{table*}
\caption{List of CM1 Super-particle simulations for the 02 June 2021 case with different aerosol size distribution (ASD) configurations. 
} 
\centering
\setlength{\tabcolsep}{1pt}
\begin{tabular}{|c|c|c|} 
\hline
Simulation &$dx$ (m) & ASD\\
\hline
SP25 & 25 & $N_{a,1-4}$, 4 modes \\ 
SP50 & 50 & $N_{a,1-3}$, 3 modes \\ 
SP100 & 100 & $N_{a,1-3}$, 3 modes \\ 
SP50-half-$N_a$ & 50 & $\frac{1}{2}N_{a,1-3}$, 3 modes \\ 
SP50-GCCN & 50 & modes 1--2 plus $N_3^{\rm GCCN}=10N_4$, 3 modes  \\ 
\hline
\multicolumn{3}{p{0.3\textwidth}}{}
\end{tabular}
\label{tab:runs}
\end{table*}

To investigate aerosol-cloud interactions in marine precipitating shallow
cumulus clouds, we employ a large-eddy simulation (LES) framework coupled
with Lagrangian Super-particle microphysics \citep{chandrakar_impact_2021}. This approach allows us to
explicitly resolve particle-level processes that shape cloud droplet size
distributions and precipitation formation \citep{li_eulerian_2017, li_condensational_2020, li_collision_2022}, while capturing the essential
dynamics of shallow convection. Finite super-particle sampling, stochastic collisions, and subgrid-scale (SGS) modeling remain sources of uncertainty. Specifically, it offers a more
detailed representation of atmospheric particles going through the aerosol activation, condensation/evaporation, and
collision-coalescence processes, compared to traditional bulk or bin
microphysics schemes.

The treatment of super-droplet coagulation outcome is the same as that of individual particles. SDM tracks solute mass in haze, cloud, and rain drops. After coagulation, the solute mass is conserved and added to the collector drop without any additional simplification.  Thus, it can explicitly represent solute-mass changes through collision-coalescence for each super-particle and regenerate aerosols after complete droplet evaporation, without assuming a size distribution for the regenerated aerosols \citep{chandrakar2026impacts}.

Our simulation domain is configured with horizontal
dimensions of 6400 m and vertical extent of 6400 m. For the control simulation
(SP50), we use 50 m horizontal and 25 m vertical grid spacing. To test resolution sensitivity, additional simulations are
conducted with horizontal grid spacings of 25 m (SP25) and 100 m (SP100) but with the same 25 m vertical grid spacing. Each grid cell contains
128 computational super-particles initially. The aerosol size distribution (ASD)
is based on in-situ measurements from the ACTIVATE field campaign (\Fig{fig:dNdlnD_68412_68880_4modes_0602}). The standard configuration
included three or four log-normal modes representing different size ranges of aerosol
populations. For the control simulation (SP50) and SP100, we use fitted modes 1--3 derived from the measurements. SP25 uses all four modes. To investigate aerosol
concentration effects, we conduct a simulation with half of the aerosol number
concentration (SP50-half-$N_a$) for modes 1--3. To explore GCCN effects, we perform a
simulation (SP50-GCCN) with enhanced concentrations of GCCN, where
mode 3 is replaced by fitted mode 4 with its concentration increased by a factor
of 10 ($N_3^{\rm GCCN}=10N_4=8.3\,\mathrm{cm}^{-3}$, geometric-mean dry radius $894.0\,\mathrm{nm}$, geometric standard deviation 1.33, maximum dry radius $5\,\mu\mathrm{m}$, and $\kappa=0.55$). The GCCN perturbation is imposed in the initial aerosol field without a prognostic surface source. Its sensitivity to composition was not tested.

The simulations are initialized using profiles from the 02 June 2021
ACTIVATE research flight. Large-scale forcing was derived from ERA5 reanalysis
data, with particular attention to the large-scale vertical velocity (\wls),
which we found to be critical for driving cloud development. For the large-scale forcing sensitivity tests in \cref{fig:lsw}, we use the two-moment Morrison bulk microphysics to save computational cost. The rest of the simulations are performed with the Lagrangian super-particle microphysics. Horizontal wind speeds are nudged to the ERA5 wind profiles with a relaxation time of $\tau = 1$ h and a ramp time of $t_{\rm ramp}=900$ s. The ERA5 time-varying surface fluxes are used to drive LES.
The Rayleigh damping is applied to the horizontal wind speed and temperature profiles ($u \, , v\, , \text{and }\theta$) above 6 km.
No thermodynamic advective
  tendencies (i.e. $\partial \theta /\partial t$ or $\partial q_v/\partial t$) are applied in the super-particle simulations.
Super-particle microphysics scheme is switched on after a 3600 s spin-up period and
continues to the end of the simulation at 49500 s.
The SGS supersaturation fluctuations follow a stochastic Langevin formulation along super-droplet trajectories, with scales set by unresolved turbulence and condensational relaxation \citep{chandrakar_impact_2021}. The $w_{\rm LS}$ is also applied to the vertical velocity of particles.
The $\kappa$-Köhler
theory was used to represent aerosol activation. Wet radii evolve continuously under $\kappa$-Köhler growth, with the solute contribution retained after critical activation \citep{Jensen2017CondensationalParticles}. The instrument size cutoffs and sampling filters in \cref{fig:DSD_FCDP_new_46800s_600sAve_20210602_SP_dx50m} apply to the DSD comparison. All simulations include the effects of the Coriolis force.
The model output was saved at 5-minute intervals for detailed analysis of cloud
and precipitation evolution.

\section{Results}

\subsection{Large-scale vertical velocity drives shallow cumuli}

\newcommand\fx{0}
\newcommand\fy{23}

\begin{figure*}[t!]\begin{center}
\begin{overpic}[width=\textwidth]{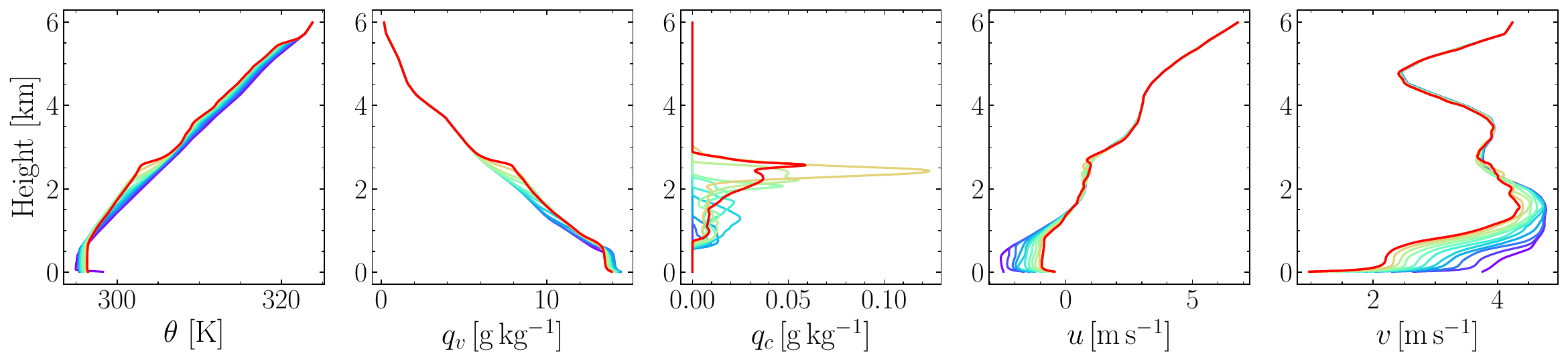}\put(\fx,\fy){(a) noTendency\_0\wls}\end{overpic} \\
\vspace{0.25cm}
\begin{overpic}[width=\textwidth]{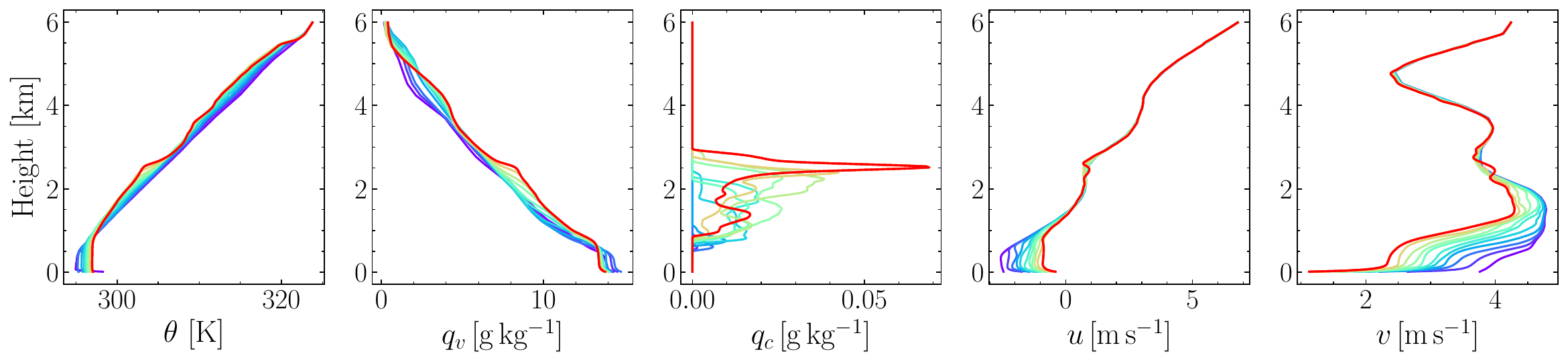}\put(\fx,\fy){(b) Tendency\_0\wls}\end{overpic} \\
\vspace{0.25cm}
\begin{overpic}[width=\textwidth]{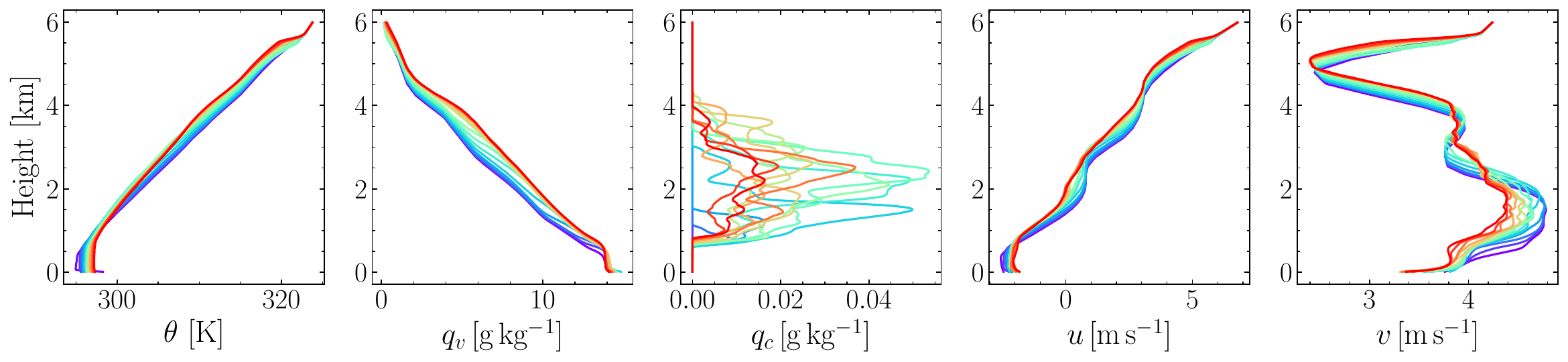}\put(\fx,\fy){(c) noTendency\_\wls}\end{overpic}
\end{center}\caption{Vertical profiles of CM1 simulations with a two-moment Morrison bulk microphysics to test the sensitivity to different large-scale forcing configurations: (a) no horizontal advective tendencies and no \wls; (b) with horizontal advective tendencies but no \wls; (c) no horizontal advective tendencies but with \wls. Purple to red:  06:00-19:00 UTC every hour.
The domain size is $6.4\, \text{km}^3$ with dx = 100 m, dz = 25 m. The list of simulations is shown in \Tab{tab:drivers}. The observed cloud bulk properties are shown in \cref{FCDP_0602_L2}.}
\label{fig:lsw}
\end{figure*}

In this section, we investigate the hypothesis that large-scale vertical
velocity is not merely a background modulator but a primary driver of the
development and maintenance of marine precipitating shallow cumuli. Large-scale
forcings are required to drive LES as it cannot capture the large-scale
organized structures needed for cloud development. Thermodynamic (potential
temperature $\theta$ and water vapor mixing ratio $q_v$) advective tendencies and \wls
have been commonly prescribed from external data, such as reanalysis products. To examine which forcing primarily drives the cloud development, we perform three different sensitivity simulations: a baseline simulation without tendencies or \wls, one with tendencies only, and another one with \wls only. We then compare these simulations to
observed clouds during the ACTIVATE field campaign. Without tendencies or \wls,
the simulated cloud top is too low ($\lesssim 3$ km; $q_v$ profiles in
\cref{fig:lsw}(a)) compared to the observed clouds (\cref{FCDP_0602_L2}). It is
evident that the $q_v$ profiles are capped (by an inversion) around 3 km and are
almost stagnant above the inversion layer due to the lack of large-scale
lifting and moistening, which hinders the vertical development of clouds. The advective tendencies can drive
$q_v$ above the inversion layer but fail to break the inversion cap
(\cref{fig:lsw}(b)), which, again, prevents cloud vertical development. The cloud top
height only becomes comparable to the observation when driven by \wls, which
lifts the inversion cap (\cref{fig:lsw}(c)).
Therefore, \wls in this case is the driver of cloud vertical development in the marine precipitating
shallow cumuli.            

\subsection{LES comparison with observed droplet size distributions}

\begin{figure*}[t!]\begin{center}
\includegraphics[width=\textwidth]{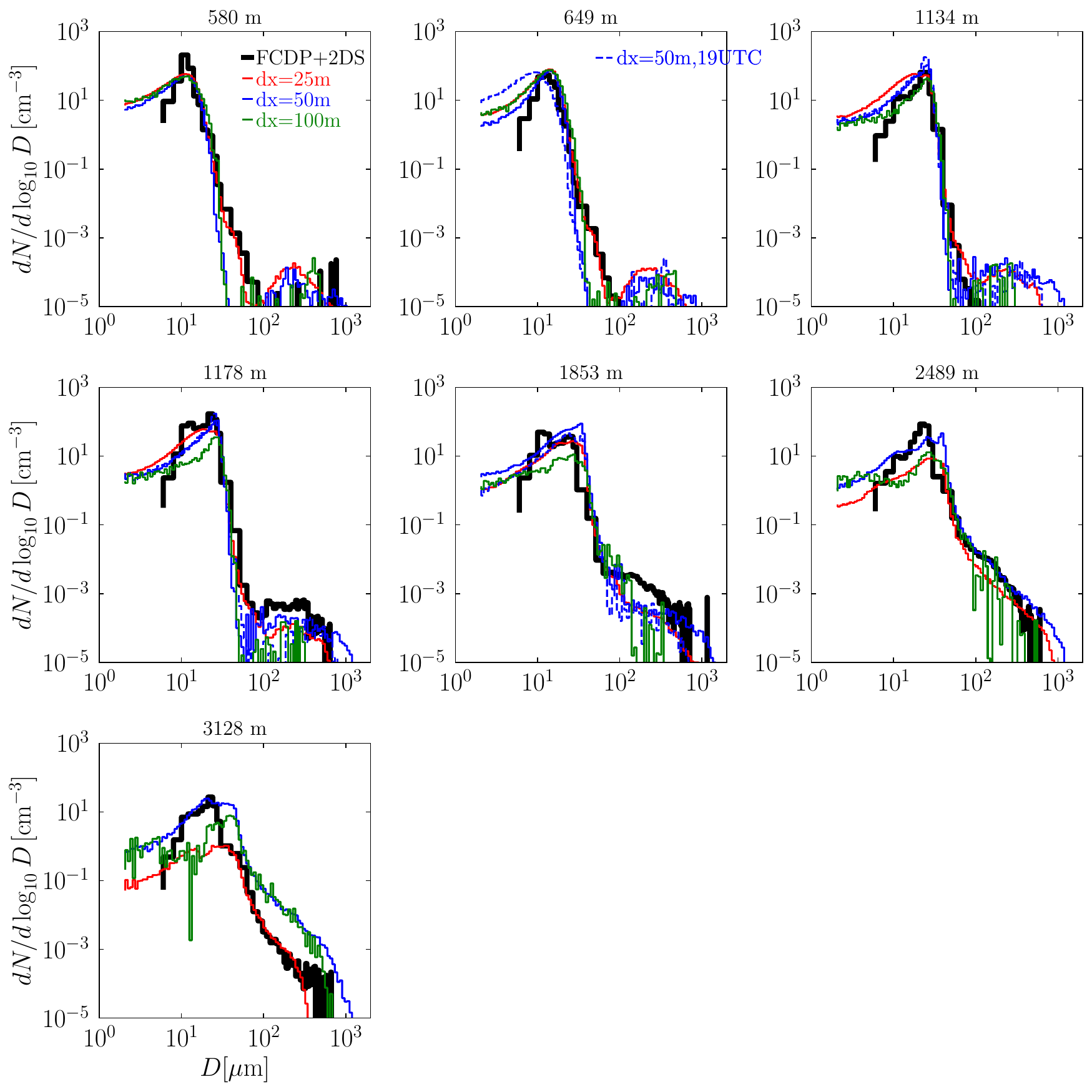}
\end{center}\caption{Comparison of DSD between simulation (30-minute average around 13:00 UTC and 125-m average vertically) and FCDP+2D-S.
  The DSD from LES is calcuated at each cloudy grid ($q_c\ge 10^{-5}\, \text{kg kg}^{-1}$) and then averaged at given heights. A $w\ge 0.5 \text{ m s}^{-1}$-threhold is applied as $0.5\, \text{m s}^{-1}$ is the uncertainty threshold of $w$ measurements (applying $w\ge 1\, \text{m s}^{-1}$ is shown in \Fig{fig:DSD_FCDP_w1_25200s_2snapshots_with19UTC}).
Sensitivity to the $w$ and LWC filters is shown in \Fig{fig:DSD_FCDP_dx_25200s_2snapshots_with19UTC} and \Fig{fig:DSD_FCDP_LWC2_25200s_2snapshots_with19UTC}, respectively.
Measured DSD is averaged over each flight leg. 
FCDP+2D-S at each flight leg that falls between $z \le z_{\rm leg} < z + \delta z$ ($\delta z = 250$ m) are compared to the corresponding LES. 
}
\label{fig:DSD_FCDP_new_46800s_600sAve_20210602_SP_dx50m}
\end{figure*}

Droplet size distributions (DSDs) and their spatiotemporal evolution are key for cloud physics.
The accurate representation of DSDs represents a
fundamental benchmark for evaluating the fidelity of cloud microphysical
models, as DSDs directly control precipitation formation processes, cloud
optical properties, and aerosol-cloud interactions
\citep{pruppacher_microphysics_2010, wood_stratocumulus_2012}. The comparison
between our LES simulations and observational data from the ACTIVATE campaign
provides a test of our Lagrangian Super-particle approach and
illustrates the importance of model resolution (i.e., $dx$ of LES in \cref{tab:runs}) in reproducing
observed cloud microphysics in the SP50--SP100 comparison.

\subsubsection{Resolution dependence of DSDs}

We examine the grid spacing dependence of DSDs using SP50 and SP100, which share the same three aerosol modes. Higher spatial resolution improves agreement between LES and FCDP and 2D-S measurements for some DSD features in this pair (\cref{fig:DSD_FCDP_new_46800s_600sAve_20210602_SP_dx50m}). At the coarsest resolution (dx = 100 m; green lines), the
simulated DSDs show systematic deviations from observed distributions (black lines),
particularly in the representation of the large-size tail of the droplet size spectrum and the
development of raindrop size modes. The dx=50 m resolution simulations (blue lines) demonstrate
better agreement in parts of the tail than the dx=100 m simulations. The same number of super-particles is initialized per grid cell, so SP100 has fewer super-particles to sample the large-drop tail. SP25 (dx = 25 m; red lines) has the finest tested spacing and a fourth aerosol mode. SP50 agrees as well as or better than SP25 at some levels.

The scale separation between turbulent mixing processes and microphysical evolution in marine cumulus clouds is relevant to grid sensitivity
\citep{devenish_droplet_2012, Grabowski2013GrowthEnvironment}. At coarser resolutions,
less of the turbulent variability is resolved, and within-cell variability in supersaturation and droplet-growth histories can be smoothed. The SGS supersaturation model remains active at every spacing. Increased resolution
allows for a better representation of small-scale turbulent eddies that
create local supersaturation heterogeneities. The resulting differences in condensational growth histories can broaden
the DSD and favor the initiation of collision-coalescence processes \citep{li_cloud-droplet_2019, li_condensational_2020}.
The resolution dependence identified here has important implications for GCCN
studies, as the effectiveness of giant nuclei in enhancing precipitation
formation is highly sensitive to the accurate representation of the ambient
droplet size spectrum \citep{feingold_impact_1999}. Vertical spacing is fixed at 25 m. A finer-grid convergence study would help assess the scale interactions between GCCN-nucleated droplets and the background droplet population. \citet{Sato2017AMethod} reported cloud-cover convergence near 12.5 m horizontal spacing and sensitivity to vertical spacing near 10 m in a different model and case.

The simulated DSDs (dx = 25 m; red lines) reproduce selected peak and large-drop features across different altitude ranges,
although they underestimate the tail at 1178 m and 1853 m. The model
captures the shift in the DSD peak toward larger sizes at several higher sampling altitudes, consistent with
the growth of droplets as they ascend through the cloud. In addition, the simulations reproduce the development of a
raindrop size mode from the larger cloud droplets.
Simulated concentrations below $10\,\mu$m are generally high in the lower and middle cloud layers, while SP25 underestimates concentrations below about $20\,\mu$m at 2489 and 3128 m. SP25 has the narrowest simulated spectrum at 3128 m. The sampling-filter tests are shown in \cref{fig:DSD_FCDP_w1_25200s_2snapshots_with19UTC,fig:DSD_FCDP_dx_25200s_2snapshots_with19UTC,fig:DSD_FCDP_LWC2_25200s_2snapshots_with19UTC}.
Uncertainty in the smallest-mode hygroscopicity, activation and evaporation histories, differences between model and aircraft sampling, and probe response near the lower size limit may contribute to these biases.
Reproducing the peak and large-drop features is important for understanding the complex interactions between GCCN, background
aerosols, and precipitation formation in marine cumulus clouds.

\subsubsection{Vertical structure and temporal evolution of DSDs}

\begin{figure*}[t!]\begin{center}
\begin{overpic}[width=0.48\textwidth]{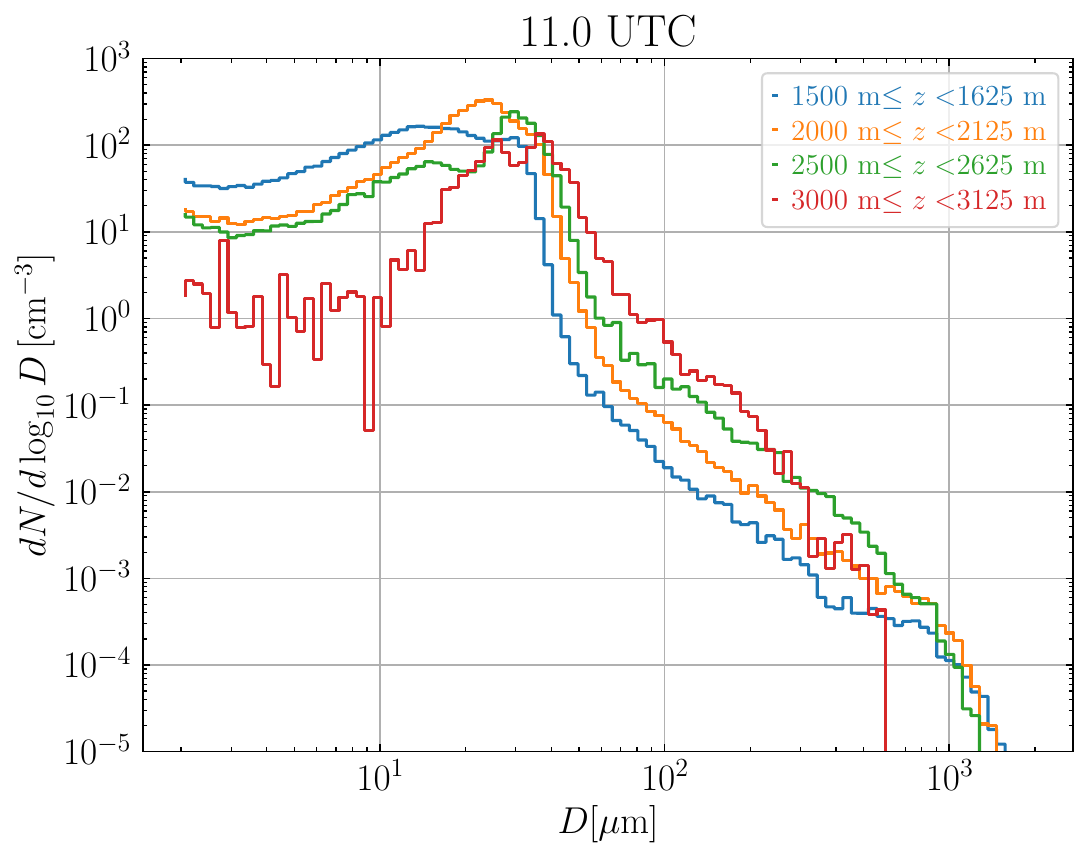}\end{overpic}
\begin{overpic}[width=0.48\textwidth]{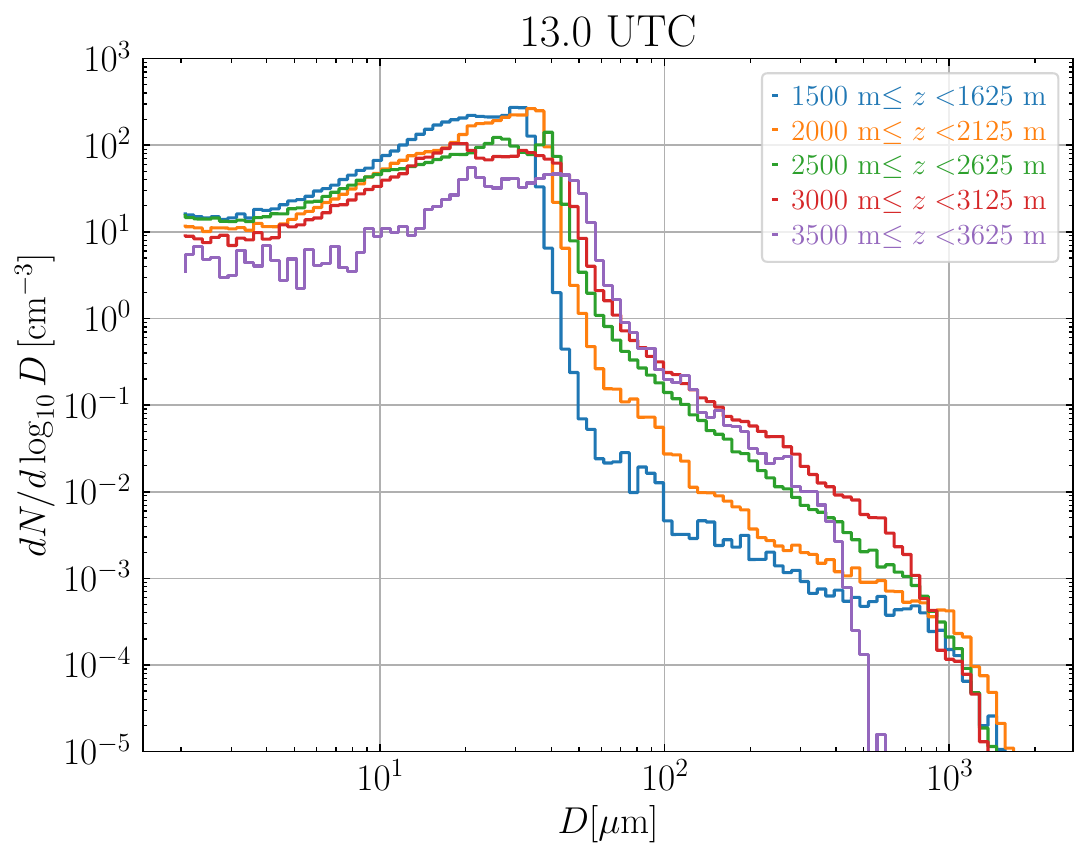}\end{overpic}
\begin{overpic}[width=0.48\textwidth]{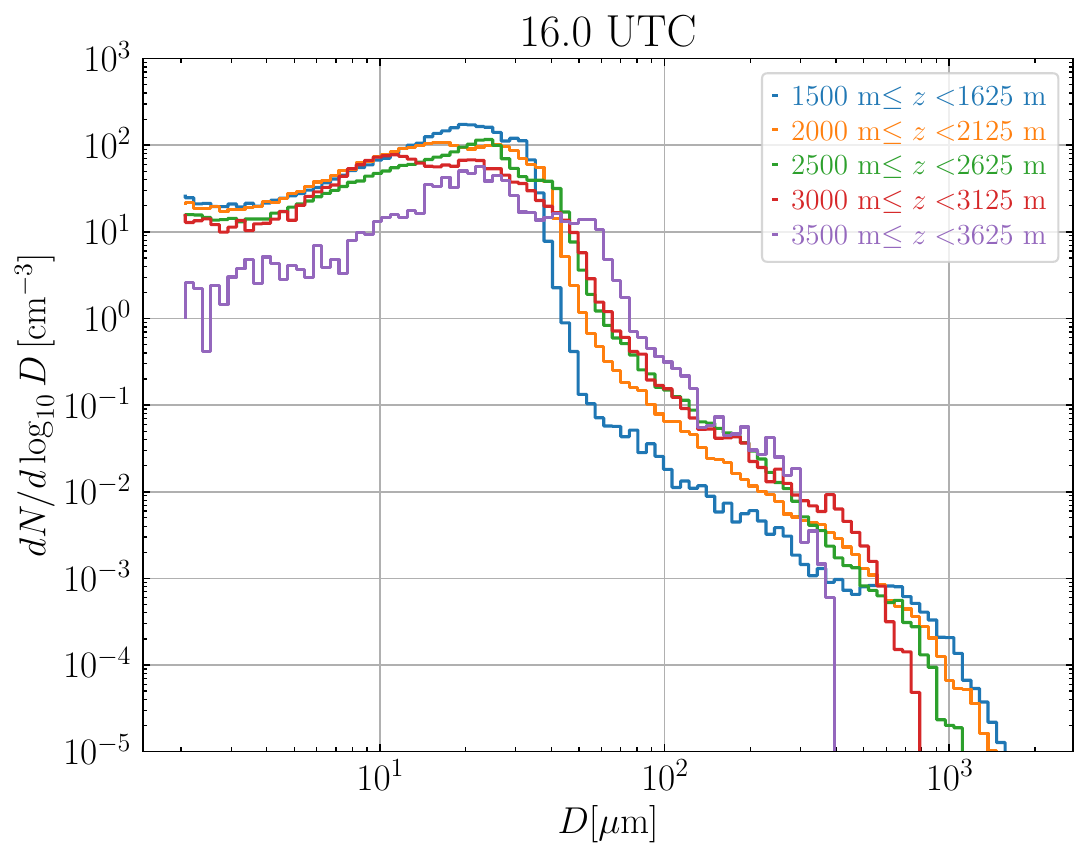}\end{overpic}
\begin{overpic}[width=0.48\textwidth]{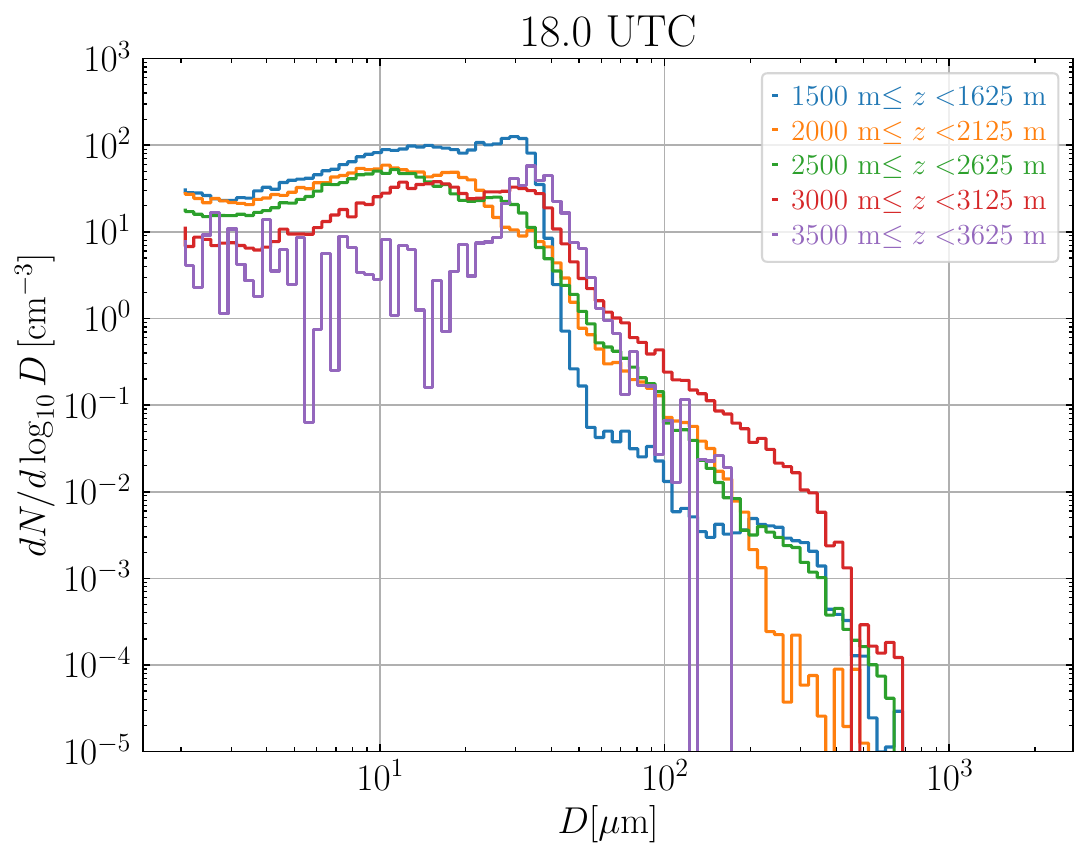}\end{overpic}
\end{center}\caption{Snapshots of vertical variation of DSDs of simulation SP50 in \Tab{tab:runs}. Colors represent different DSDs averaged within 125-m thick cloud layers. The same filtering criterion as in \cref{fig:DSD_FCDP_new_46800s_600sAve_20210602_SP_dx50m} is used.
The contour plot of DSD is shown in \Fig{fig:DSD_hcontour_20210602_SP_dx50m}.   
}
\label{fig:DSD_h_new_46800s20210602_SP_dx50m}
\end{figure*}
\Cref{fig:DSD_h_new_46800s20210602_SP_dx50m} shows SP50 because it is the baseline for SP50-half-$N_a$ and SP50-GCCN.
The comparison of DSDs between LES and FCDP-2D-S provides context for the evolution of the vertical structure of DSDs in shallow cumuli as clouds deepen and precipitation develops.
At cloud base ($\sim 580$ m in \cref{fig:DSD_FCDP_new_46800s_600sAve_20210602_SP_dx50m}), both simulated and observed DSDs exhibit narrow,
monomodal distributions characteristic of newly activated droplets, with
peak concentrations occurring around 8-12 $\mu$m diameter.
As the sampling altitude increases into the middle cloud layers, the DSDs
can broaden and show enhanced concentrations at larger sizes ($>20\,\mu$m). For example, the large-drop tail in SP50 is more populated at 2000--2125 m than at 1500--1625 m at 11:00 and 13:00 UTC (\cref{fig:DSD_h_new_46800s20210602_SP_dx50m}).
Continued condensational growth can shift the cloud-droplet mode to larger sizes, and differences in fall speed favor collection of smaller droplets by the larger drops. The emergence of a precipitation mode is consistent with the transition from condensation-dominated to collision-dominated growth regimes.
Entrainment of drier air and droplet evaporation can also reshape the DSD near cloud top. The upper-level spectra vary with time and height.
Comparisons
of cloud microphysical profiles (\cref{FCDP_0602_L2}) show the simulated cloud liquid water
content, droplet number concentration, and effective radius alongside FCDP measurements from the
ACTIVATE campaign. The simulated LWC generally falls within the range of
observed variability in regions of maximum liquid water content
between 1500--3000 m altitude. The simulated effective radius is high over much of the profile.
The temporal evolution of DSDs is shown in \cref{fig:DSD_time_new_3500-3625m20210602_SP_dx50m}, with corresponding contour plots in \cref{fig:DSD_time_new_contour_3500-3625m20210602_SP_dx50m}. At 1500--1625 m and 2000--2125 m, the distributions are initially narrow, then develop large-drop tails that narrow again late in the simulation.
At these mid-levels, sufficient liquid water content and residence time can allow for efficient collision-coalescence and the development of these tails.

\subsection{Interactions among GCCN, aerosol scavenging, and precipitation}

\begin{figure*}[t!]\begin{center}
\begin{overpic}[width=\textwidth]{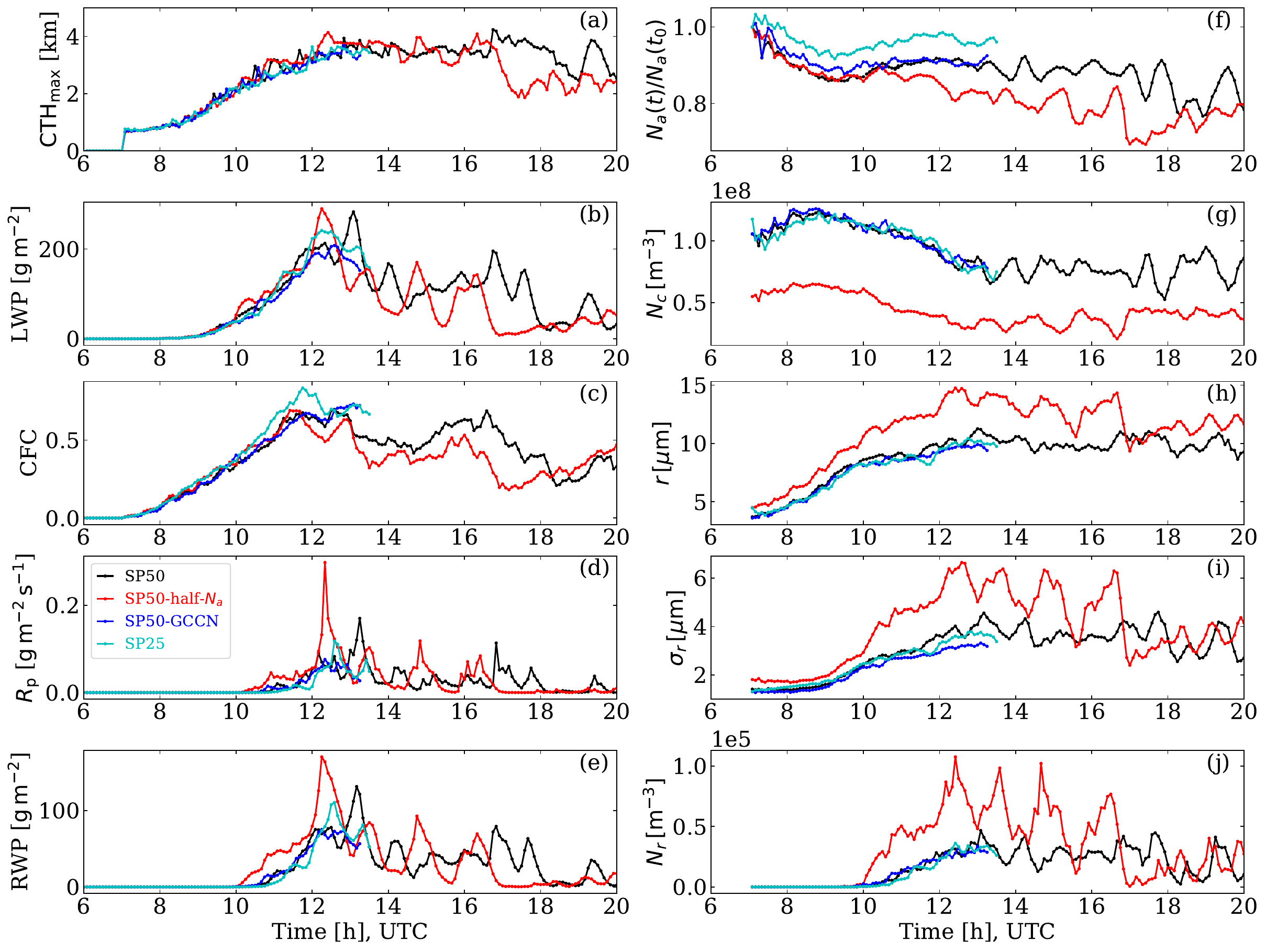}\end{overpic}
\end{center}\cprotect\caption{Time series of cloud macro/micro-properties from simulations listed in \Tab{tab:runs}. The meteorology states are shown in \cref{fig:vp_cm1_20210602_SP_dx50m}. Vertical profiles of aerosol--cloud interaction metrics for the reduced aerosol comparison are shown in \cref{vp_box_aci_0602}.
$N_a$ (normalized by the initial value) is averaged over the domain below cloud top height (CTH). CFC in panel (c) denotes cloud fractional coverage.
}
\label{fig:ts_cm1_SP_Na}
\end{figure*}

We further examine how GCCN impact the mean cloud micro/macro-properties of precipitating cumuli. The
control simulation (SP50) and GCCN-enhanced simulation (SP50-GCCN) show
remarkably similar evolution of CTH (\cref{fig:ts_cm1_SP_Na}(a)), LWP (\cref{fig:ts_cm1_SP_Na}(b)), cloud fraction (\cref{fig:ts_cm1_SP_Na}(c)),
precipitation rate (\cref{fig:ts_cm1_SP_Na}(d)), and RWP (\cref{fig:ts_cm1_SP_Na}(e)), suggesting that the increased GCCN concentration has a minimal
impact on the overall cloud macroscopic properties. This is consistent with the
findings of \citet{feingold_impact_1999} and \citet{blyth_production_2013}, who
reported that GCCN play a limited role in warm rain formation in marine
cumuli when background CCN concentrations are moderate. The GCCN and control simulations also show nearly overlapping time series of \textit{mean} cloud microphysical properties such as $N_a$ (\cref{fig:ts_cm1_SP_Na}(f)), $N_c$ (\cref{fig:ts_cm1_SP_Na}(g)), and $N_r$ (\cref{fig:ts_cm1_SP_Na}(j)). Mean radius $r$ (\cref{fig:ts_cm1_SP_Na}(h)) and dispersion parameter $\sigma_r$ (\cref{fig:ts_cm1_SP_Na}(i)) are slightly smaller in SP50-GCCN during parts of 11:00--13:00~UTC. These reductions accompany a weak precipitation response, which differs from the GCCN-induced precipitation enhancement reported for trade-wind cumuli by \citet{cheng_influence_2009}.
Comparisons use the common analysis period. The time series of domain/cloudy-averaged cloud macro/micro-physical properties are also generally similar between the black (SP50) and cyan (SP25) curves in \cref{fig:ts_cm1_SP_Na}. The two runs differ in both grid spacing and aerosol input.
The halved-aerosol simulation
(SP50-half-$N_a$) shows more pronounced differences with an earlier rise and often higher
$R_p$ (\cref{fig:ts_cm1_SP_Na}(d)), indicating that the
background CCN perturbation has a stronger impact on precipitation than the GCCN
perturbation under the same forcing. SP50-half-$N_a$ varies background aerosol concentration alone.


\newcommand\fxp{0}
\newcommand\fyp{72}
\begin{figure*}[t!]\begin{center}
\begin{overpic}[width=0.48\textwidth]{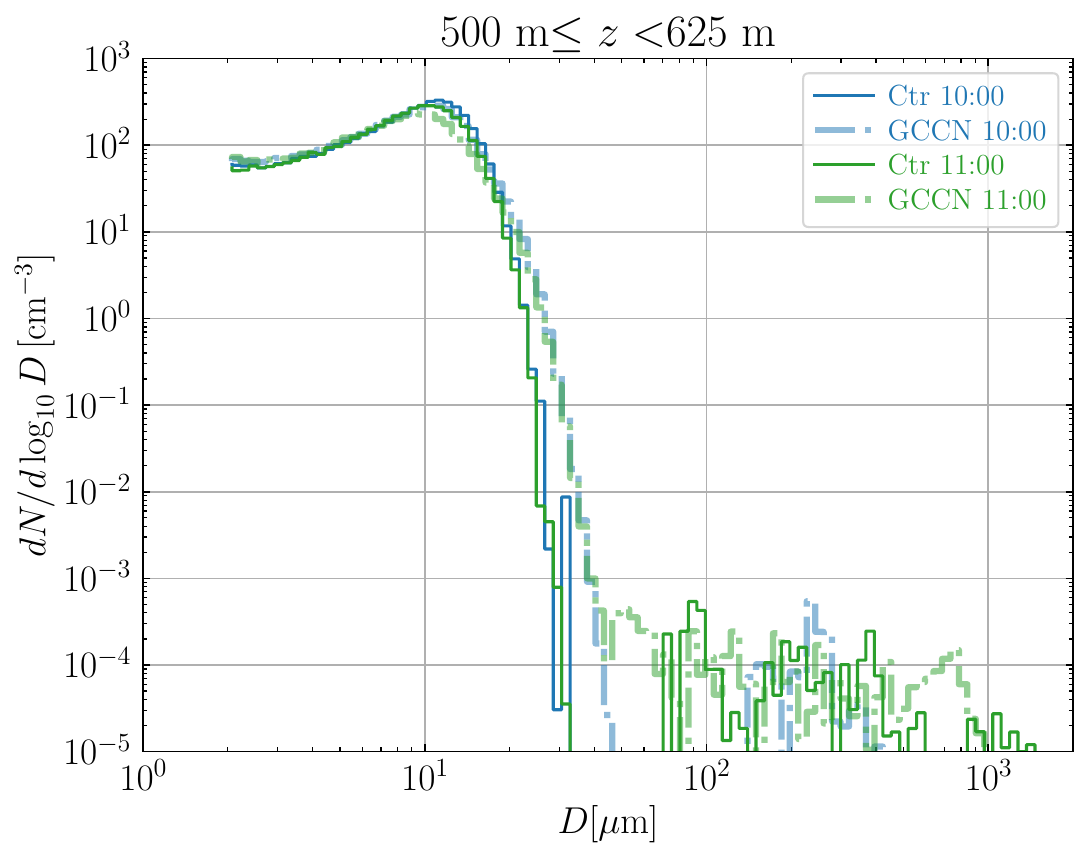}\put(\fxp, \fyp){(a)}\end{overpic}
\begin{overpic}[width=0.48\textwidth]{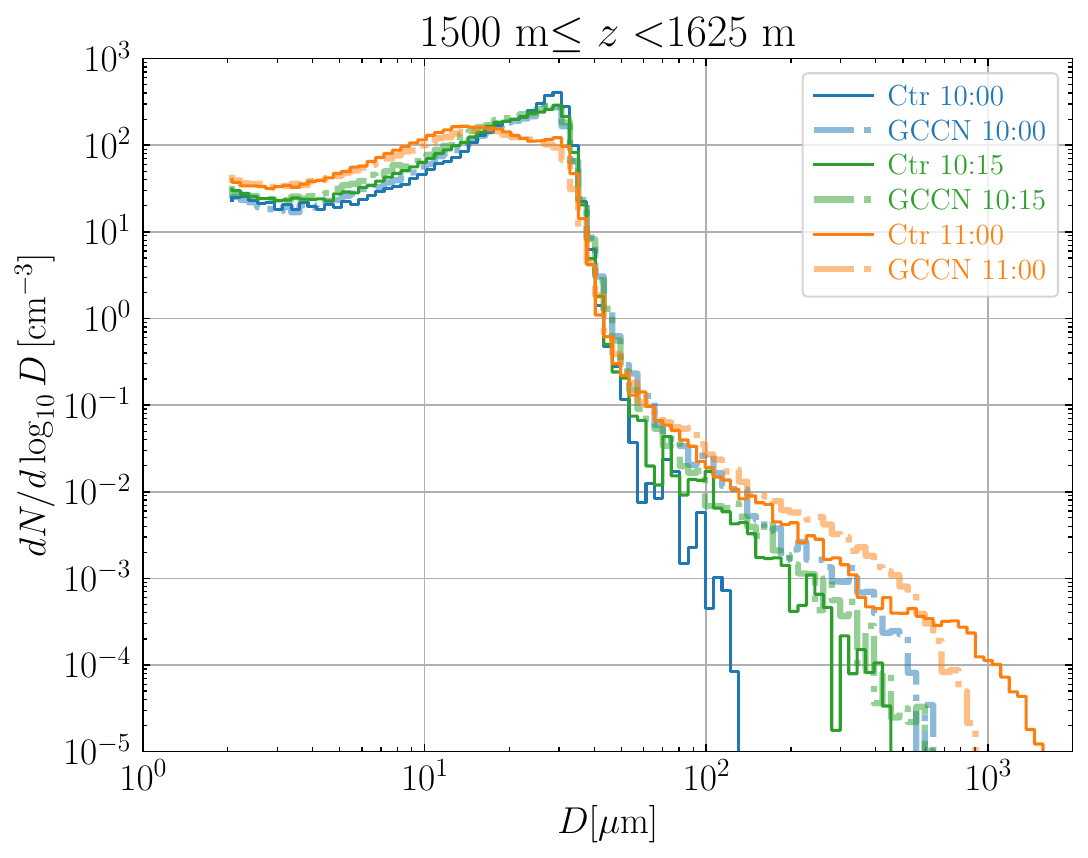}\put(\fxp, \fyp){(b)}\end{overpic}
\begin{overpic}[width=0.48\textwidth]{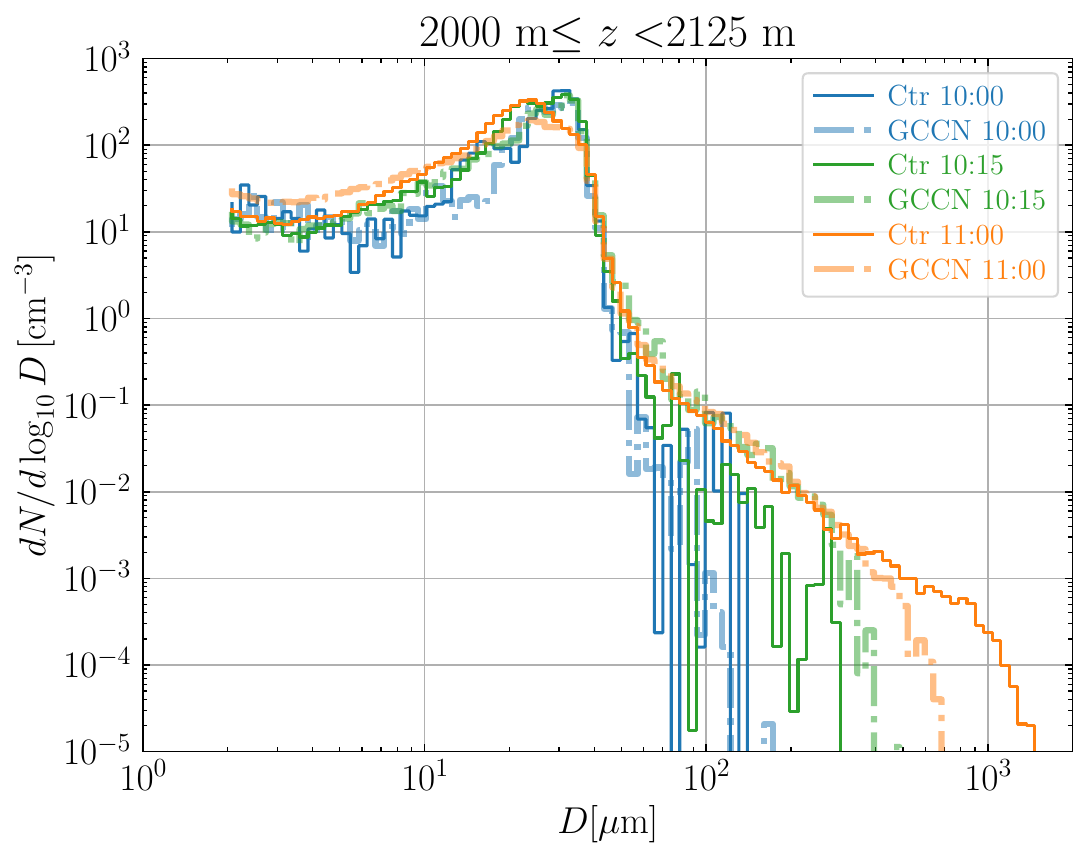}\put(\fxp, \fyp){(c)}\end{overpic}
\begin{overpic}[width=0.48\textwidth]{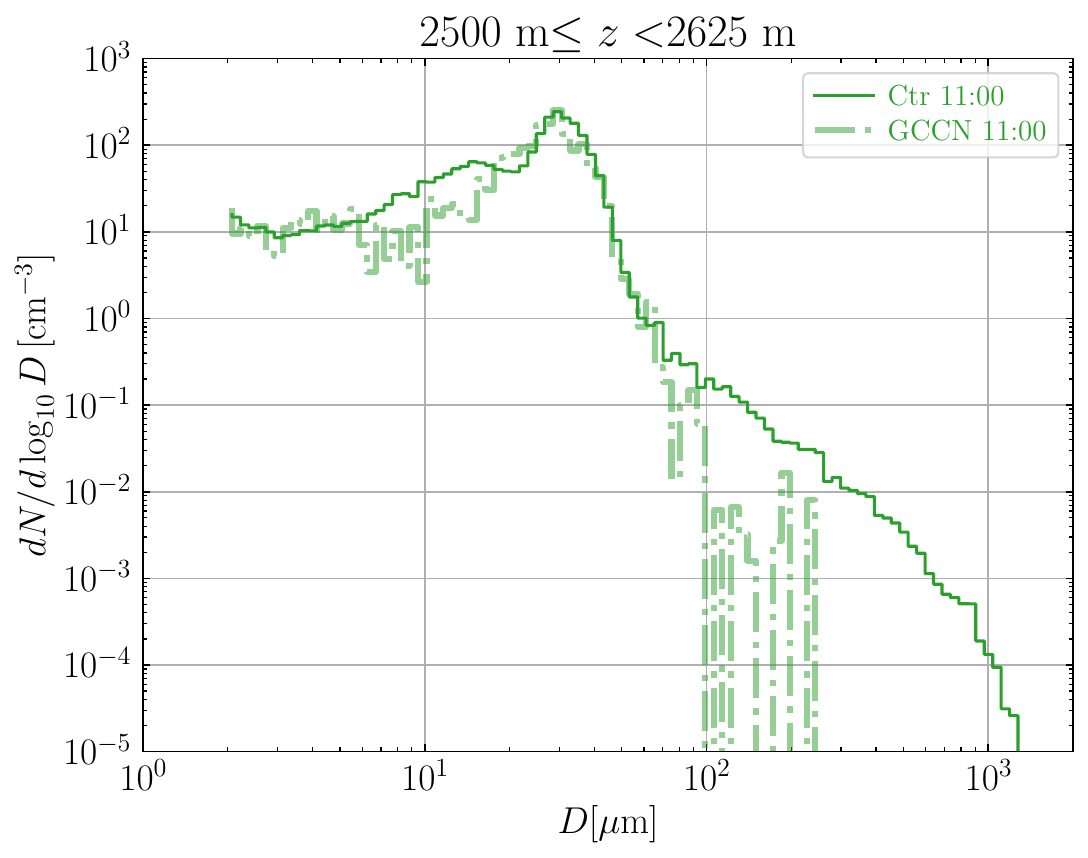}\put(\fxp, \fyp){(d)}\end{overpic}
\end{center}\caption{Effect of GCCN on the evolution of DSD: comparison between
  the SP50 and SP50-GCCN simulations at different height. The same as \Fig{fig:DSD_comp}
  but at 15-minute intervals during 10:00--11:00 UTC. Differences are most visible in the early lower-cloud large-drop tail, while much of the full spectrum overlaps.
The contour plot is shown in
\Fig{fig:dsd_comp_5min_diffC20210602_SP_dx50m_GCCN}. Water content integrated
from $r \ge 50\, \mu$m is shown in \Fig{fig:ts_qc_comp_tail}.
}
\label{fig:DSD_comp_5min20210602_SP_dx50m_GCCN}
\end{figure*}

\begin{figure*}[t!]\begin{center}
\begin{overpic}[width=0.48\textwidth]{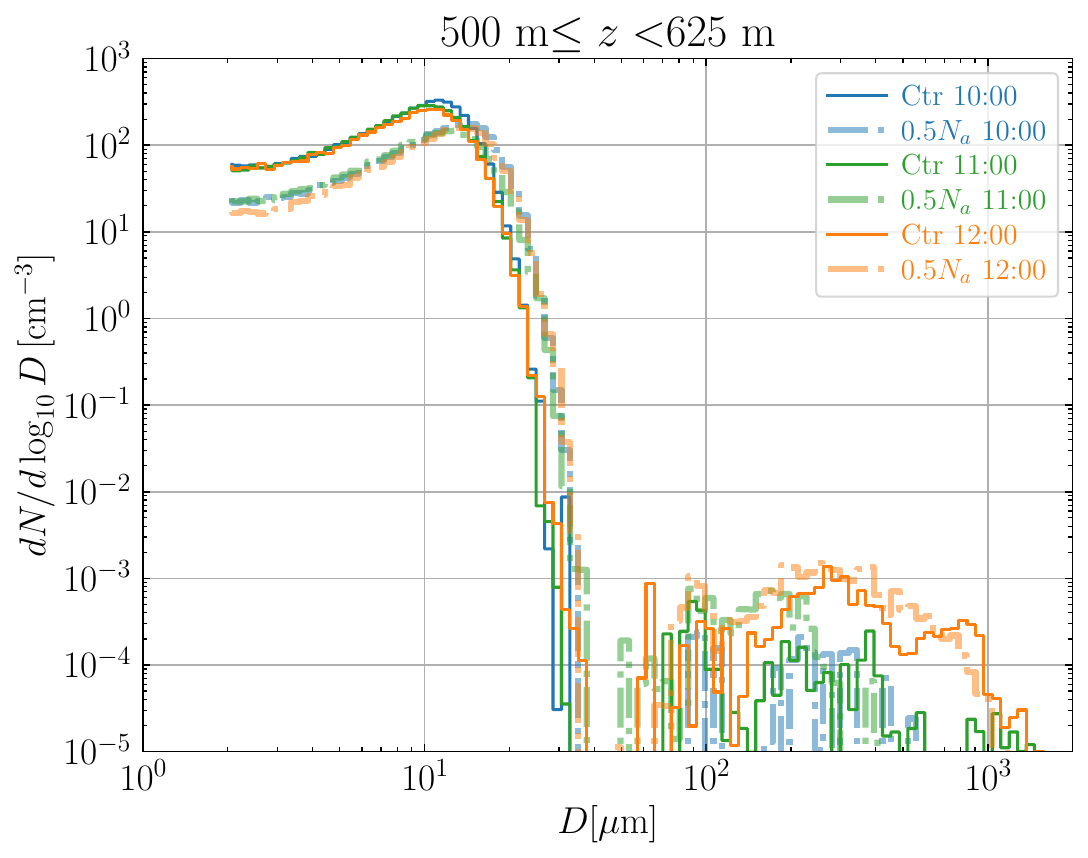}\end{overpic}
\begin{overpic}[width=0.48\textwidth]{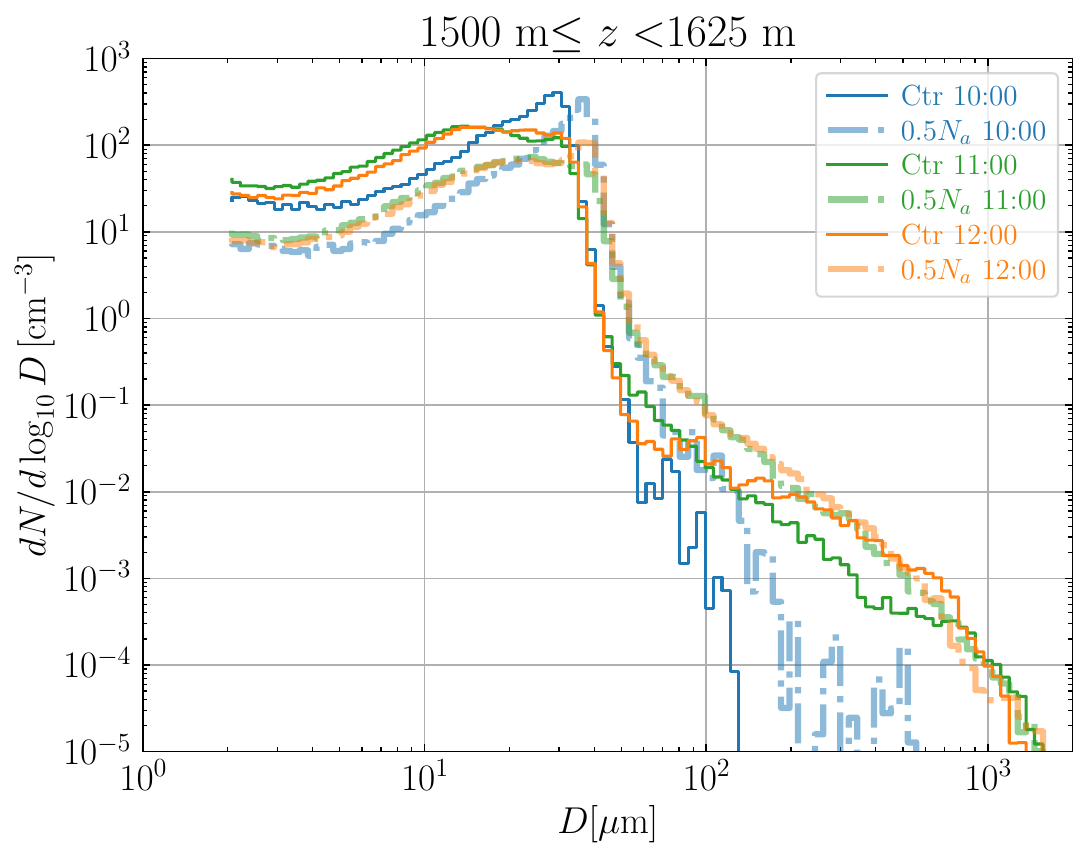}\end{overpic}
\begin{overpic}[width=0.48\textwidth]{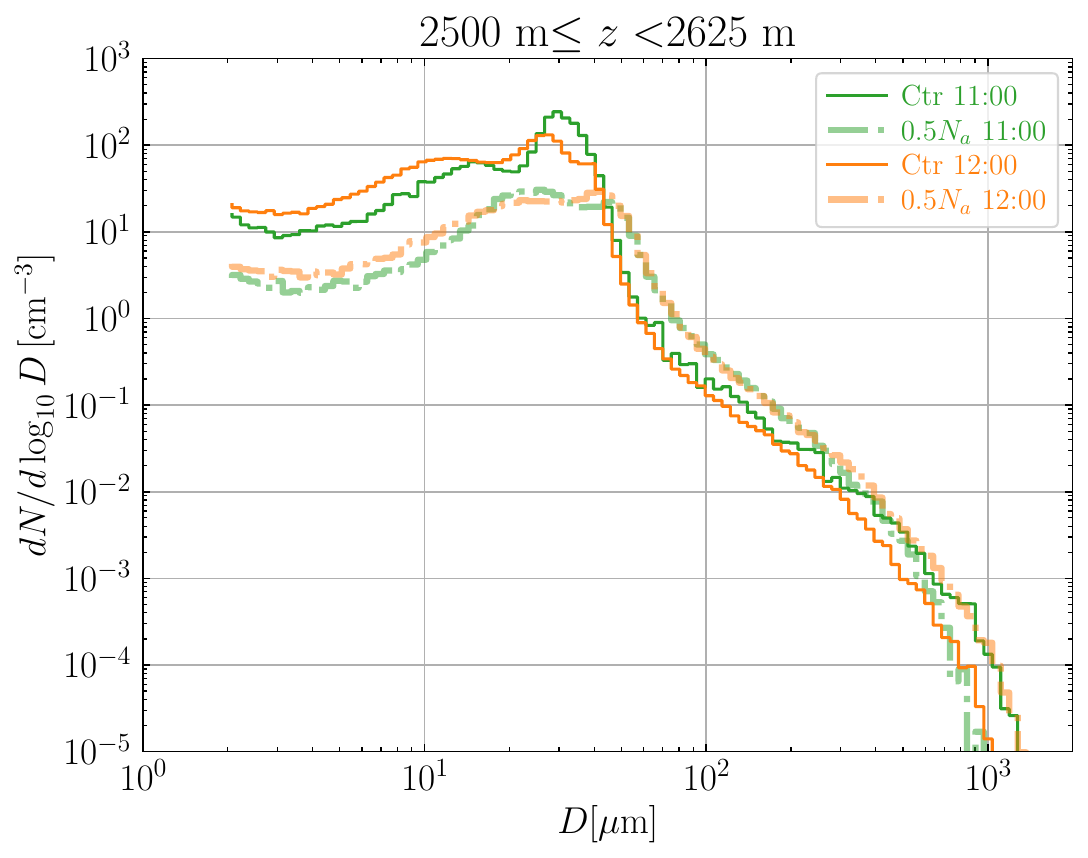}\end{overpic}
\begin{overpic}[width=0.48\textwidth]{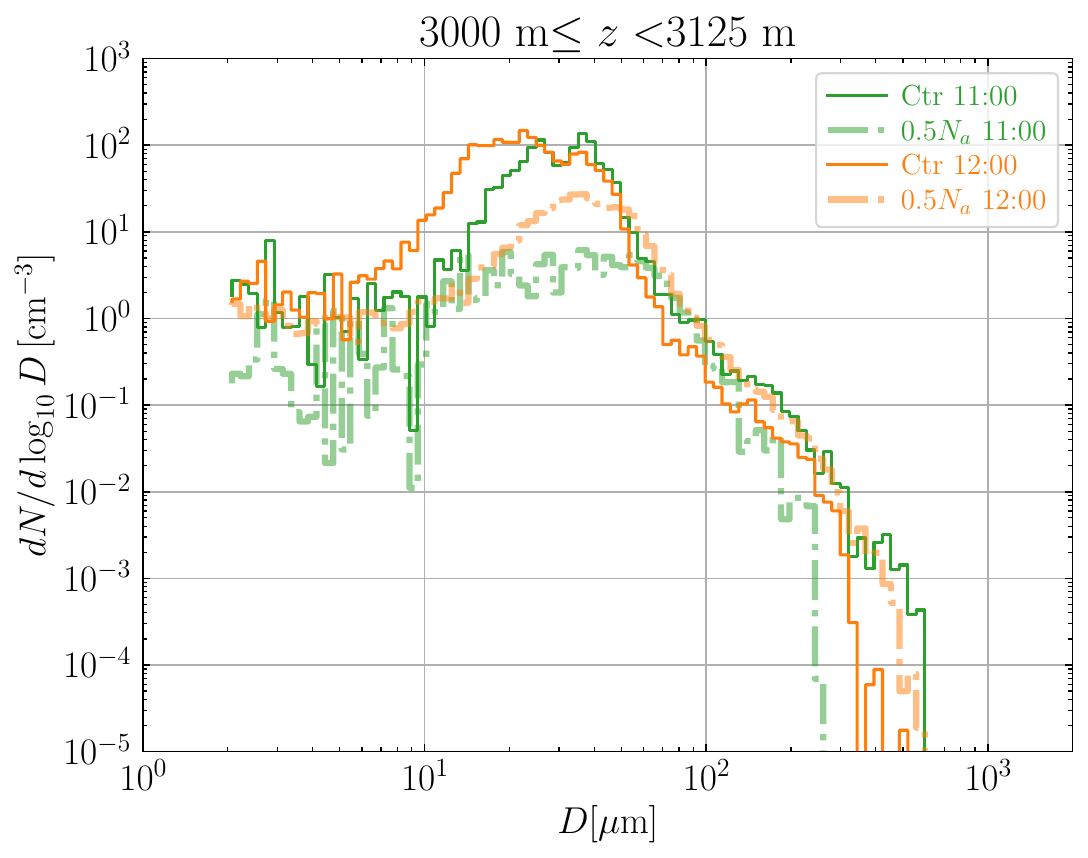}\end{overpic}
\end{center}\caption{Effect of $N_a$ on the evolution of DSD shown by a comparison between the control (SP50) and $\frac{1}{2}N_a$ (SP50-half-$N_a$) simulations at different heights.
  DSD evolution at finer time interval is shown in \Fig{fig:DSD_comp_5min20210602_SP_dx50m_halfNa}.
  The corresponding vertical DSD structure for SP50-half-$N_a$ is shown in \Fig{fig:DSD_h_new_46800s20210602_SP_dx50m_halfNa}.
}
\label{fig:DSD_comp20210602_SP_dx50m_halfNa}
\end{figure*}

\begin{figure*}[t!]\begin{center}
\includegraphics[width=\textwidth]{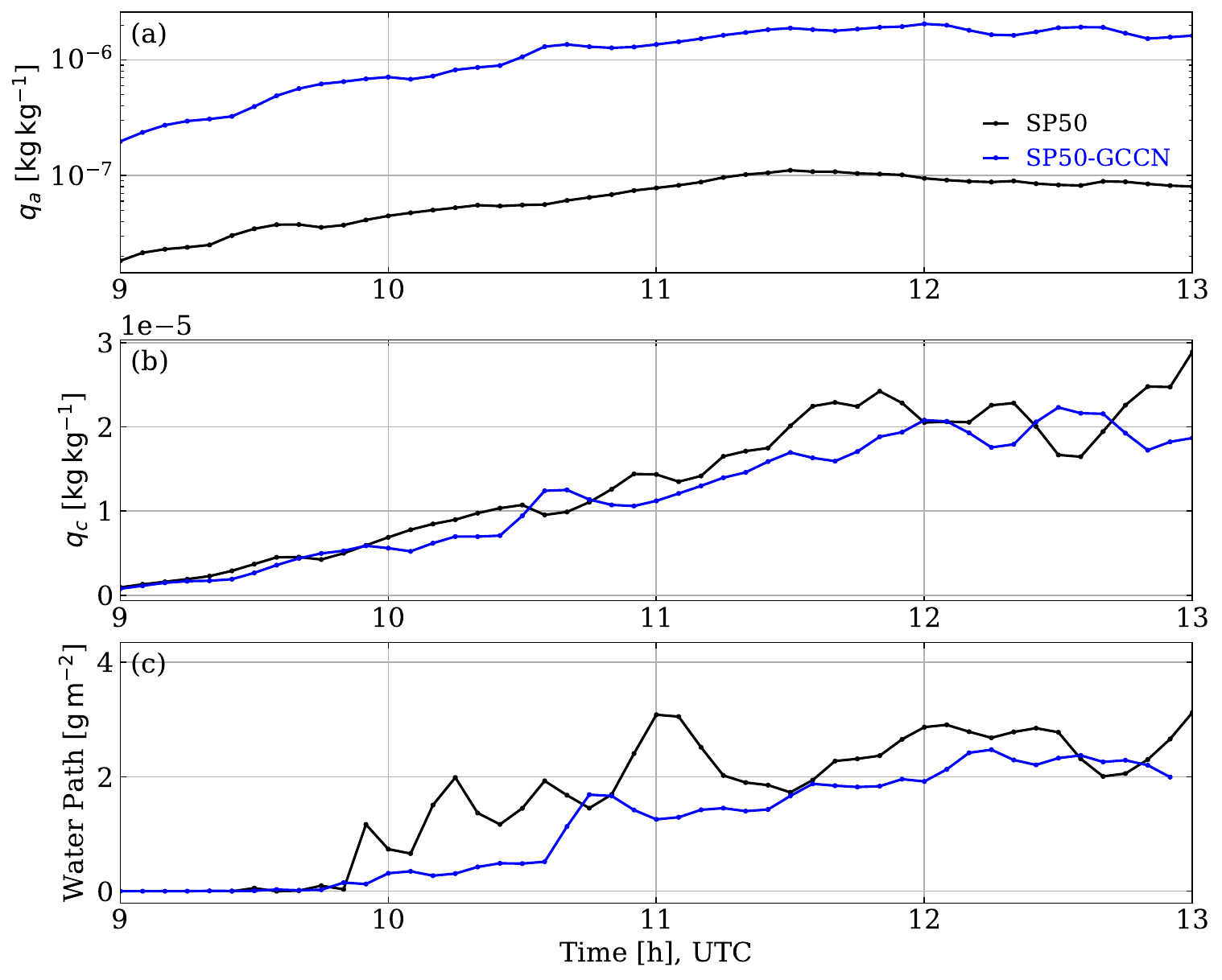}
\end{center}\caption{Time series of liquid water mixing ratios for unactivated wet aerosols ($q_a$) and cloud droplets ($q_c$), averaged below the maximum cloud top height (CTH). Water path is calculated from DSDs with $r \ge 50\, \mu$m to characterize the tail of DSD distribution in \Fig{fig:DSD_comp_5min20210602_SP_dx50m_GCCN}.}
\label{fig:ts_q_below_ctop}
\end{figure*}

To understand the interplay between GCCN, aerosol scavenging, and precipitation
formation, we compare the temporal and spatial evolution of DSDs between simulations SP50 and 
SP50-GCCN. 
During the early stages of cloud development
(10:00--11:00 UTC), the SP50-GCCN simulation shows enhanced concentrations of large
droplets (diameter $ > 100\, \mu$m) at lower cloud levels ($<$ 2000 m) in some snapshots (\cref{fig:DSD_comp}). This early enhancement is consistent with GCCN favoring the initial development of precipitation embryos.
This difference is particularly evident in
\cref{fig:DSD_comp_5min20210602_SP_dx50m_GCCN}, which shows the DSD comparison
at 15-minute intervals during this period. The SP50 and SP50-GCCN spectra overlap across much of the plotted size range (\cref{fig:dsd_comp_5min_diffC20210602_SP_dx50m_GCCN}). The initial
enhancement is short-lived at some levels and does not persist consistently aloft. By 11:00 UTC, the SP50 spectra extend to larger sizes than the SP50-GCCN spectra at 2000--2125 m and 2500--2625 m (\cref{fig:DSD_comp_5min20210602_SP_dx50m_GCCN}(c) and (d)). In
contrast, the SP50-half-$N_a$ simulation (\cref{fig:DSD_comp20210602_SP_dx50m_halfNa}) shows persistent differences
over the common analysis period, with broader DSDs and higher
concentrations of large droplets at several plotted heights and times compared to the control simulation (SP50). To quantify the
evolution of precipitation, we examine the time
series of water content for droplets with radii $\ge 50\, \mu$m, representing the
precipitation tail of the DSD. The SP50-GCCN simulation often shows smaller values of
water path for these droplets than the SP50 simulation (\cref{fig:ts_q_below_ctop}(c)). Differences in the water content of these droplets change sign with time and height (\cref{fig:ts_qc_comp_tail,fig:vp_qc_comp_tail}). The vertical profiles of $N_r$ and $q_r$ for droplets with $r\ge25\,\mu$m in \cref{fig:vp_compare_qr_gkg_nr} also vary with time and height. At 11:00~UTC, SP50-GCCN has lower water content in droplets with $r\ge50\,\mu$m through much of the cloud (\cref{fig:vp_qc_comp_tail}). Over part of the same depth, $N_r$ is higher in SP50-GCCN. This difference is consistent with a shorter large-drop tail at that time.

GCCN exhibit pronounced solute effects (smaller equilibrium vapor pressure over wet aerosol drops), which can promote wet growth before activation. Their larger K\"ohler critical radii allow them to take up substantial water while they are still below the activation threshold.
The SP50-GCCN simulation shows more liquid water in unactivated wet aerosols (\cref{fig:ts_q_below_ctop}(a)) and often slightly less cloud water (\cref{fig:ts_q_below_ctop}(b)), with small, height-dependent differences in $q_v$ (\cref{vp_t_diff_GCCN}).
Competition for water vapor between wet GCCN and activated cloud droplets could contribute to the smaller $q_c$. Less liquid water in cloud droplets would leave less water available for collection and could slow the broadening of the DSD toward raindrop sizes, consistent with the smaller water path in the large-drop tail at some times (\cref{fig:ts_q_below_ctop}(c)). The $N_c$ curves nearly overlap (\cref{fig:ts_cm1_SP_Na}(g)).
Detrainment near cloud top could shorten the time that large droplets spend in cloud and limit their further growth by collection. Sedimentation and evaporation could also contribute to the changing large-drop differences with height.

In addition to aerosol wet growth, precipitation scavenging could affect the evolution of DSDs and rainwater.
GCCN particles, with their larger initial size, may grow
faster through condensation, quickly reaching sizes where collision-coalescence
becomes efficient. This could produce precipitation embryos that grow rapidly and initiate
precipitation earlier than what would occur in the absence of GCCN. However, once
precipitation begins, several processes can interact. The initial
precipitation can remove GCCN and other large-size CCN particles from the system through wet
scavenging.
As precipitation intensifies, smaller background CCN
can also be scavenged, reducing competition for water vapor in activation and allowing all
activated droplets to grow more efficiently. To assess whether enhanced GCCN lead to detectable aerosol depletion, we examine spatiotemporal dry particle size distributions (PSD) averaged over the domain and in clear sky (\cref{fig:asd_comp_everywhere_20210602_SP_dx50m_GCCN,fig:asd_comp_clear_sky_20210602_SP_dx50m_GCCN}). These spectra include the effects of transport and cloud processing. SP50 starts from modes 1--3 of the four-mode fit in \cref{fig:dNdlnD_68412_68880_4modes_0602}. Within each run the dry spectra change little across the plotted times and cloud levels. Together with below-cloud-top $N_a$, they do not support the hypothesis that GCCN accelerate precipitation scavenging enough to cause strong net aerosol depletion at the sampled scales. Locally, collection transfers aerosol solute to drops, and complete evaporation can return aerosol particles to the air.

The overall cloud dynamics and
vertical distribution of water vapor are strongly influenced by the large-scale vertical velocity, as shown by the forcing sensitivity experiments in \cref{fig:lsw}. The GCCN perturbation produces transient differences in the DSD tail. Its impact on the
total accumulated precipitation is minimal in this case.
In contrast, reducing
the overall aerosol concentration (SP50-half-$N_a$) has a much more pronounced
and persistent impact on both DSDs and precipitation rates. With fewer CCN, the
cloud droplets are fewer and have a larger mean radius during early cloud growth (\cref{fig:ts_cm1_SP_Na}(g) and (h)). Sharing the available condensate among fewer droplets favors larger sizes and earlier,
more efficient collision-coalescence. The stronger response to the background CCN perturbation indicates its importance for precipitation efficiency in this case. The limited GCCN effect is consistent with the observations during RICO field campaign \citep{blyth_production_2013} and recent large-eddy numerical simulation results \citep{ dziekan_impact_2021, chandrakar_are_2024}.

\section{Conclusions}

The present study provides new insights into the complex interplay between GCCN, aerosol wet growth, and precipitation formation in marine shallow cumulus clouds. Using LES with a Lagrangian Super-particle microphysics scheme that represents aerosol-turbulence-cloud interactions, we reproduced selected features of the observed DSDs from the ACTIVATE field campaign. The agreement between simulated and observed DSDs in the droplet-size peak and parts of the large-drop tail shows that the model captures features relevant to droplet growth and
precipitation formation in shallow marine cumuli. The remaining biases depend on droplet size and height.

Under the 02 June forcing, the GCCN-enhanced simulation shows an early enhancement of the large-drop tail in the lower cloud. By 11:00~UTC, the tail extends to smaller sizes than in SP50 at some middle and upper levels. Overall, GCCN have a negligible impact on the accumulated precipitation over the common analysis period. Furthermore, the transient spectral changes and the small changes in dry aerosol spectra do not support the hypothesis that GCCN-seeded precipitation embryos trigger a sustained precipitation cascade with enhanced net aerosol removal by scavenging at the sampled scales. Solute-driven wet growth offers a possible explanation for the weak precipitation response. It can favor the formation of precipitation embryos and also increase competition for water vapor, leaving less cloud water available for further growth by collection. The higher $q_a$ and often slightly smaller $q_c$ in the GCCN simulation are consistent with this mechanism. Cloud droplet detrainment near cloud top could further limit the time available for growth.

The background concentration of CCN has a stronger influence on precipitation under the meteorological conditions here. Halving the background aerosol concentration produces an earlier rise in precipitation rate and a more persistent response than enhancing GCCN. The results presented here are also consistent with the recent work of \citet{chandrakar_are_2024}, where they also found limited GCCN effects in well-developed cumulus congestus clouds. The shallow cumulus clouds in our work are far more complex to simulate compared to the well-developed cumulus congestus clouds in \citet{chandrakar_are_2024} due to the fast-evolving boundary layer and different sources of air mass, yet both works found limited GCCN effects on warm rain formation, contrary to the enhancement of precipitation rate found in \citet{cheng_influence_2009}.

The current analysis also shows that large-scale
forcing drives the vertical development of shallow cumuli. While microphysical processes shape the details of droplet growth and precipitation formation, the overall vertical development and lifecycle of shallow cumulus clouds are primarily controlled by large-scale vertical velocity. Therefore, both large-scale and particle-level processes along the energy cascade of turbulence are crucial for representing aerosol-cloud-dynamics interactions.    

The extent to which these findings apply to other regimes with different cloud depths, background CCN concentrations, GCCN sources or vertical distributions, or cloud-base updrafts remains untested. A multi-case study with tracked particles and microphysical process budgets would help evaluate these dependencies.

\clearpage

\acknowledgments

This work was supported through the
ACTIVATE Earth Venture Suborbital-3 (EVS-3) investigation, which is
funded by NASA’s Earth Science Division under project no. NNL19OB08I and NNL24OB07A, managed through the
Earth System Science Pathfinder Program Office.
The Pacific Northwest National Laboratory (PNNL) is
operated for the U.S. Department of Energy by Battelle Memorial Institute
under contract DE-AC05-76RLO1830.
The simulations were performed using resources available through
Research Computing at PNNL. AS acknowledges support from NASA grant 80NSSC19K0442. KKC's contribution was supported by the U.S. NSF National Center for Atmospheric Research, a major facility sponsored by the US National Science Foundation under cooperative agreement No. 1852977, and U.S. Department of Energy grants DE-SC0023151 and DE-SC0024081. We would also like to acknowledge high-performance computing support from the National Energy Research Scientific Computing Center, a U.S. Department of Energy Office of Science User Facility, operated under Contract No. DE-AC02-05CH11231.

\section*{Open Research Section}

The source code used for the simulations of this study, the
CM1 model release 21.0 \citep{bryan2022},
is freely available on \url{https://www2.mmm.ucar.edu/people/bryan/cm1}.
The SDM Lagrangian microphysics code is available via \citet{Sato2018}.
ACTIVATE observational data \citep{activate} are publicly available at \url{https://www.earthdata.nasa.gov/data/projects/activate/data-access-tools}. 
ERA5 reanalysis data \citep{ERA5} are available at \url{https://doi.org/10.24381/cds.adbb2d47}.

\clearpage

\appendix
\input{appendix.tex}

\end{document}

%% file: authors.tex
\authors{
Xiang-Yu Li$^1$,
Hailong Wang$^1$,
Kamal Kant Chandrakar$^2$,
Susanne Glienke$^1$,
Armin Sorooshian$^{3,4}$
}
\affiliation{1}{Pacific Northwest National Laboratory, Richland, WA,  United States}
\affiliation{2}{Mesoscale \& Microscale Meteorology Laboratory, NSF National Center for Atmospheric Research, Boulder, CO,  United States}
\affiliation{3}{University of Arizona, Department of Chemical
and Environmental Engineering, Tucson, AZ, United States}
\affiliation{4}{University of Arizona, Department of Hydrology and Atmospheric Sciences, Tucson, AZ, United States}

%% file: appendix.tex
\section{Fitted aerosol size distribution from the in-situ measurements}

\begin{table*}[ht!]
\caption{Fitted parameters of the aerosol size distribution for the June 02
  case shown in \Fig{fig:dNdlnD_68412_68880_4modes_0602}. Note that $\mu$ is the
  \textit{radius}. $\kappa=0.014$ is assigned to the smallest mode as a low-hygroscopicity proxy. Modes 2--3 and the replacement GCCN mode use $\kappa=0.55$. The SP50-GCCN run replaces mode 3 with an enhanced coarse component based on fitted mode 4: $N_3^{\text{GCCN}}=10N_4=8.3\,\mathrm{cm}^{-3}$, $\mu_3^{\text{GCCN}}=894.0\,\mathrm{nm}$, $\sigma_3^{\text{GCCN}}=1.33$, and $r_{3,\text{max}}=5\,\mu\mathrm{m}$. This is not a pure-NaCl composition assumption. The $60$ nm diameter motivates the first-mode $\kappa$ choice but is not a sharp boundary between the overlapping fitted modes. The coarse-particle selection near $d\ge1\,\mu\mathrm{m}$ is likewise not a boundary between fitted modes.
} 
\centering
\setlength{\tabcolsep}{1pt}
\begin{tabular}{|c|c|c|c|c|c|c|c|c|c|c|c|c|c|c|c|c|} 
\hline
  \multirow{2}{*}{Case} &\multirow{2}{*}{Time, UTC} & \multicolumn{4}{c|}{$N\, ({\rm cm}^{-3})$} & \multicolumn{4}{c|}{$\mu$ (nm)} & \multicolumn{4}{c|}{$\sigma$} & \multirow{2}{*}{$\bar{N}_{\rm a}\, ({\rm cm}^{-3})$} & \multirow{2}{*}{$\bar{N}_{\rm fit}\, ({\rm cm}^{-3})$} & \multirow{2}{*}{PE} \\
\cline{3-14}
			&  & $N_1$ & $N_2$ & $N_3$ & $N_4$ & $\mu_1$& $\mu_2$& $\mu_3$ & $\mu_4$&$\sigma_1$& $\sigma_2$ & $\sigma_3$ & $\sigma_4$& & & \\
\cline{3-14}
\hline
  0602 & 19:00:12-19:08:00 & 498 &  204 &  3.04 &0.83 & 23.7 & 98.5 &  415.1 & 894.0 &1.62 & 1.38 &  1.23 & 1.33 & 707 & 728 & $2.9\%$ \\
\hline
\multicolumn{14}{p{0.3\textwidth}}{}
\end{tabular}
\label{tab:fit}
\end{table*}

\begin{figure}[ht!]\begin{center}
\includegraphics[width=0.48\textwidth]{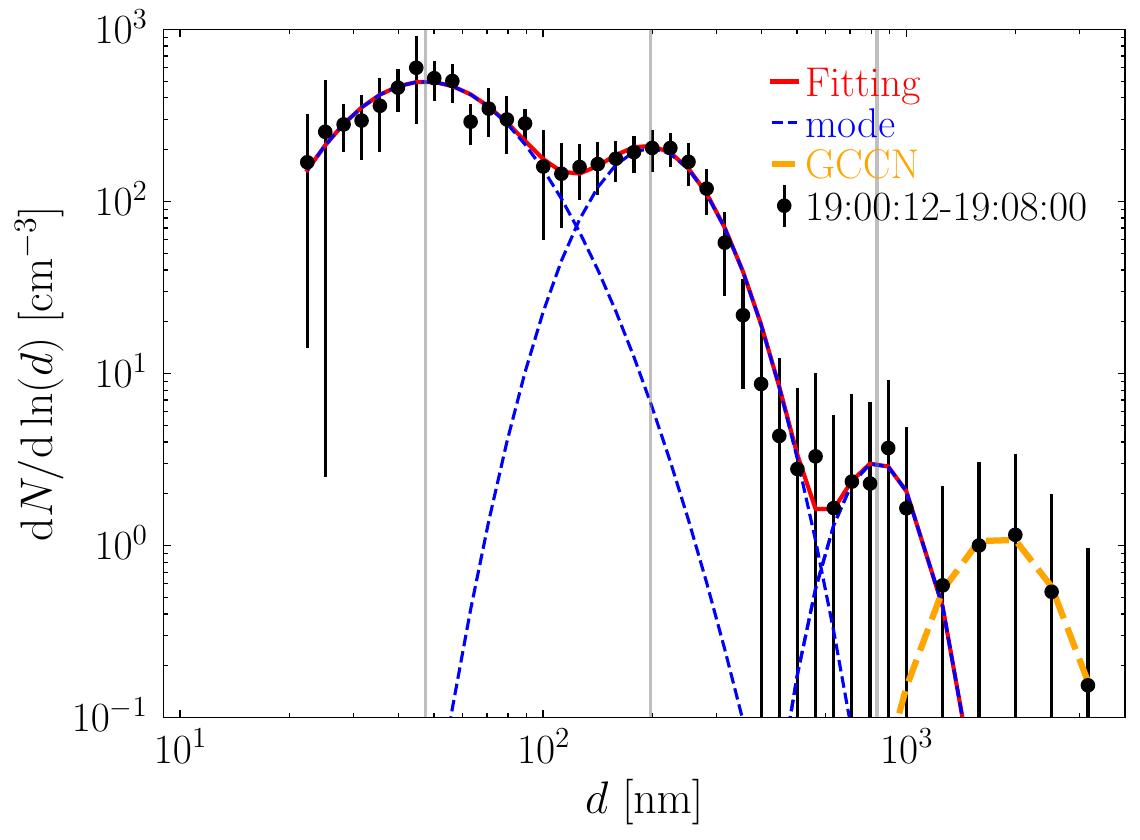}
\end{center}\caption{Aerosol size distributions (black dots) obtained from SMPS
and LAS measurements for the June 02 case during the 19:00:12--19:08:00 UTC afternoon below-cloud-base flight leg.
The error bars indicate $\pm\sigma$ deviation from the time-averaged aerosol
size distribution during a BCB flight leg.
The red curve represents the final fitted size distribution. The dashed blue
curves represent log-normal fitting of individual modes. Fitted parameters are
listed in \Tab{tab:fit}. Only particles with $d\ge 20$ nm are used for the
fitting. This time-averaged spectrum was fitted to construct the model aerosol input. No unique cloud-base height or instantaneous cloud-base spectrum is defined by this figure.  
}
\label{fig:dNdlnD_68412_68880_4modes_0602}
\end{figure}

\clearpage
\section{Forcing experiments and cloud profile comparison}

\begin{table*}[ht!]
\caption{List of CM1 + Morrison scheme (constant $N_c$) simulations for the 02
June 2021 case to test the drivers of shallow cumuli development. The
large-scale vertical velocity \wls for both thermodynamics and dynamics
and thermodynamics advective tendencies (i.e. $\partial \theta /\partial t$ or
$\partial q_v/\partial t$) are tested. The Rayleigh damping is applied to
$u\&v\&\theta$ above 6 km. The RRTMG radiative forcing scheme, Coriolis force,
 and time varying ERA5
HF(t) are used. The domain size is $L_x = L_y =  6400$ m  with $dx=100$ m and
$L_z = 6400$ m with $dz=25$ m. No nudging is applied. The comparison of vertical profiles are shown
in \Fig{fig:lsw}. These three cases correspond to the forcing-sensitivity experiments discussed in Section 3.1 of the main text.}
\centering
\setlength{\tabcolsep}{1pt}
\begin{tabular}{|c|c|c|} 
\hline
Simulation & \wls & $\theta\, (q_v)$ tendencies\\
\hline
CM1\_noTendency\_0\wls & \xmark &  \xmark \\ 
CM1\_Tendency\_0\wls & \xmark& \checkmark \\ 
CM1\_noTendency\_\wls &\checkmark & \xmark  \\ 
\hline
\multicolumn{3}{p{0.3\textwidth}}{}
\end{tabular}
\label{tab:drivers}
\end{table*}

\begin{figure*}[ht!]\begin{center}
\begin{overpic}[width=\textwidth]{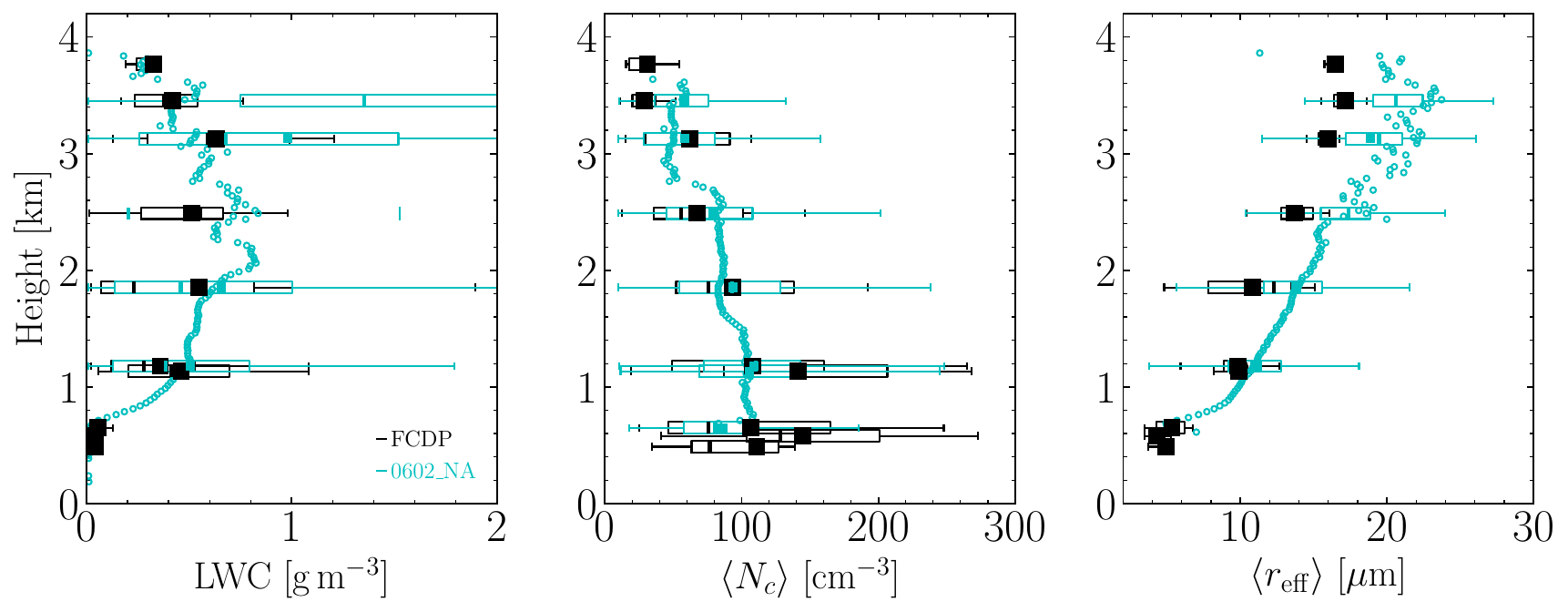}\put(6, 42){(a)}\put(38, 42){(b)}\put(70, 42){(c)}\end{overpic}
\end{center}\caption{Comparison of vertical profiles of LWC, $\langle N_c
\rangle$, and $\langle r_{\rm eff} \rangle$ between the Ctr LES listed in \Tab{tab:runs})
and the FCDP measurements (black). 
A threshold of  $\text{LWC}=0.01\, \rm{g\, m}^{-3}$, effective diameter $d_{\rm eff}=3.5\,\mu{\rm m}$ and $N_c=10\, \rm{cm}^{-3}$ is applied to both
the LES and the FCDP data.
For the LES,
only grid cells within clouds are averaged
to obtain the vertical profile.
The corresponding mean vertical profile of LWC, $\langle N_c
\rangle$, and $\langle r_{\rm eff} \rangle$
is obtained by averaging three snapshots of LES output (30 minutes apart).
We only used above cloud base (ACB) and below cloud top (BCT) flight legs.
The data are binned at those heights with a
residual range of $\pm 50\, {\rm m}$ such that at least one model layer is
counted at the height of each flight legs.
Smaller residual ranges do not
affect the statistics.
In the box-and-whisker plot, the binned data extends horizontally
from the 25th (Q1, l.h.s wall of the box) to the 75th (Q2, r.h.s wall of the box)
percentile with the median represented by the splitting line inside
the box, the mean represented by solid squares inside the box, the minimum ($Q_{\rm min}$) and maximum ($Q_{\rm max}$) values represented by the left and right end
of whiskers, respectively,
and the outliers (values larger than $Q_{\rm max}+1.5(Q2-Q1)$ and smaller
than the $Q_{\rm min}-1.5(Q2-Q1)$) represented by open circles.
Here $Q$ denotes values of a quantity (i.e., LWC, $\langle N_c \rangle$,
and $\langle r_{\rm eff} \rangle$).
}
\label{FCDP_0602_L2}
\end{figure*}

\clearpage
\section{Droplet size distributions and sampling sensitivity}

\begin{figure*}[ht!]\begin{center}
\includegraphics[width=\textwidth]{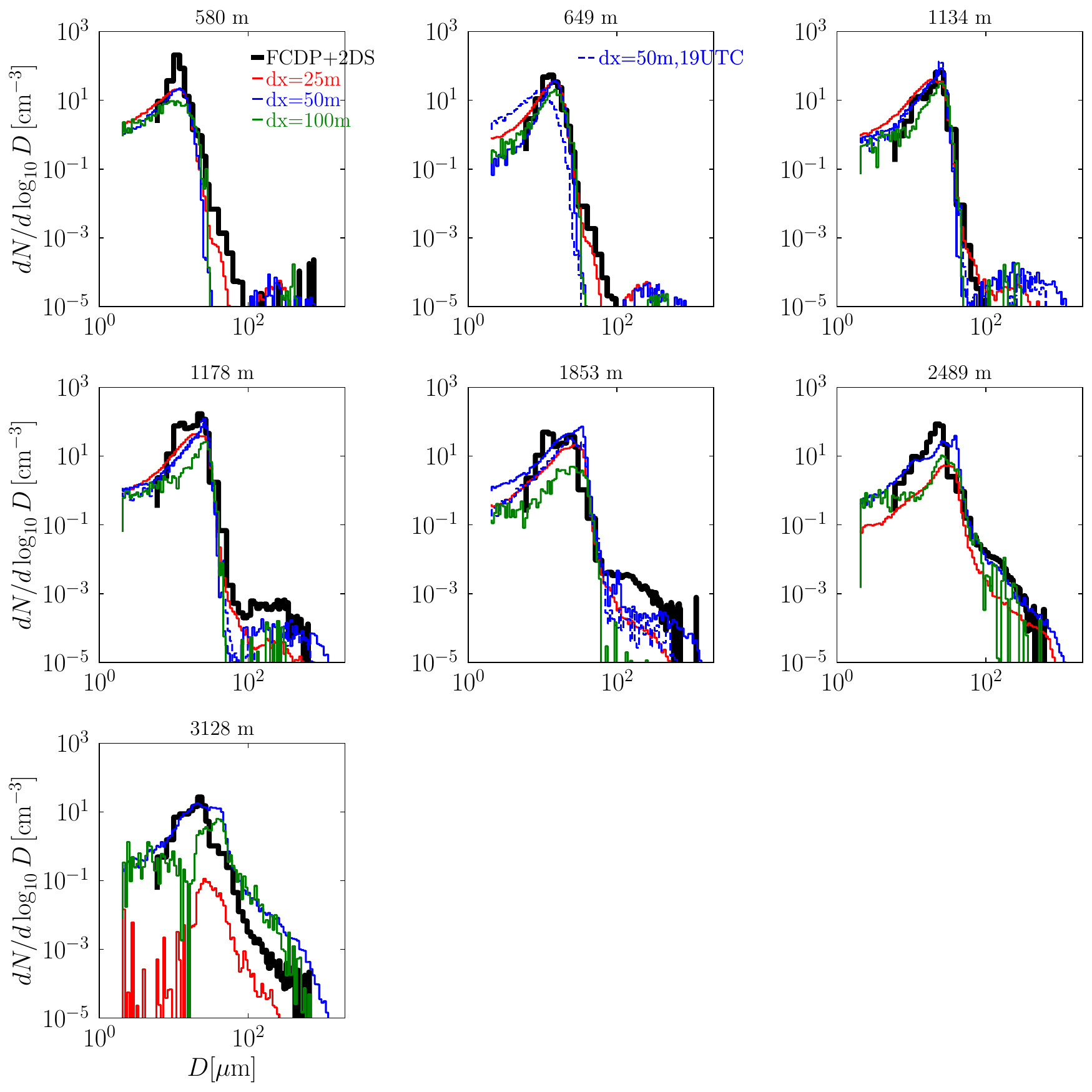}
\end{center}\caption{Same as \Fig{fig:DSD_FCDP_new_46800s_600sAve_20210602_SP_dx50m} but with $w\ge 1$ m/s as an additional filter for DSD.
}
\label{fig:DSD_FCDP_w1_25200s_2snapshots_with19UTC}
\end{figure*}

\begin{figure*}[t!]\begin{center}
\includegraphics[width=\textwidth]{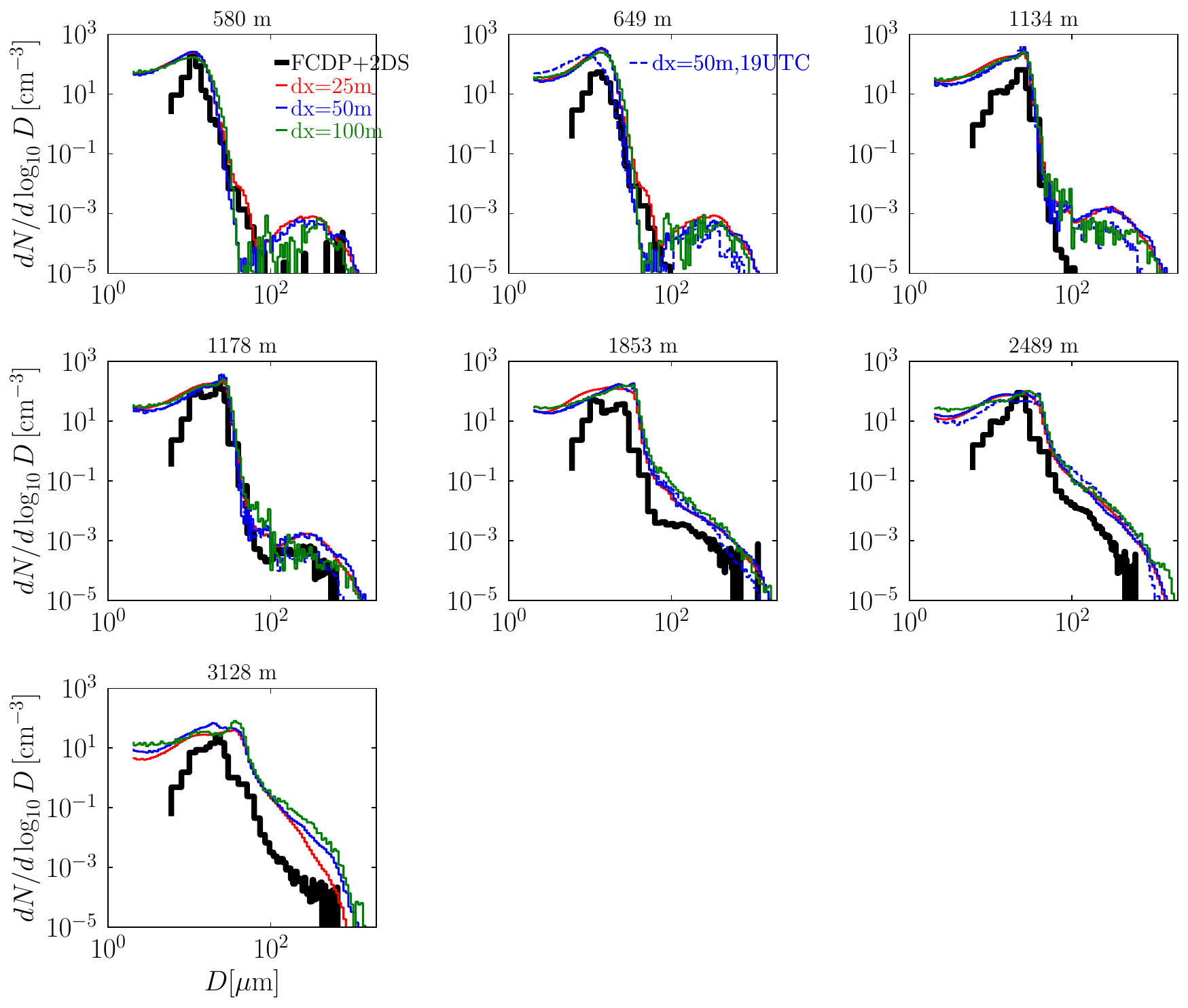}
\end{center}\caption{Same as \Fig{fig:DSD_FCDP_new_46800s_600sAve_20210602_SP_dx50m} but \textbf{without} $w$ filter for DSD.
}
\label{fig:DSD_FCDP_dx_25200s_2snapshots_with19UTC}
\end{figure*}

\begin{figure*}[t!]\begin{center}
\includegraphics[width=\textwidth]{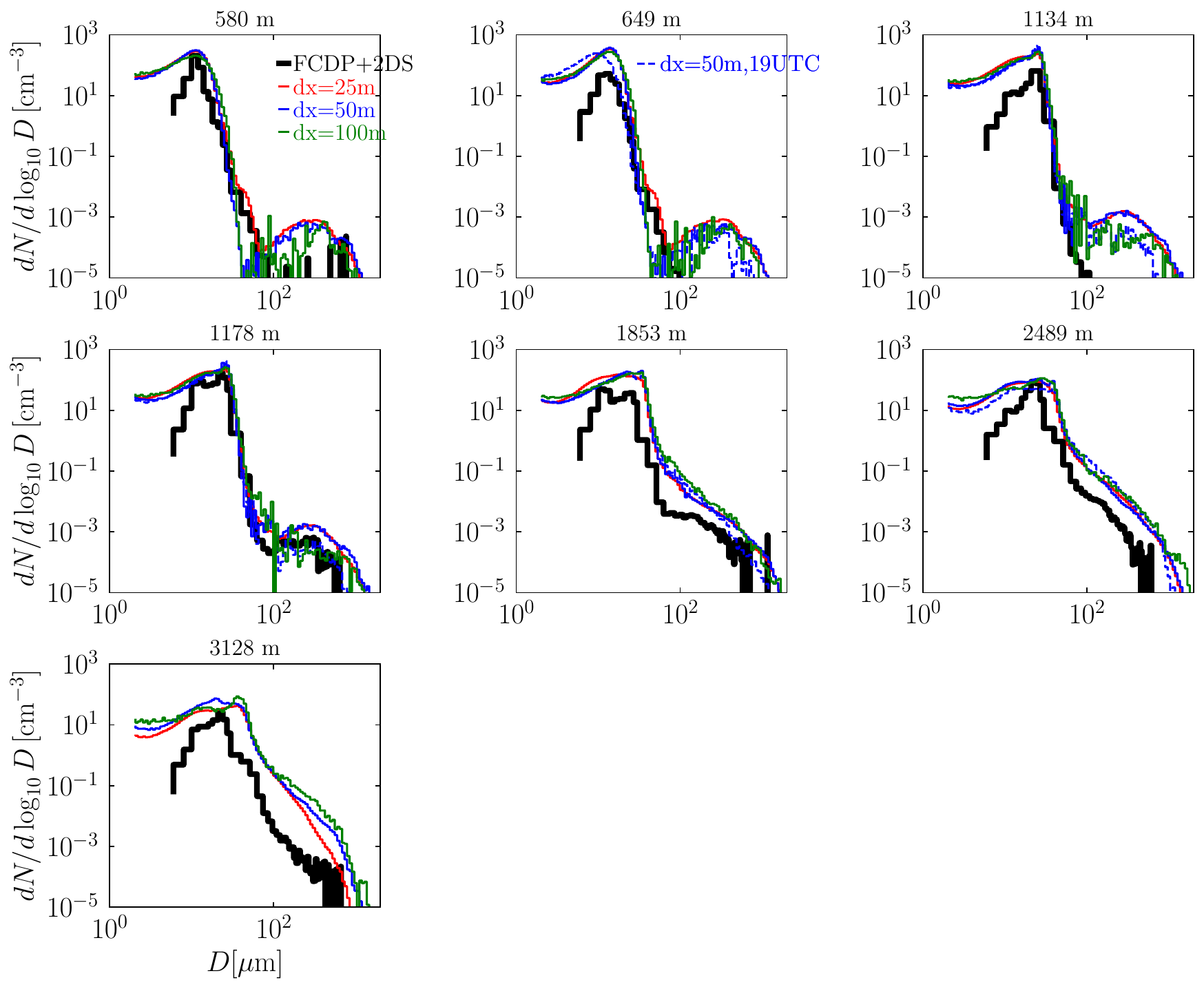}
\end{center}\caption{Same as \Fig{fig:DSD_FCDP_new_46800s_600sAve_20210602_SP_dx50m} but \textbf{without} the $w$ filter and with an additional LWC selection.
}
\label{fig:DSD_FCDP_LWC2_25200s_2snapshots_with19UTC}
\end{figure*}

\begin{figure*}[t!]\begin{center}
\begin{overpic}[width=0.48\textwidth]{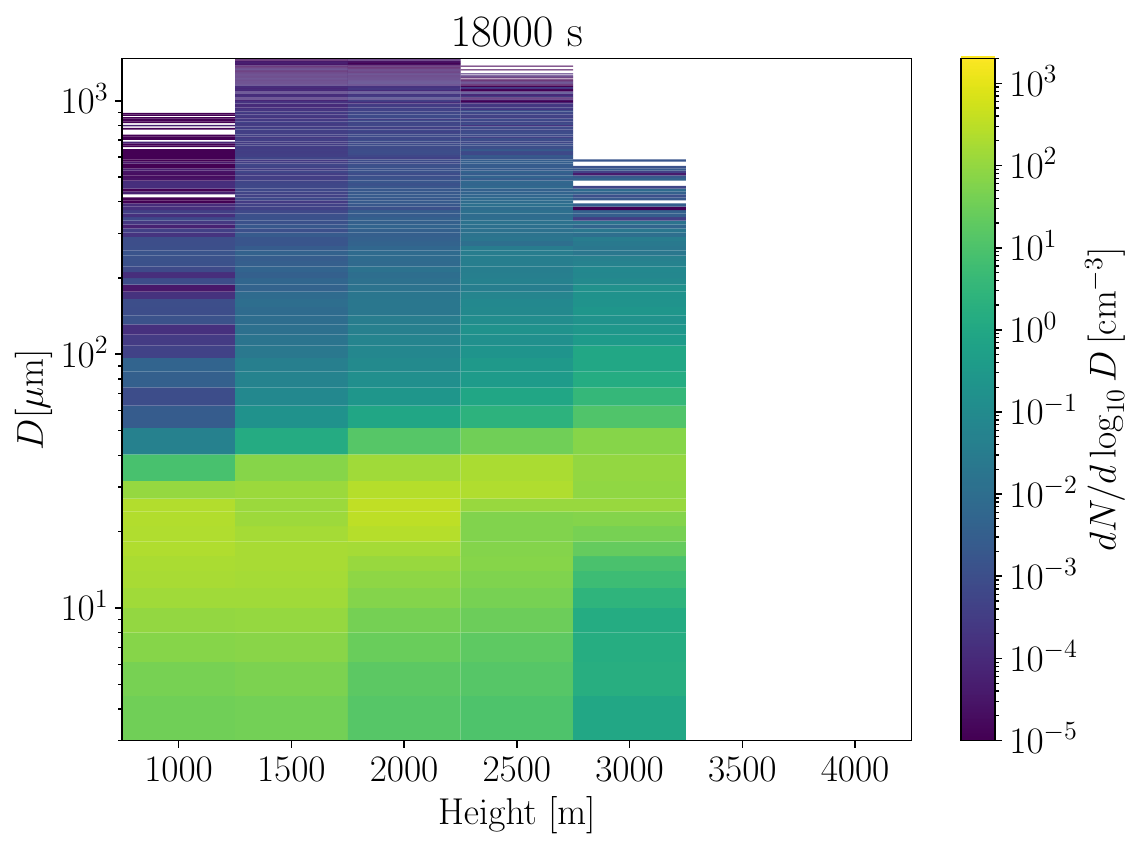}\end{overpic}
\begin{overpic}[width=0.48\textwidth]{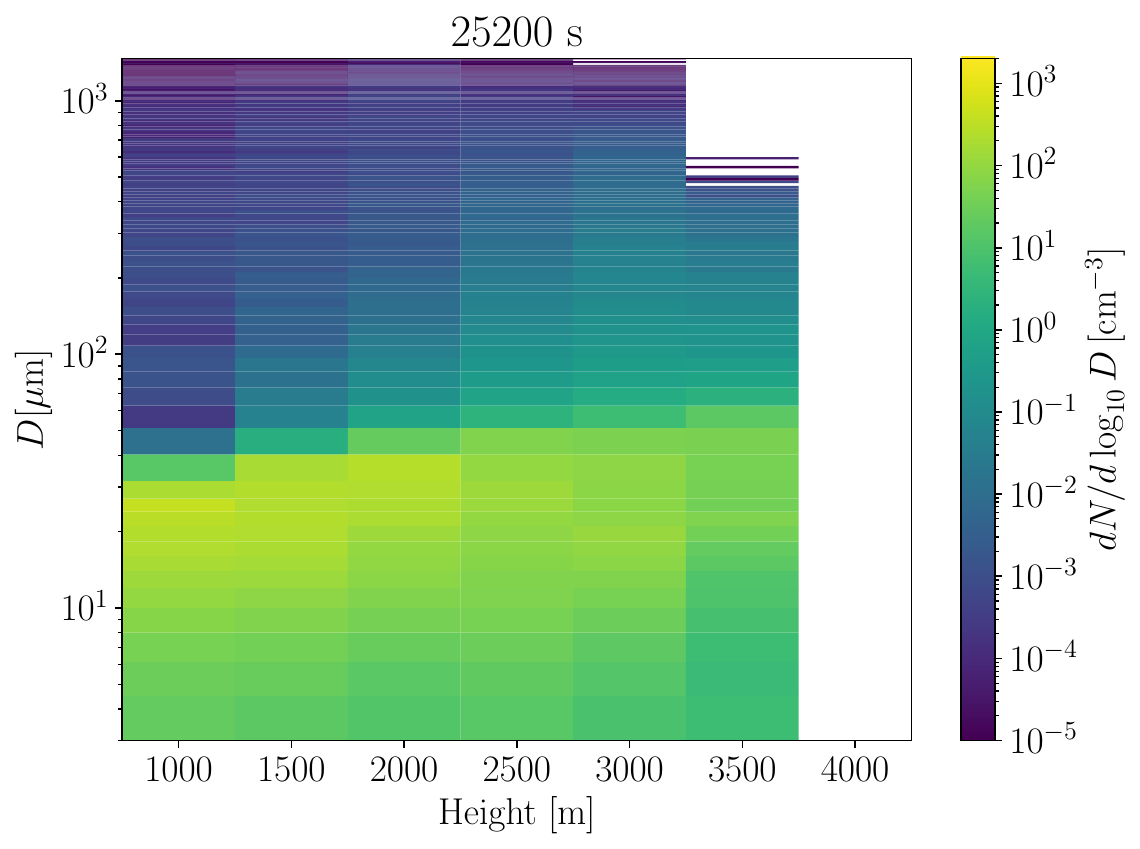}\end{overpic}
\begin{overpic}[width=0.48\textwidth]{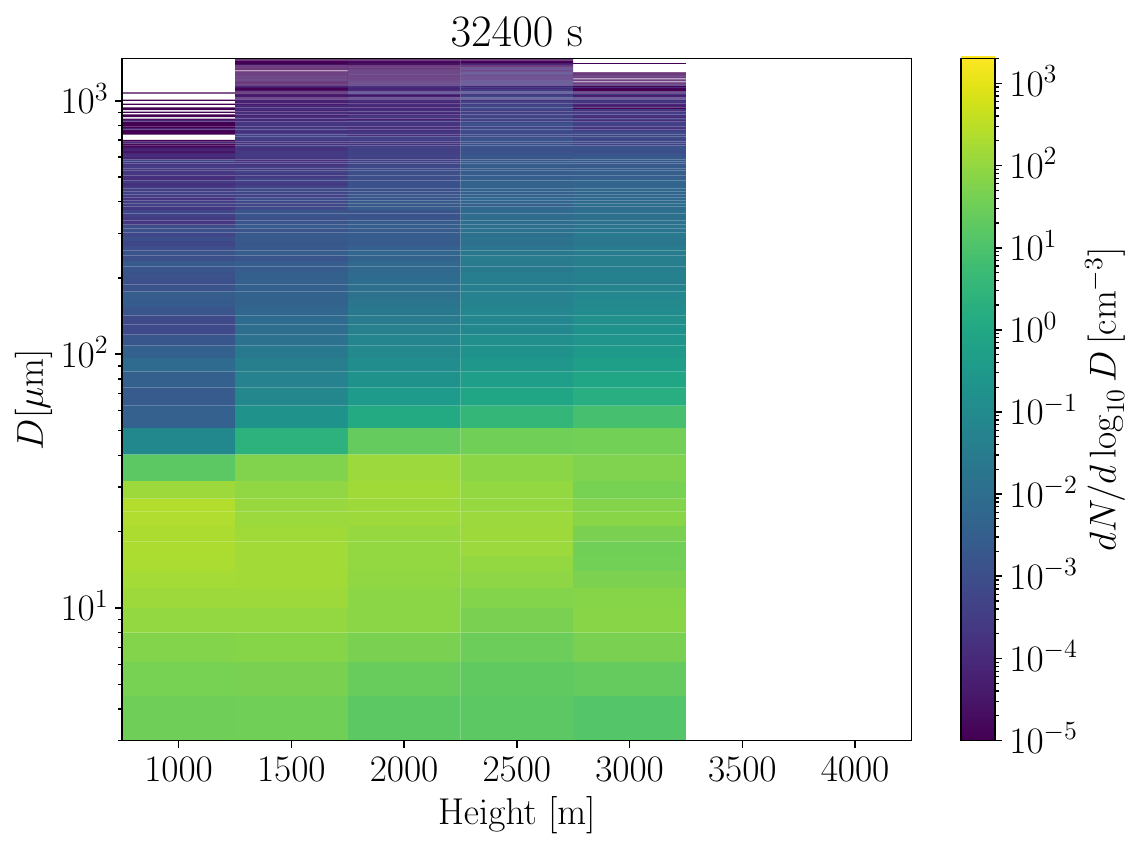}\end{overpic}
\begin{overpic}[width=0.48\textwidth]{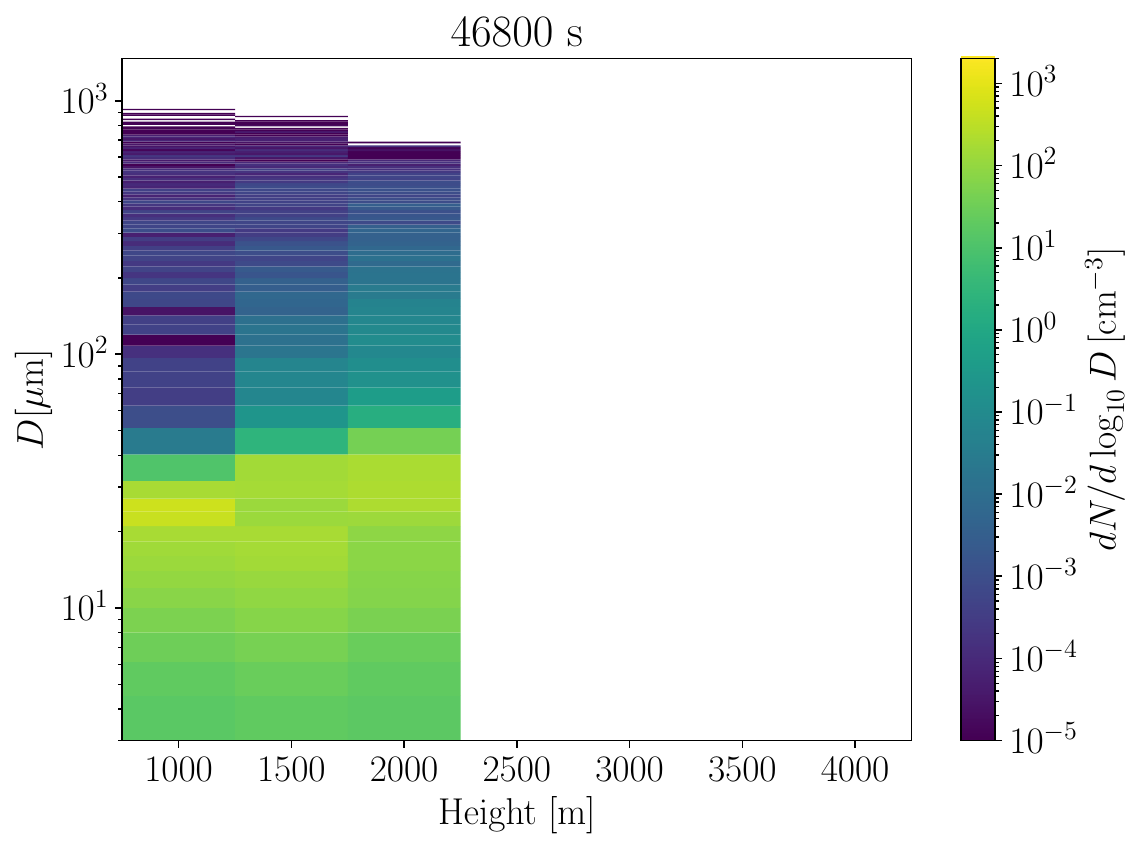}\end{overpic}
\end{center}\caption{Vertical structure of DSD of the Ctr simulation in
  \Tab{tab:runs}. The line plot is shown in
  \Fig{fig:DSD_h_new_46800s20210602_SP_dx50m}.   
}
\label{fig:DSD_hcontour_20210602_SP_dx50m}
\end{figure*}

\begin{figure*}[t!]\begin{center}
\begin{overpic}[width=0.48\textwidth]{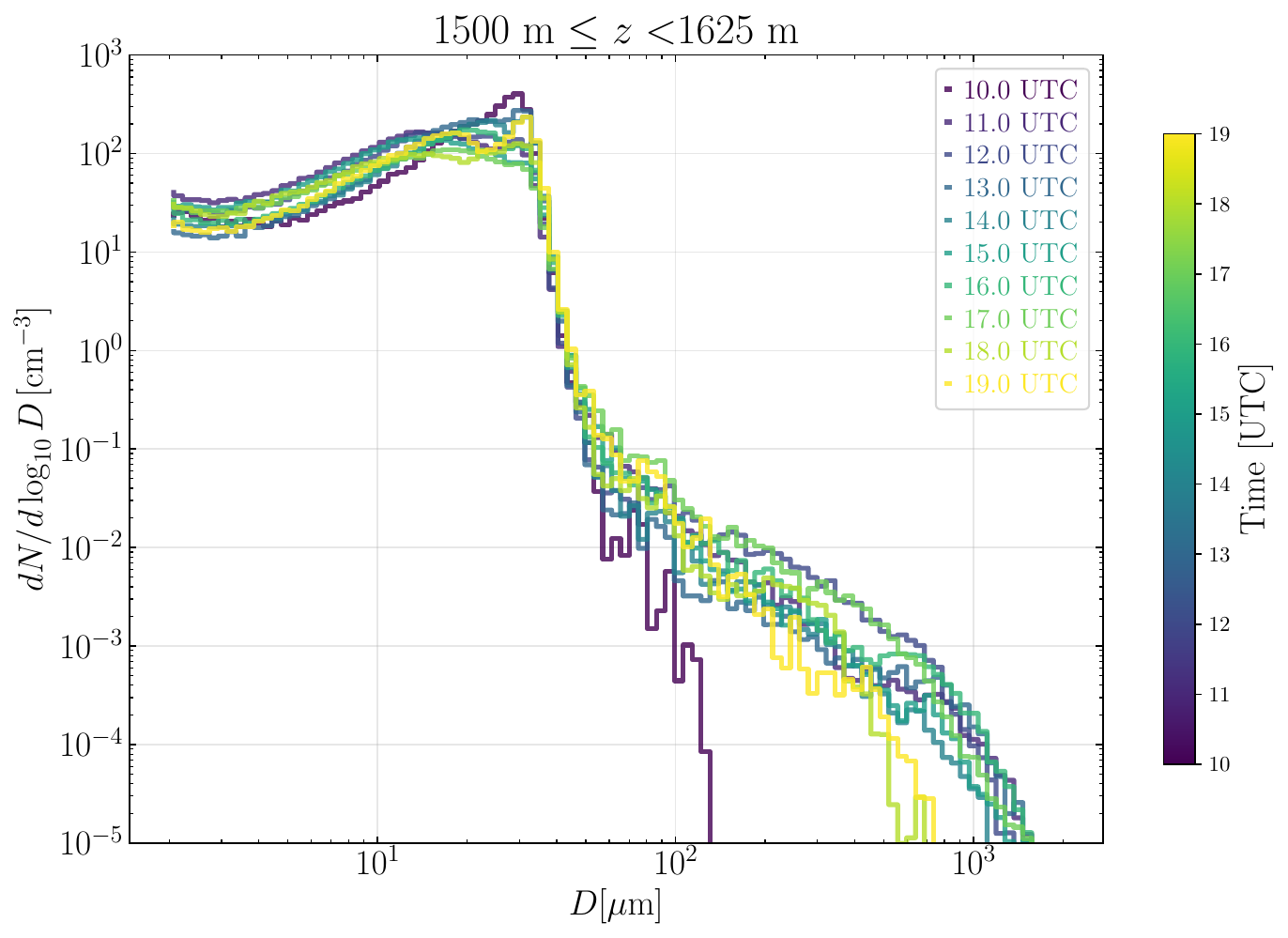}\end{overpic}
\begin{overpic}[width=0.48\textwidth]{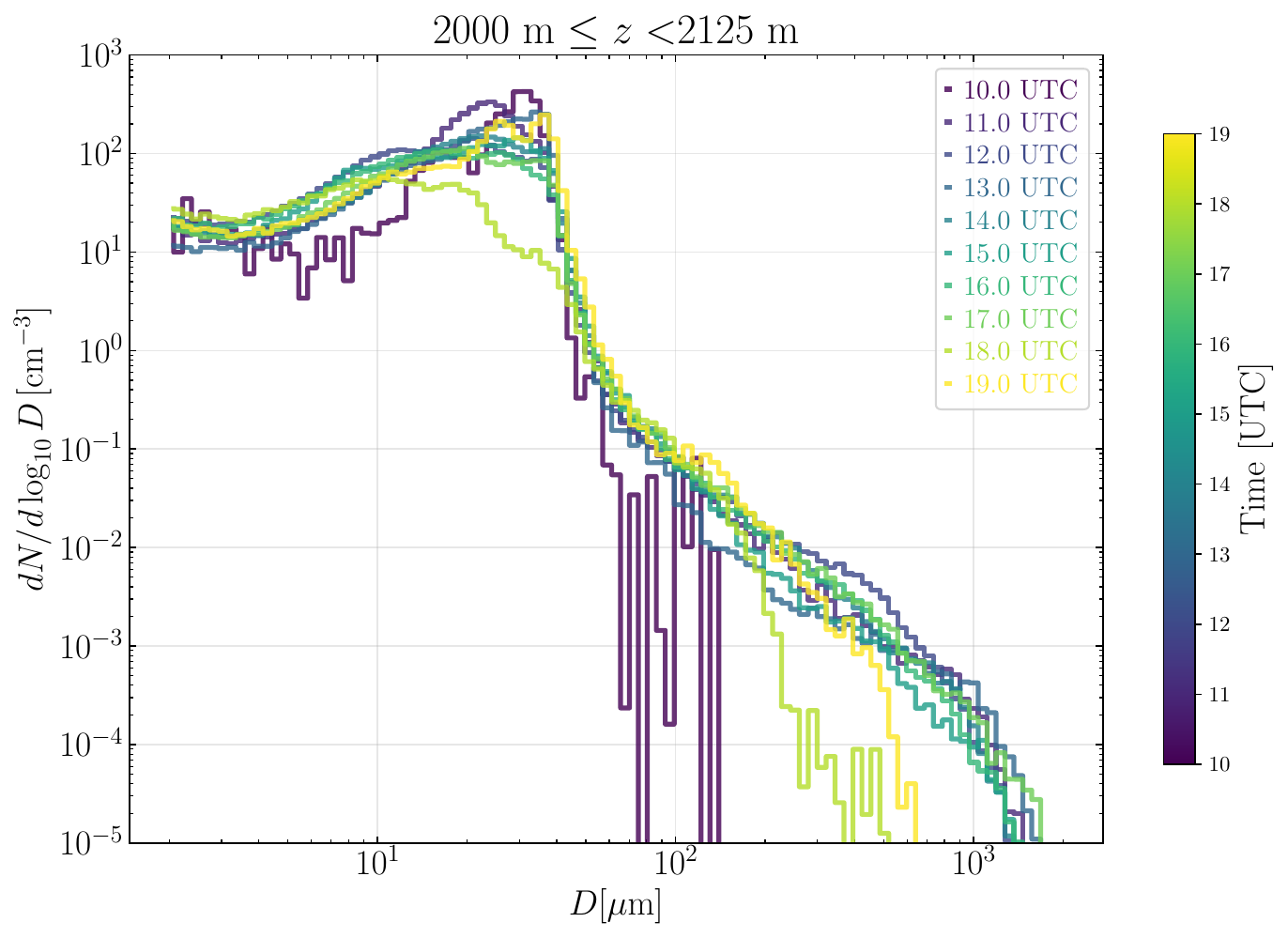}\end{overpic}
\begin{overpic}[width=0.48\textwidth]{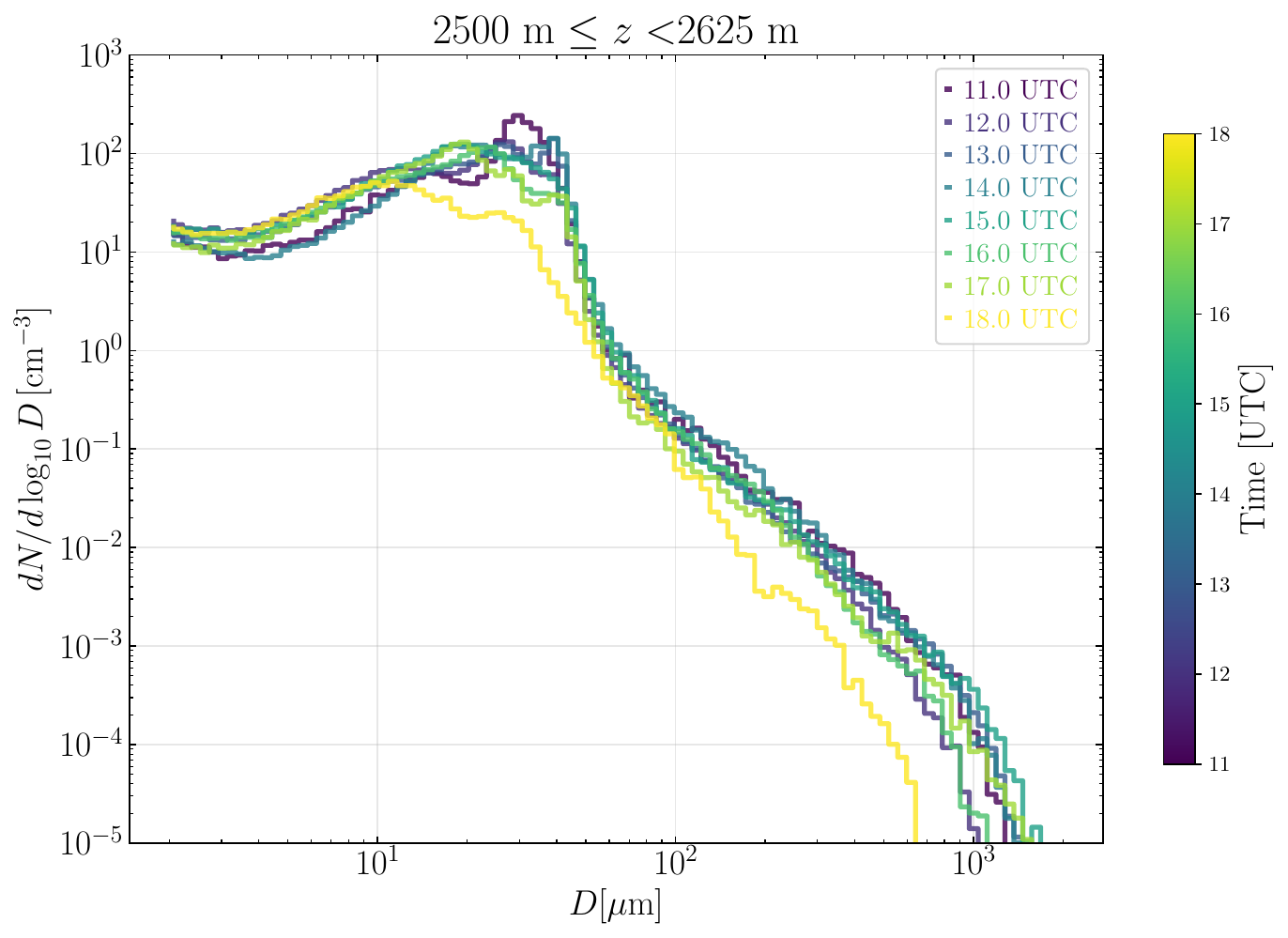}\end{overpic}
\begin{overpic}[width=0.48\textwidth]{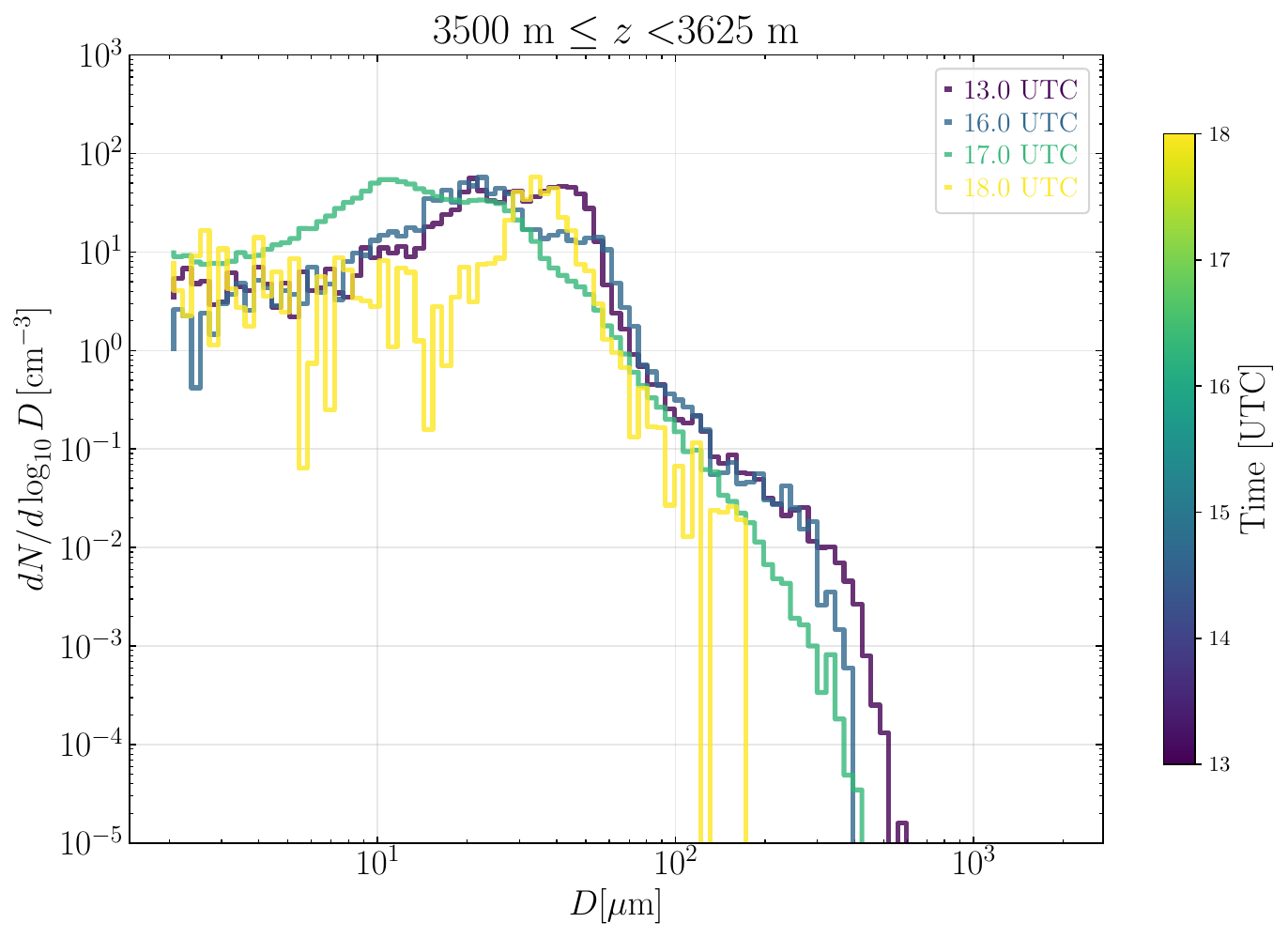}\end{overpic}
\end{center}\caption{Time evolution of DSD at different heights of
  simulation SP50 in \Tab{tab:runs}. The same conditions as in
  \Fig{fig:DSD_FCDP_new_46800s_600sAve_20210602_SP_dx50m} are used for
  averaging the DSD in all figures unless stated otherwise. The contour plot of the DSD is shown in \Fig{fig:DSD_time_new_contour_3500-3625m20210602_SP_dx50m}.
}
\label{fig:DSD_time_new_3500-3625m20210602_SP_dx50m}
\end{figure*}

\begin{figure*}[t!]\begin{center}
\begin{overpic}[width=0.48\textwidth]{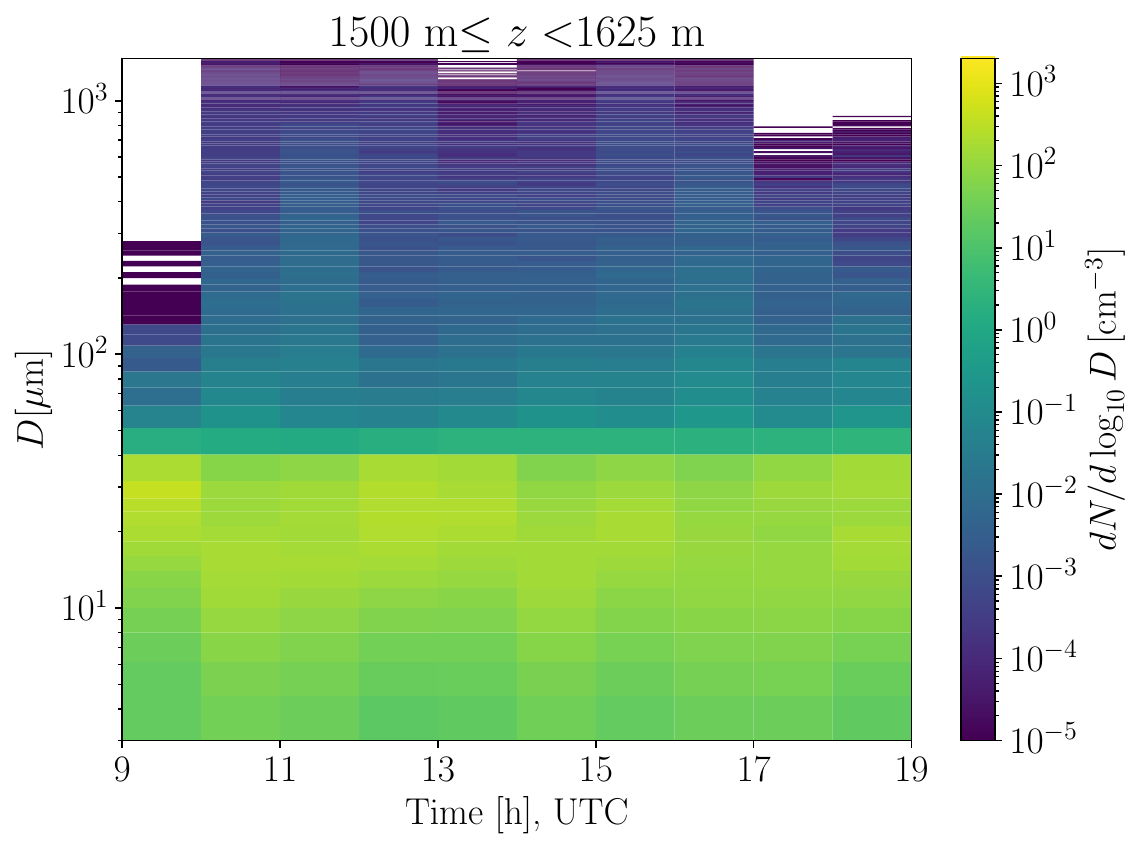}\end{overpic}
\begin{overpic}[width=0.48\textwidth]{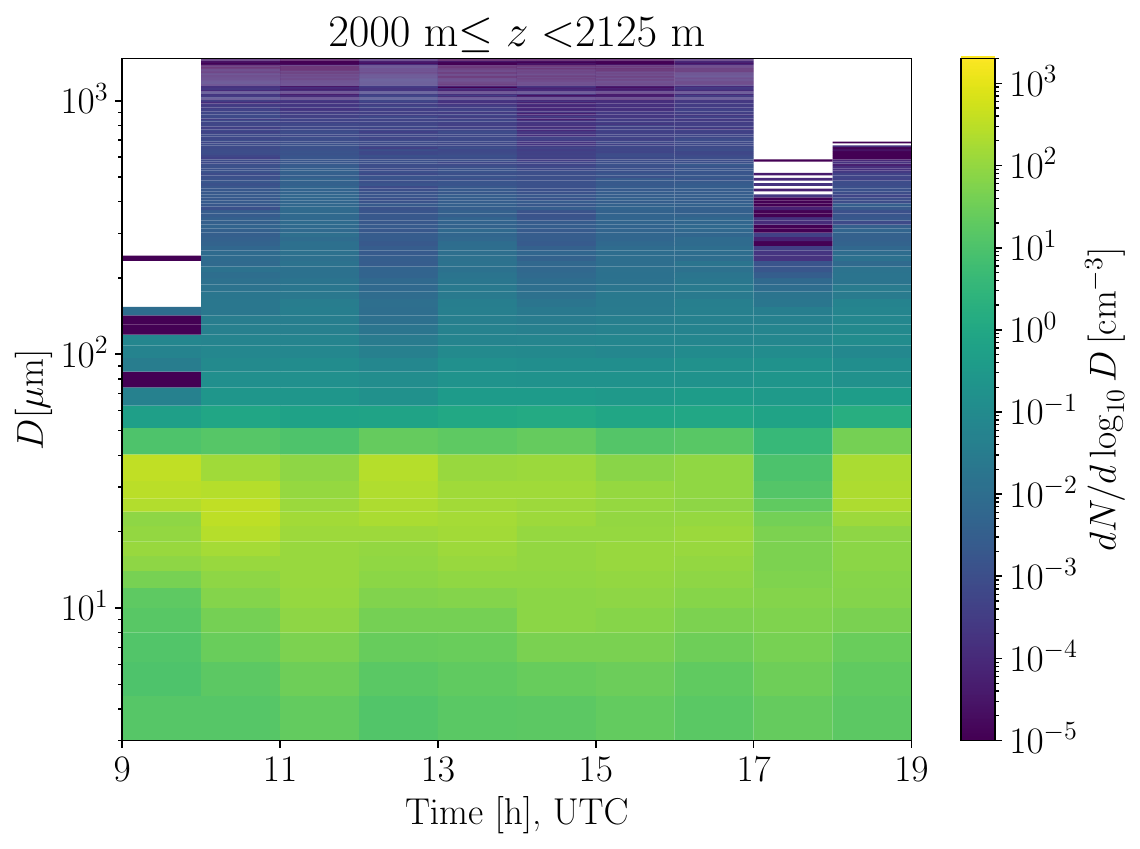}\end{overpic}
\begin{overpic}[width=0.48\textwidth]{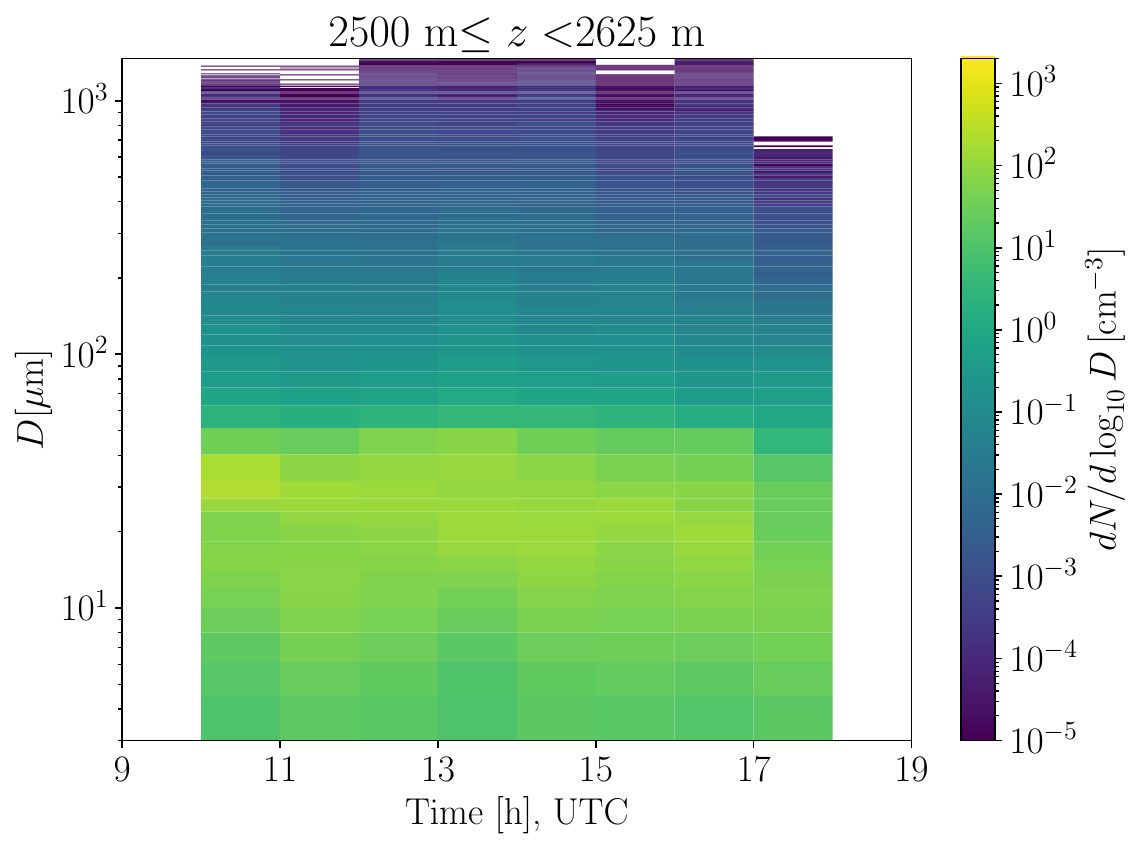}\end{overpic}
\begin{overpic}[width=0.48\textwidth]{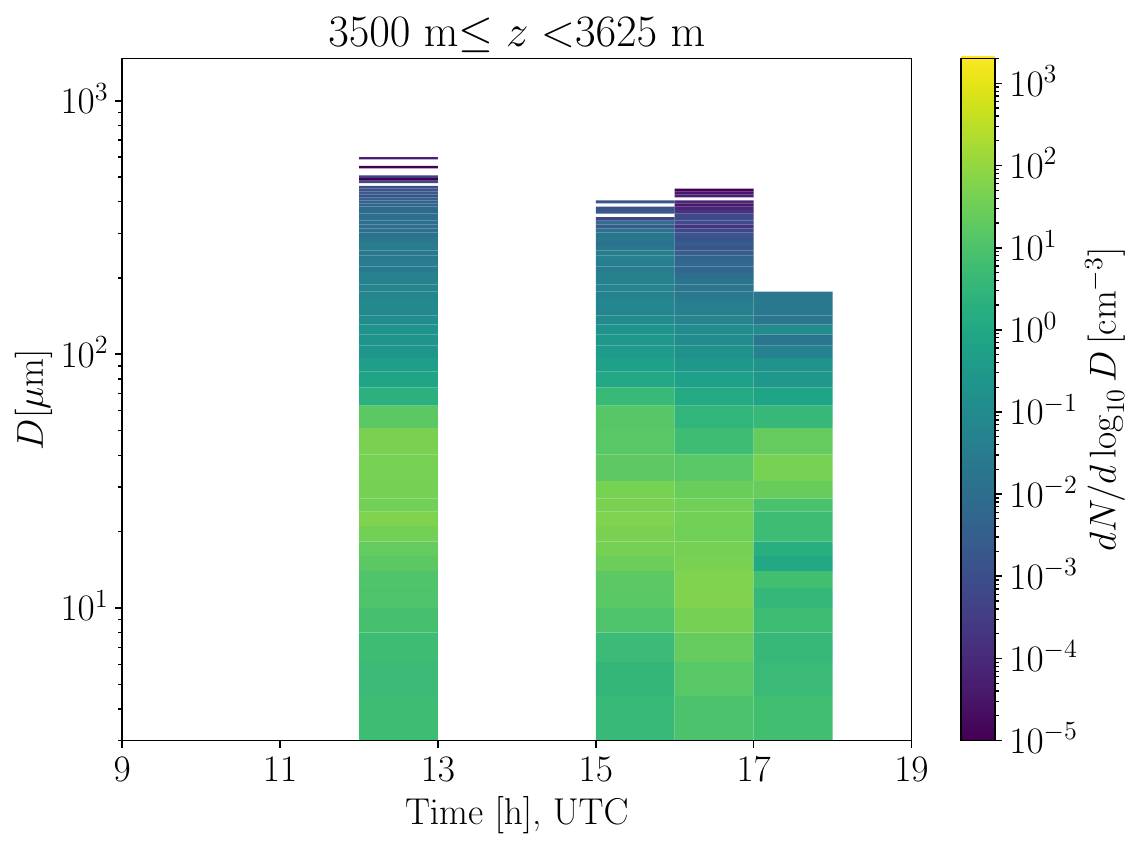}\end{overpic}
\end{center}\caption{Time evolution of DSD at different height of the Ctr
  simulation in \Tab{tab:runs}. The same conditions as in
  \Fig{fig:DSD_FCDP_new_46800s_600sAve_20210602_SP_dx50m} are used for
  averaging the DSD in all figures unless stated otherwise. The line plot of the DSD is shown in \Fig{fig:DSD_time_new_3500-3625m20210602_SP_dx50m}.
}
\label{fig:DSD_time_new_contour_3500-3625m20210602_SP_dx50m}
\end{figure*}

\clearpage
\section{Aerosol sensitivity and precipitation}

\begin{figure*}[ht!]\begin{center}
\begin{overpic}[width=\textwidth]{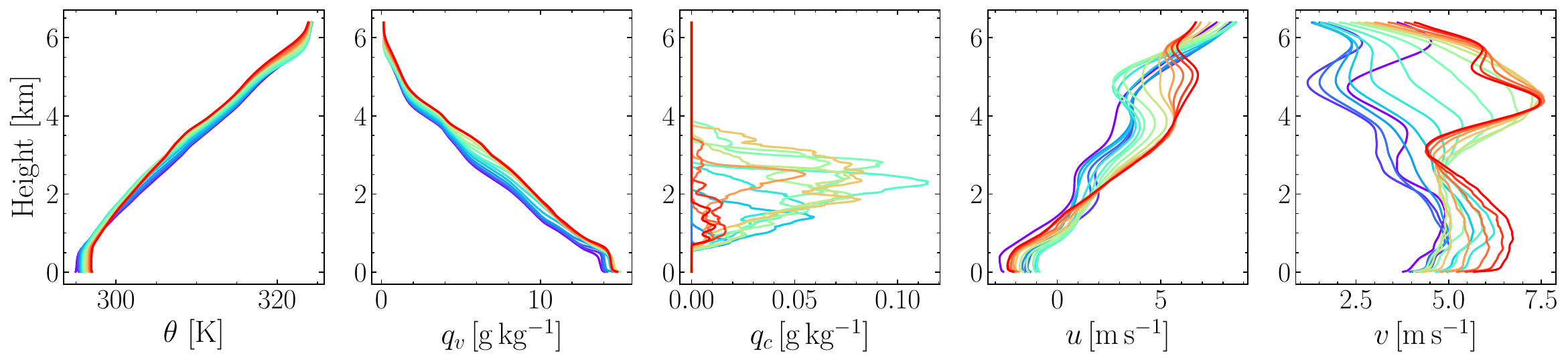}\end{overpic}
\end{center}\caption{Meteorology states of the control (SP50) simulation. This figure provides the time-evolving vertical profiles of the principal thermodynamic and dynamic state variables for the super-particle control run used as the reference for the aerosol-sensitivity experiments in the main text.  Purple to red:  06:00-19:00 UTC every hour.
}
\label{fig:vp_cm1_20210602_SP_dx50m}
\end{figure*}

\begin{figure*}[ht!]\begin{center}
\begin{overpic}[width=\textwidth]{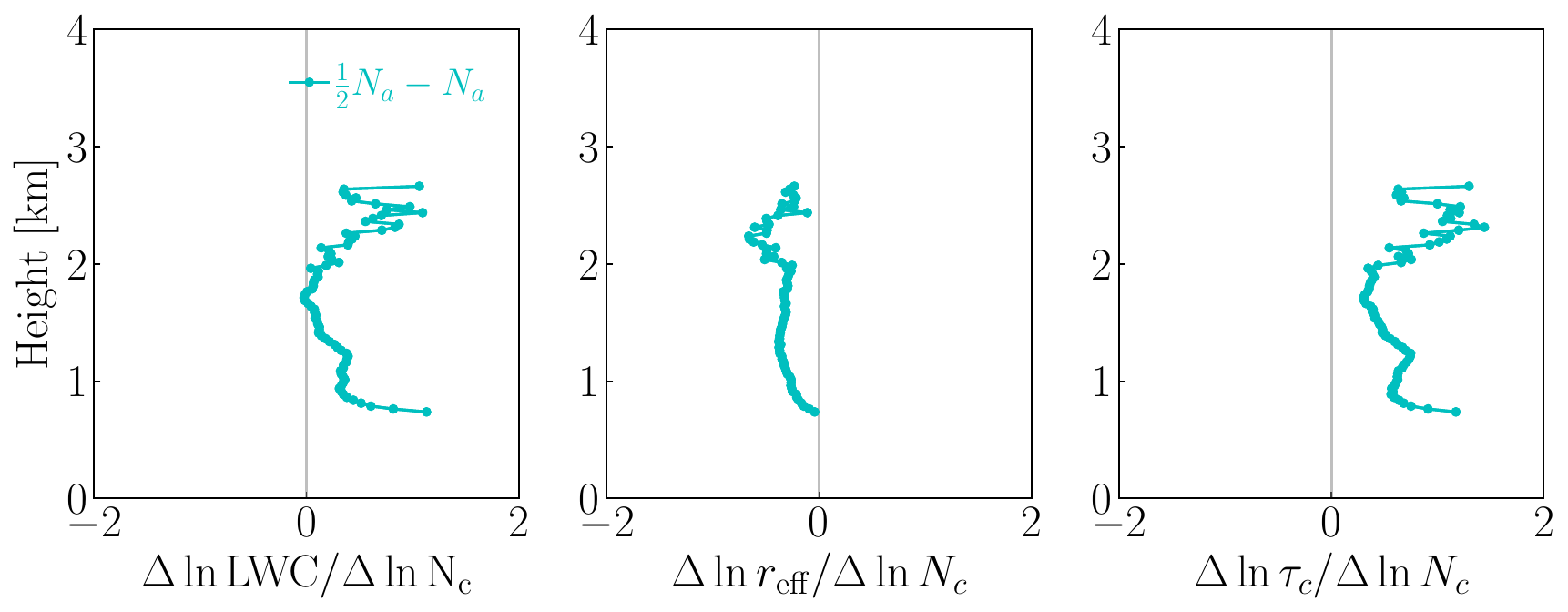}\end{overpic}
\end{center}\caption{Aerosol--cloud-interaction summary of the vertical profiles for the 02 June 2021 ACTIVATE case. This figure is provided as supplementary context for the observed and simulated profile comparisons discussed in the main text.}
\label{vp_box_aci_0602}
\end{figure*}

\begin{figure*}[t!]\begin{center}
\begin{overpic}[width=0.48\textwidth]{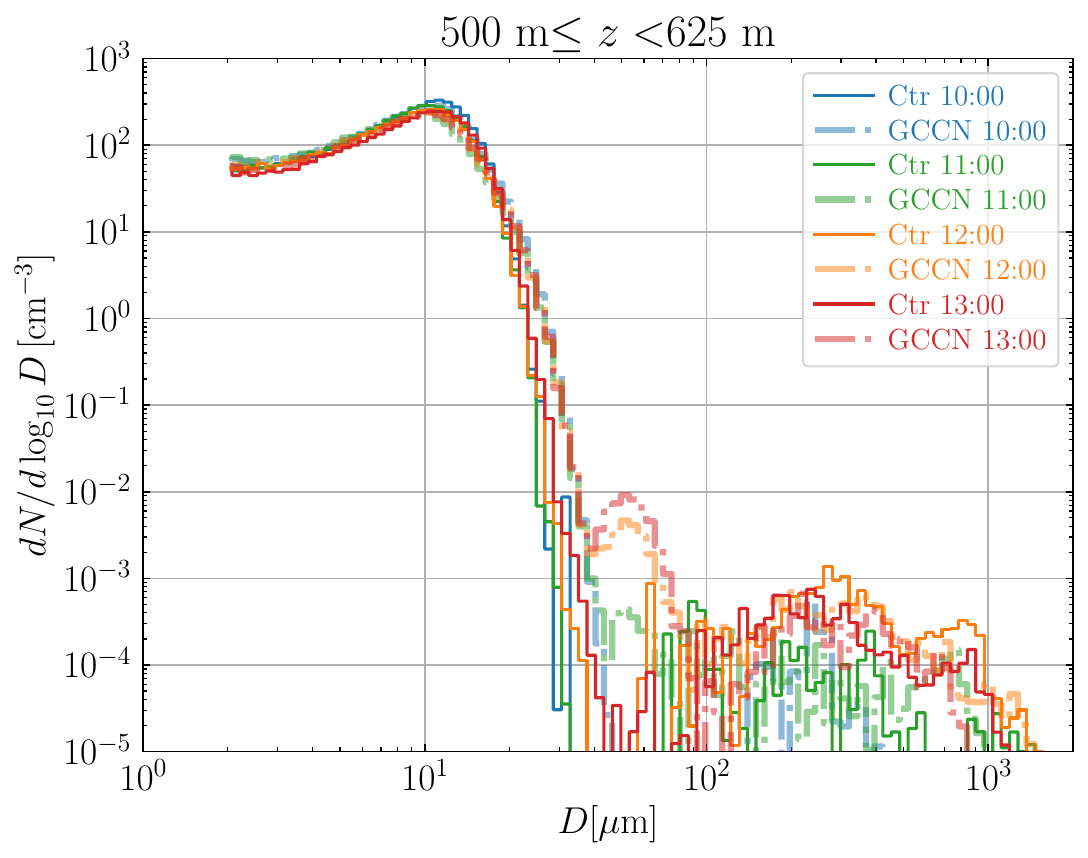}\end{overpic}
\begin{overpic}[width=0.48\textwidth]{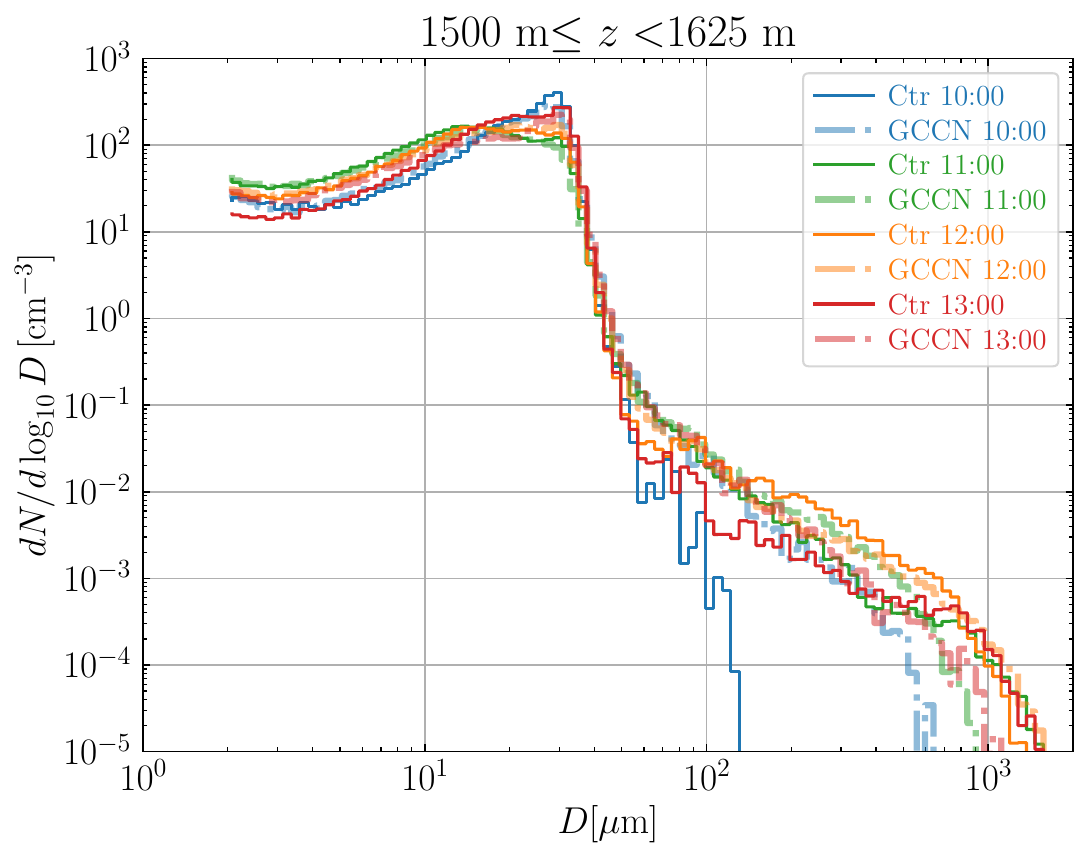}\end{overpic}
\begin{overpic}[width=0.48\textwidth]{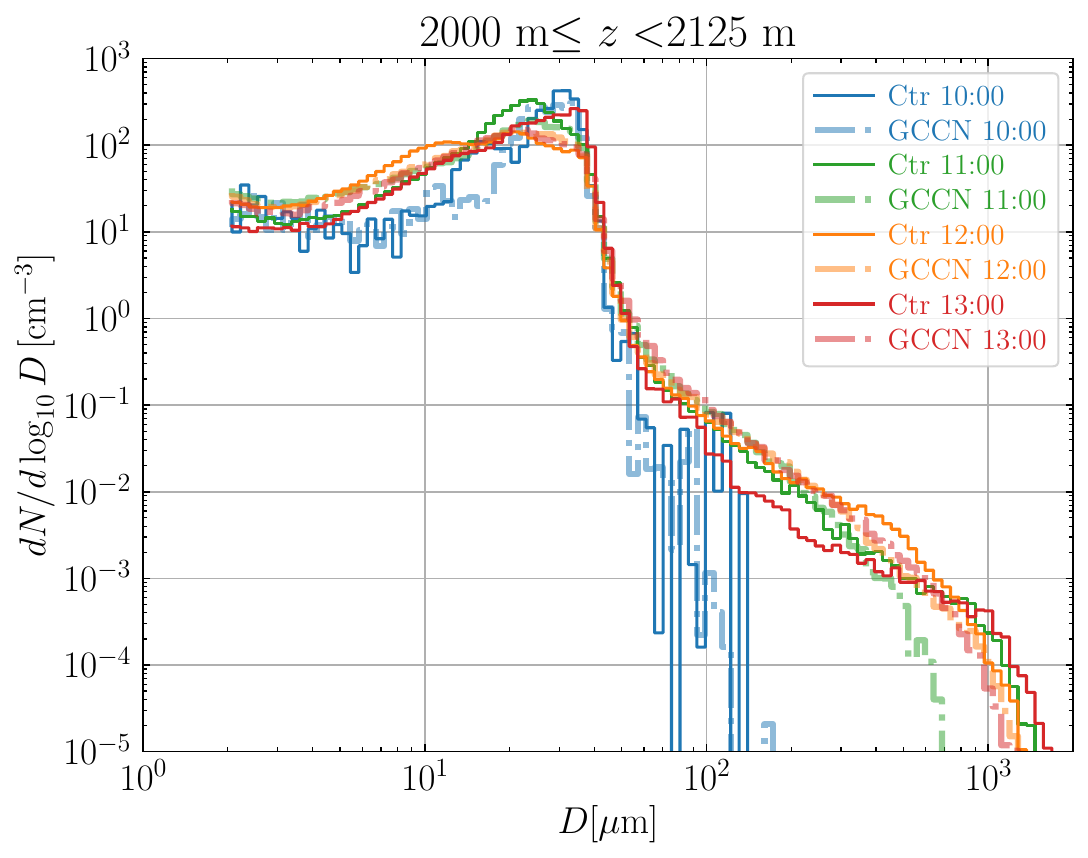}\end{overpic}
\begin{overpic}[width=0.48\textwidth]{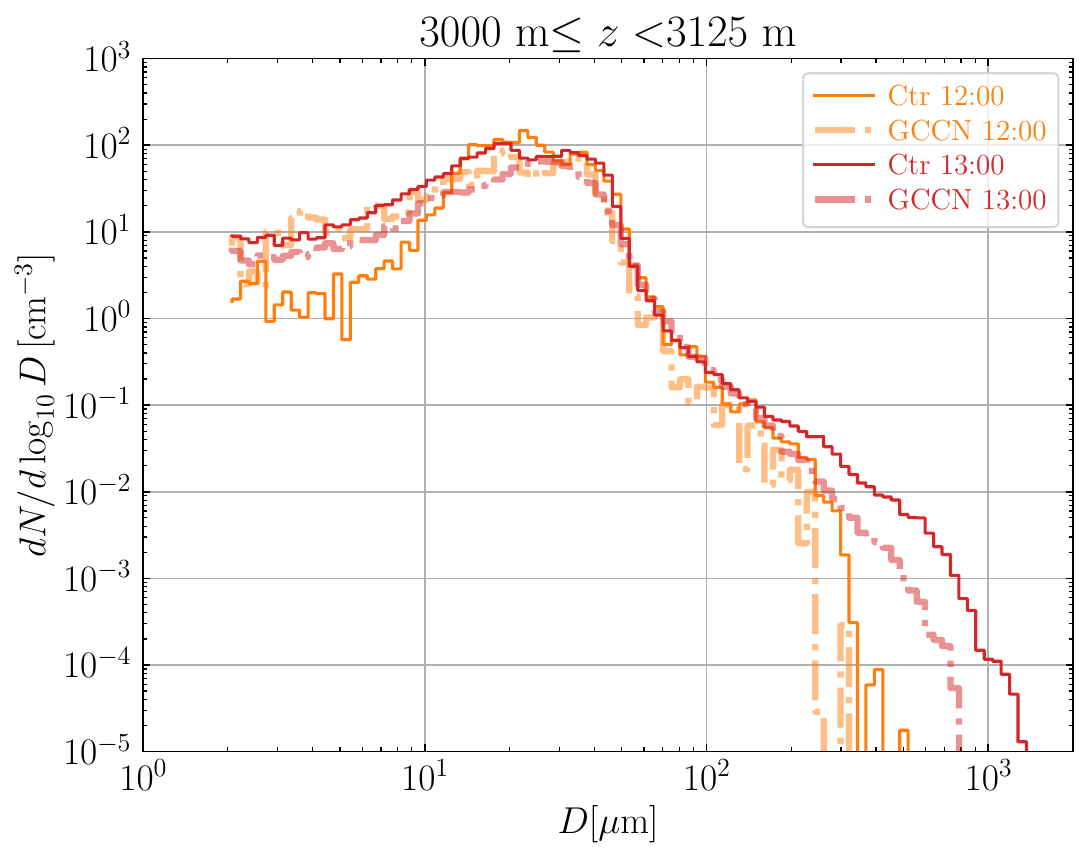}\end{overpic}
\end{center}\caption{Effect of GCCN on the evolution of DSD shown by a comparison between
  the Ctr (SP50, thin solid lines) and GCCN (SP50-GCCN, thick dashed lines) simulations at different heights. DSD evolution at finer time
  interval is shown in \Fig{fig:DSD_comp_5min20210602_SP_dx50m_GCCN}. Differences appear in the early lower-cloud large-drop tail and vary with height and time.
}
\label{fig:DSD_comp}
\end{figure*}

\begin{figure*}[t!]\begin{center}
\begin{overpic}[width=0.48\textwidth]{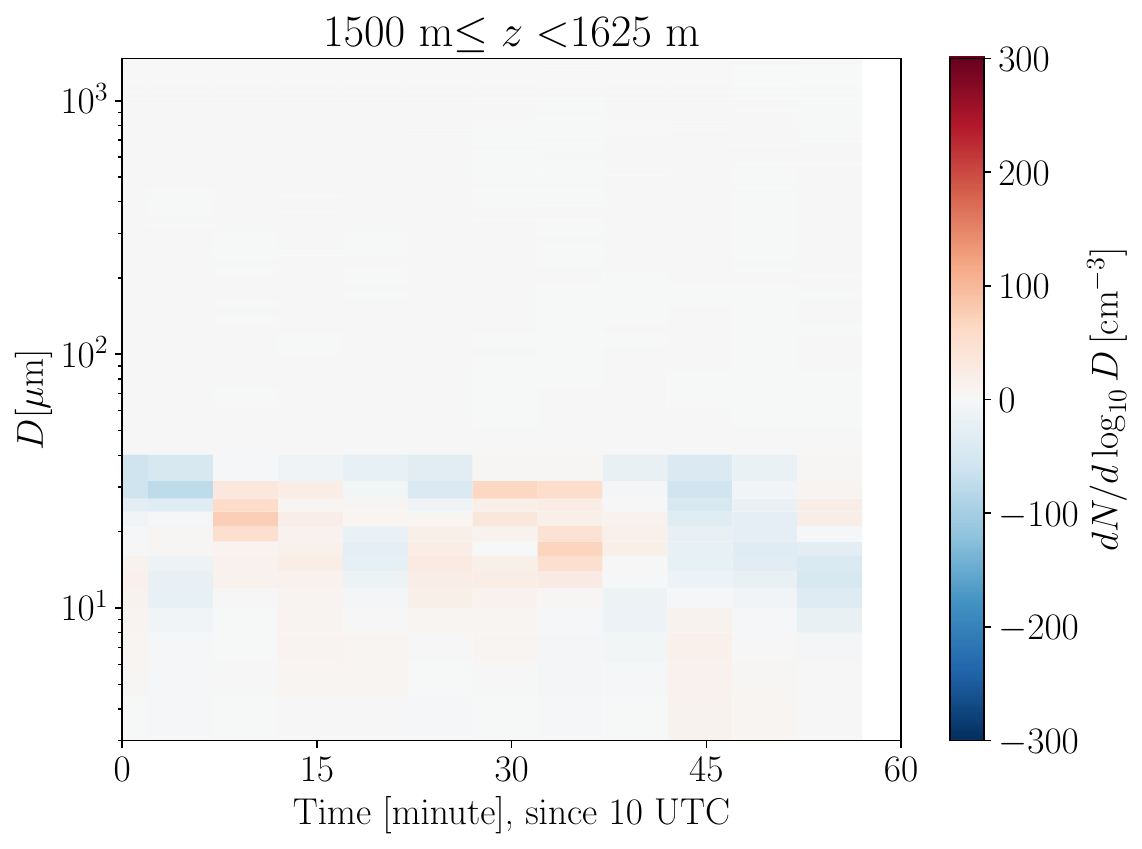}\end{overpic}
\begin{overpic}[width=0.48\textwidth]{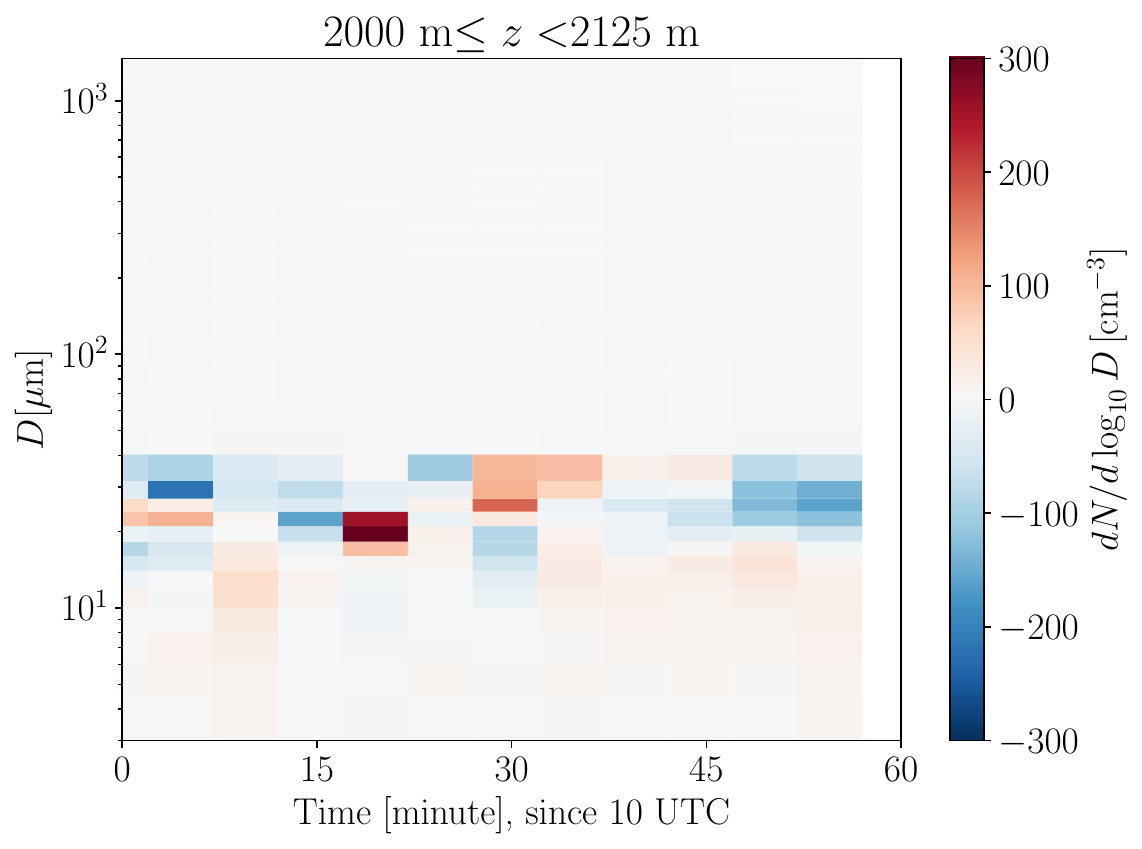}\end{overpic}
\end{center}\caption{Contour plot of \Fig{fig:DSD_comp_5min20210602_SP_dx50m_GCCN}. The contour plot cannot show the tail of DSD clearly as the $dN$ per bin is too small.  
}
\label{fig:dsd_comp_5min_diffC20210602_SP_dx50m_GCCN}
\end{figure*}

\begin{figure*}[t!]\begin{center}
\begin{overpic}[width=0.48\textwidth]{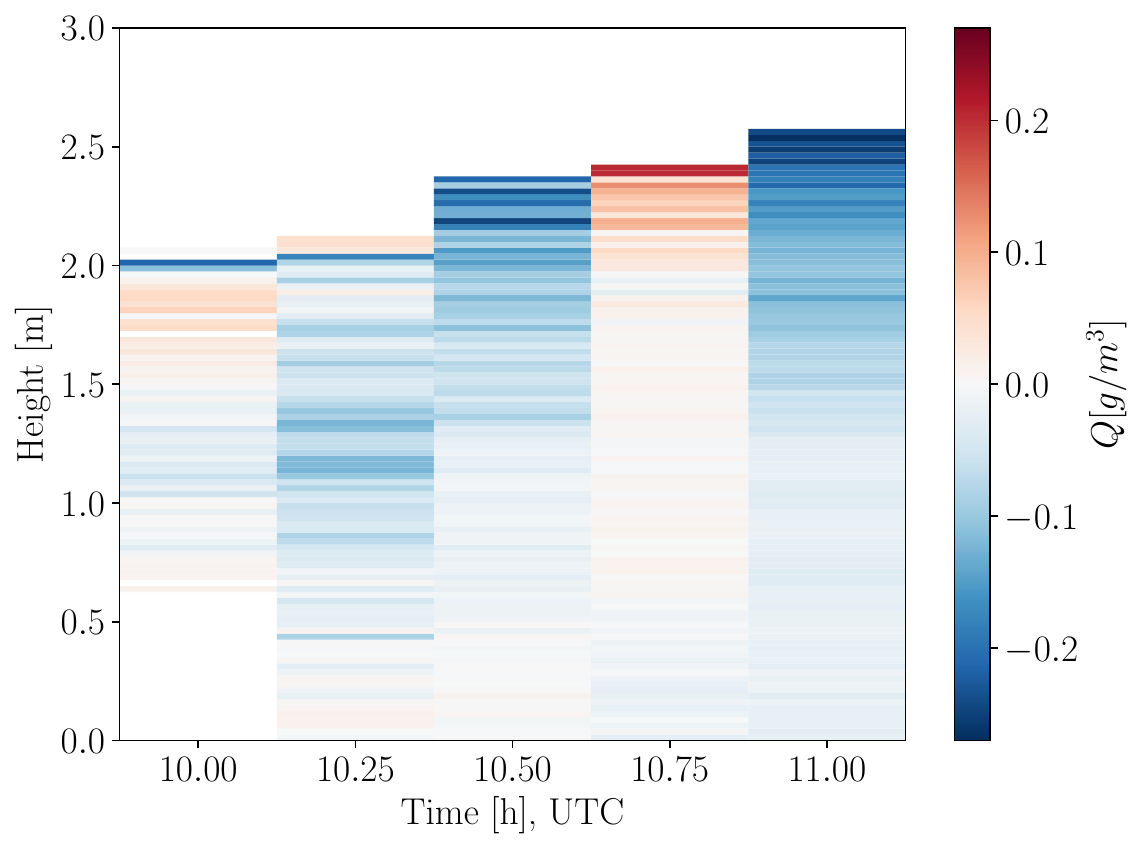}\end{overpic}
\begin{overpic}[width=0.48\textwidth]{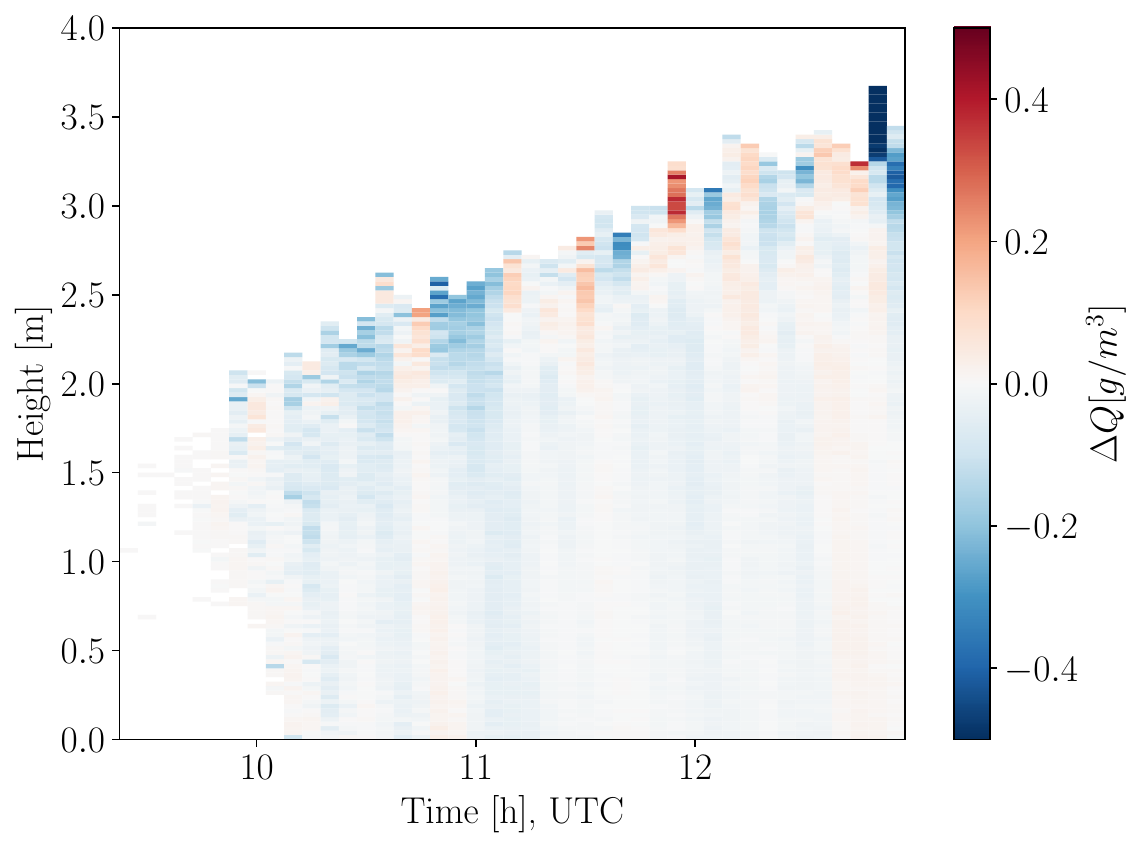}\end{overpic}
\end{center}\cprotect\caption{Height--time difference (SP50-GCCN minus SP50) in water content ($\mathrm{g\,m^{-3}}$) of droplets with $r\ge50\,\mu\mathrm{m}$. The left panel shows 10:00--11:00 UTC, and the right panel shows the full common analysis period. Both positive and negative differences occur.
}
\label{fig:ts_qc_comp_tail}
\end{figure*}

\begin{figure*}[t!]\begin{center}
\begin{overpic}[width=0.48\textwidth]{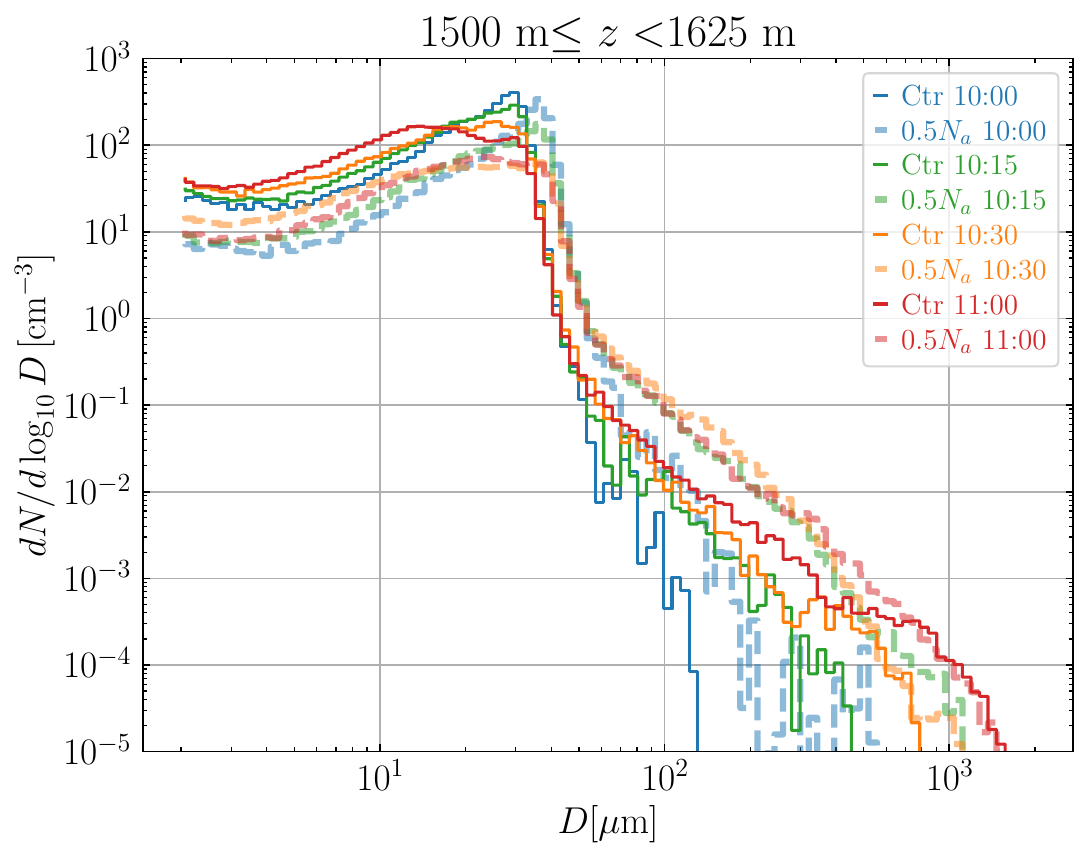}\end{overpic}
\begin{overpic}[width=0.48\textwidth]{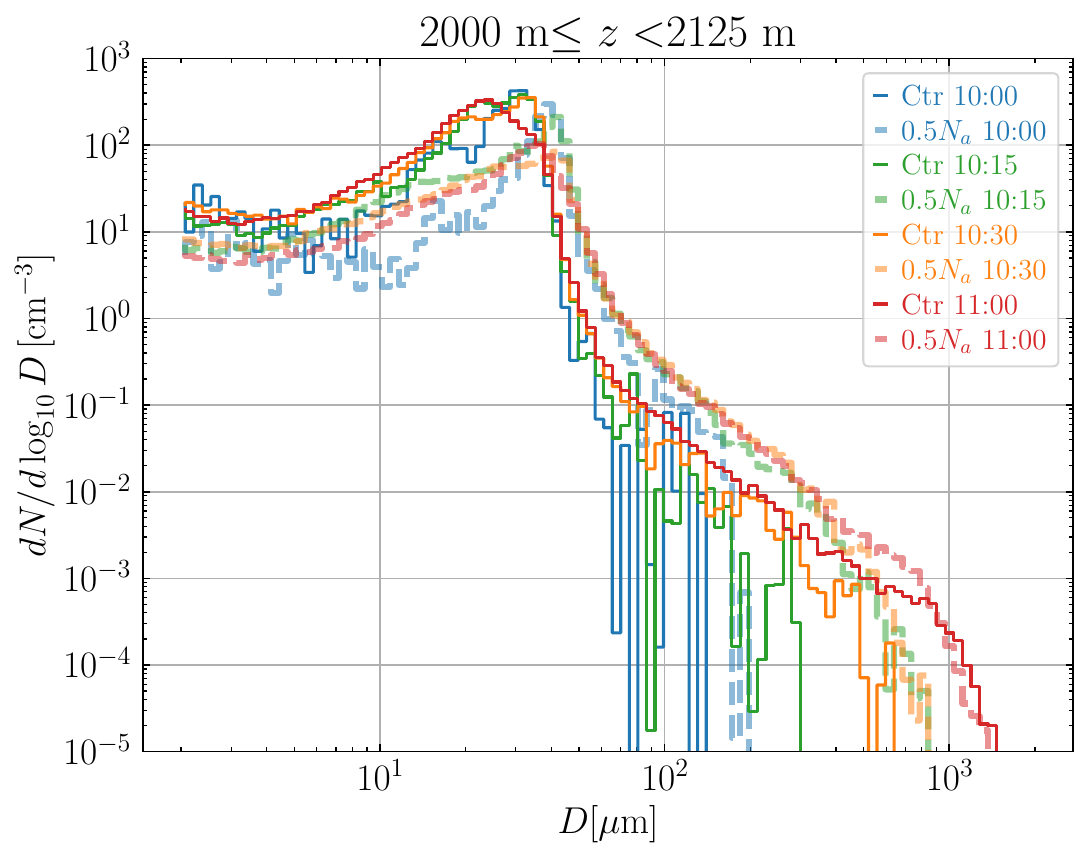}\end{overpic}
%
\end{center}\caption{Effect of $N_a$ on the evolution of DSD: comparison between the Ctr and $\frac{1}{2}N_a$ simulations at different height.
  Same as \Fig{fig:DSD_comp20210602_SP_dx50m_halfNa} but with finer time interval from 10-11 UTC. 
}
\label{fig:DSD_comp_5min20210602_SP_dx50m_halfNa}
\end{figure*}

\begin{figure*}[t!]\begin{center}
\begin{overpic}[width=0.48\textwidth]{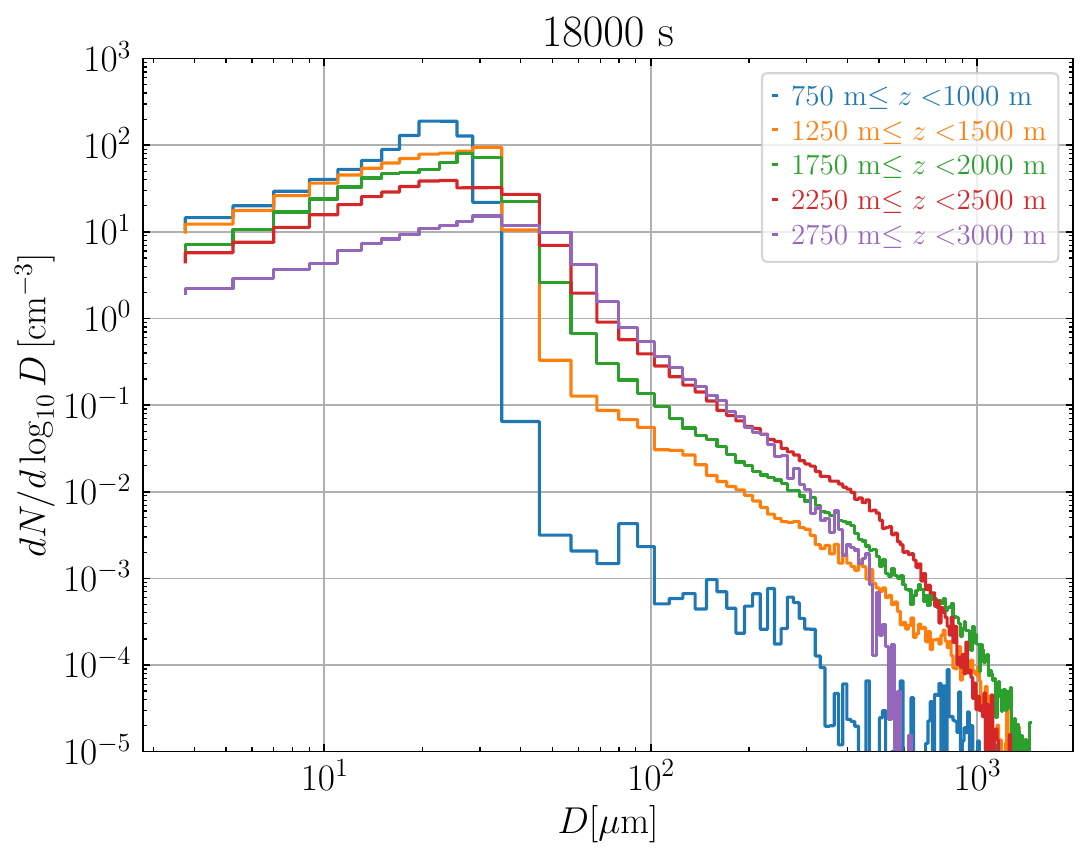}\end{overpic}
\begin{overpic}[width=0.48\textwidth]{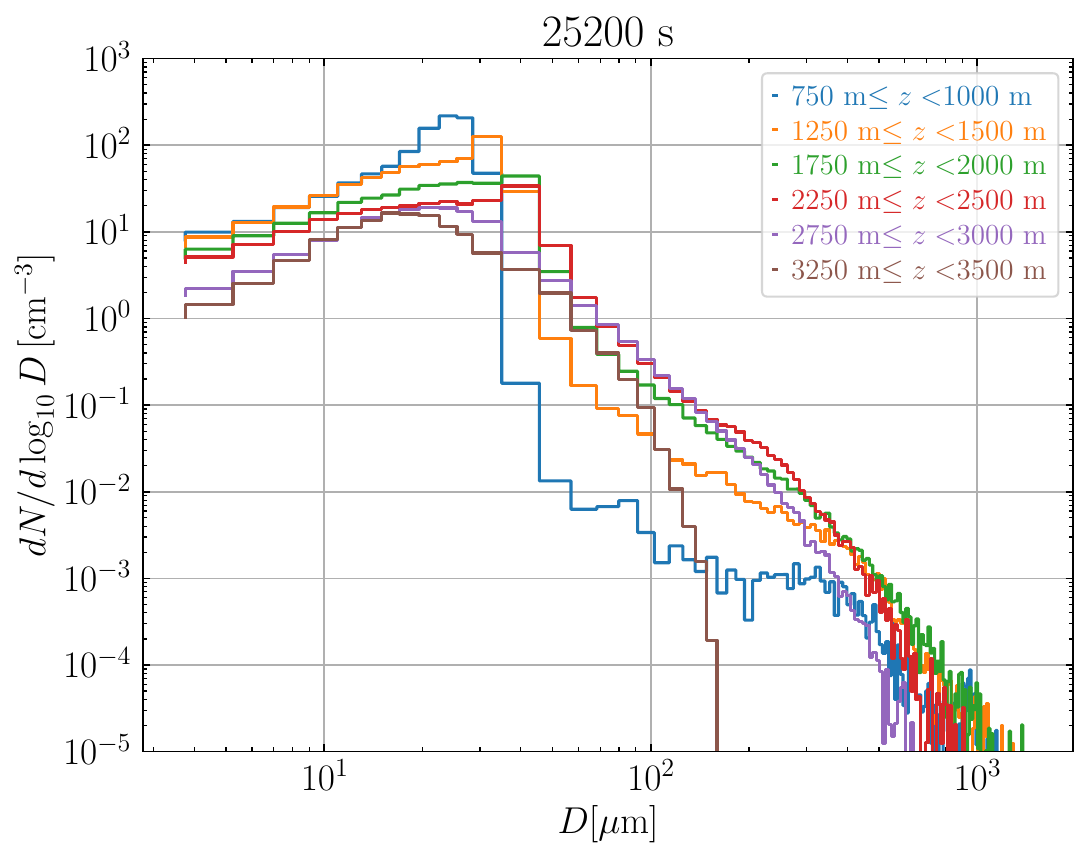}\end{overpic}
\begin{overpic}[width=0.48\textwidth]{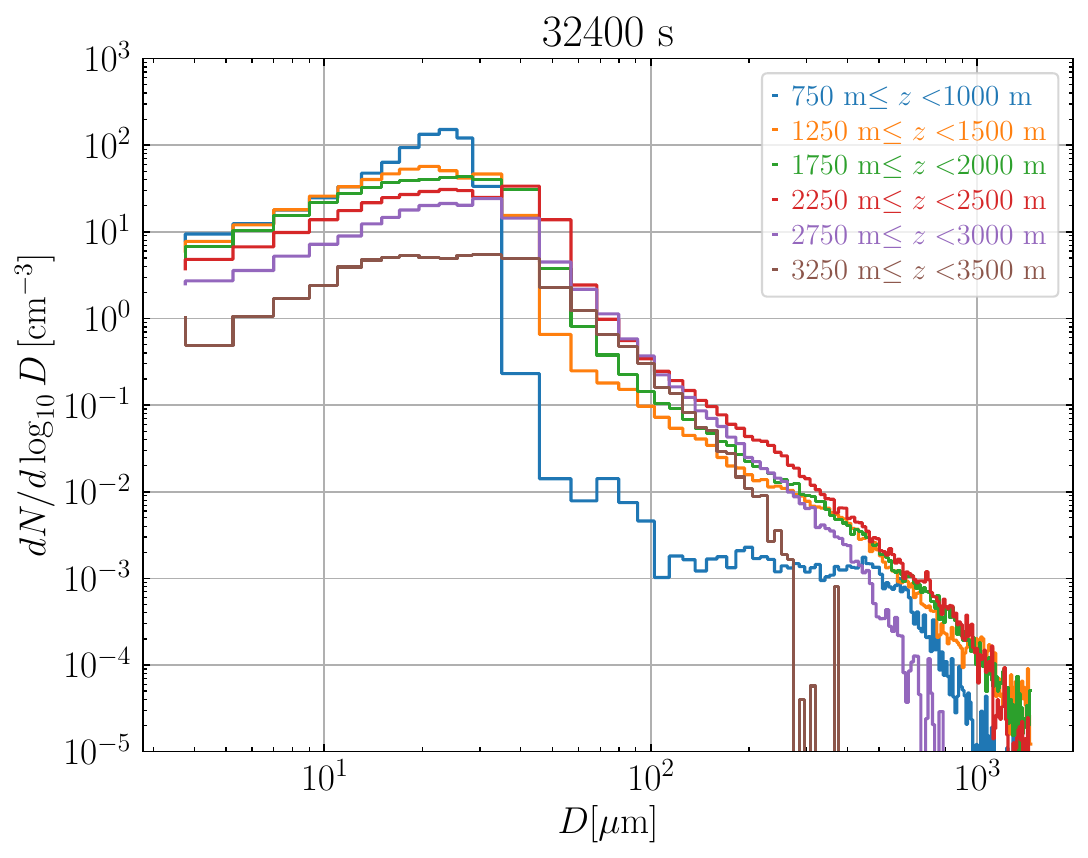}\end{overpic}
\begin{overpic}[width=0.48\textwidth]{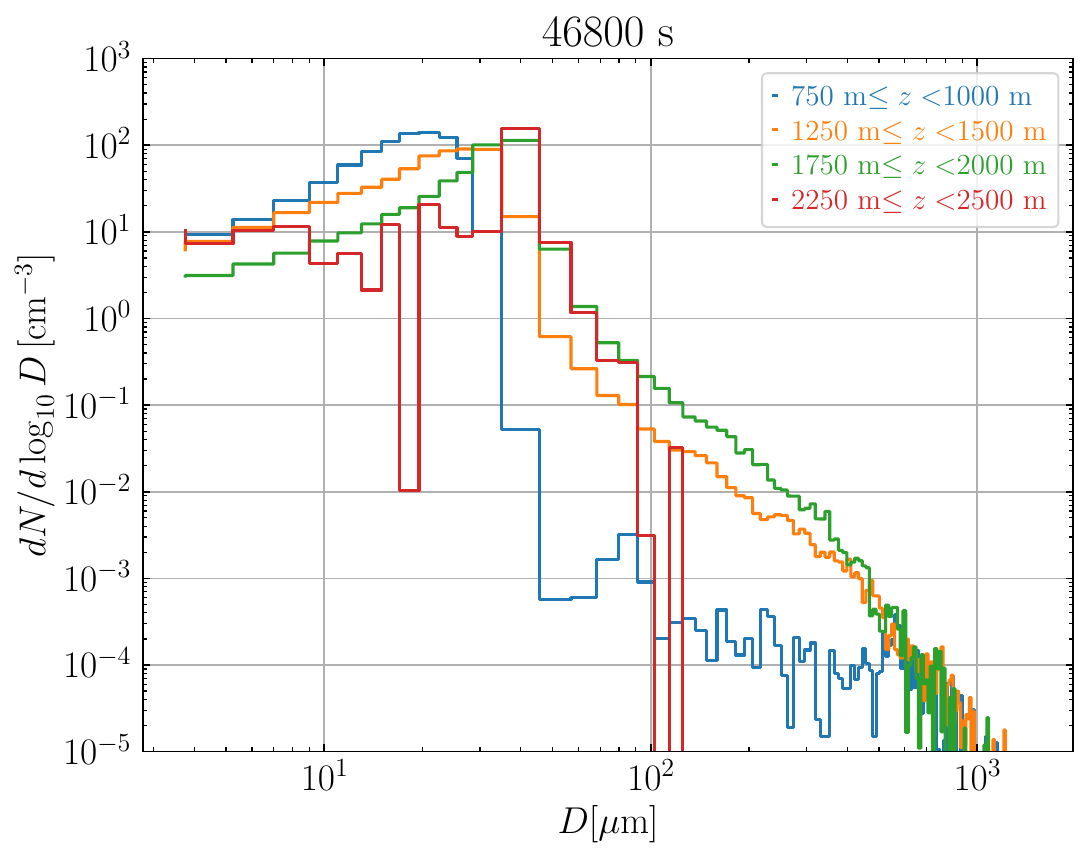}\end{overpic}
\end{center}\caption{Vertical structure of DSD of the $\frac{1}{2}N_a$ simulation in \Tab{tab:runs}.
}
\label{fig:DSD_h_new_46800s20210602_SP_dx50m_halfNa}
\end{figure*}

\begin{figure*}[t!]\begin{center}
\begin{overpic}[width=\textwidth]{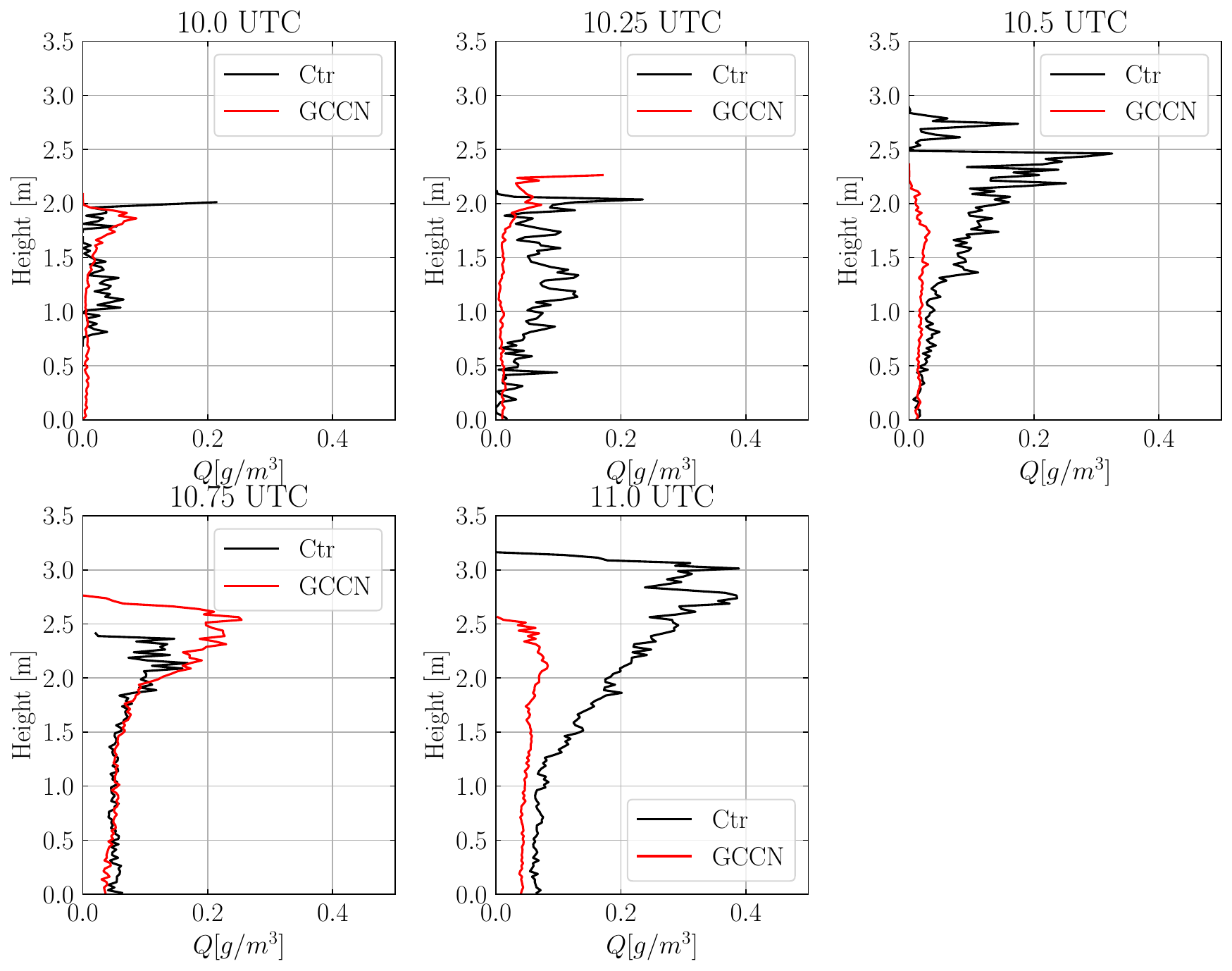}\end{overpic}
\end{center}\cprotect\caption{Domain-mean vertical profiles of water content ($\mathrm{g\,m^{-3}}$) in droplets with $r\ge50\,\mu\mathrm{m}$ for SP50 (black) and SP50-GCCN (red) at 10:00, 10:15, 10:30, 10:45, and 11:00 UTC. The differences vary with height and time.
}
\label{fig:vp_qc_comp_tail}
\end{figure*}

\begin{figure*}[t!]\begin{center}
\begin{overpic}[width=\textwidth]{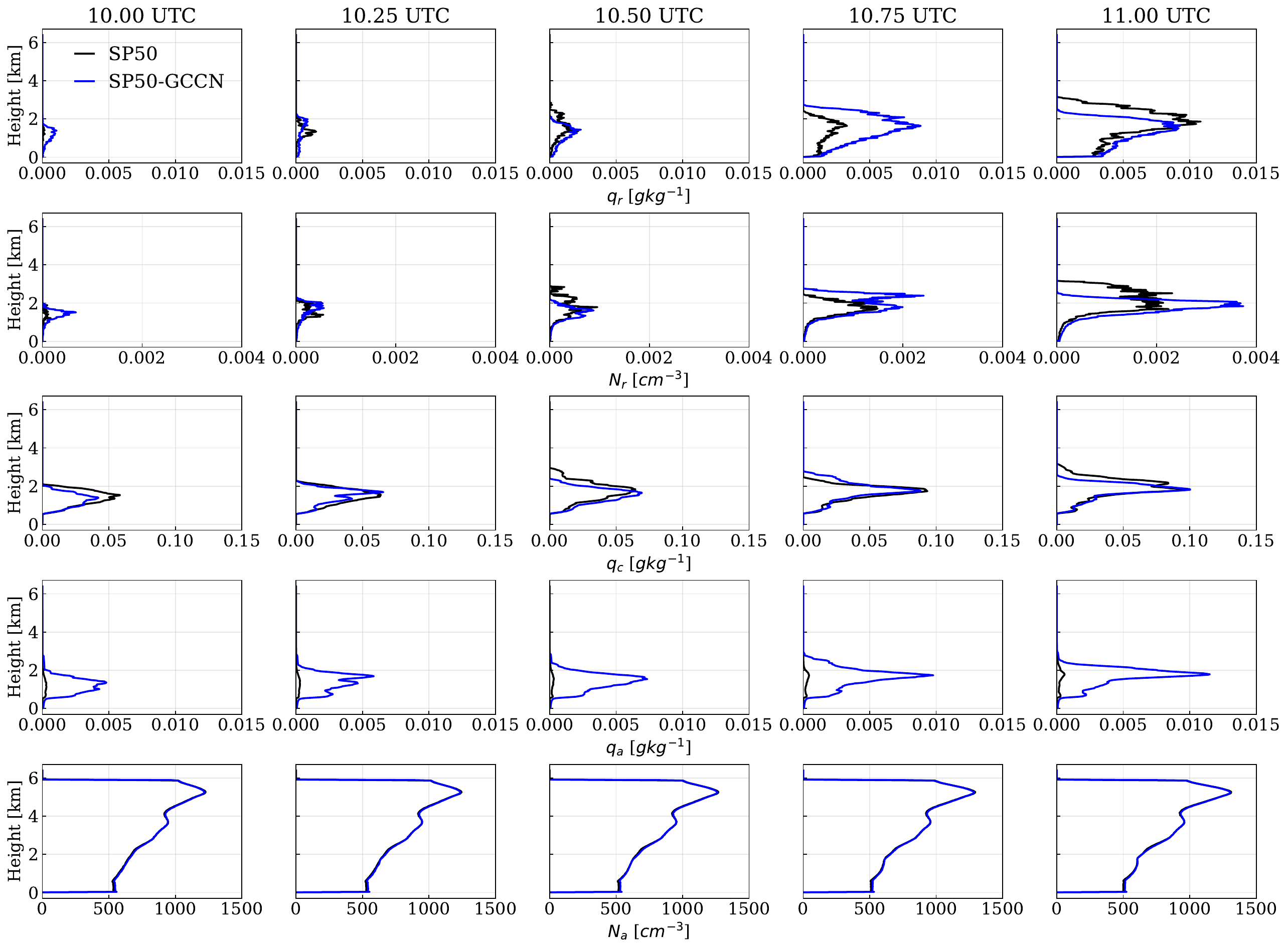}\end{overpic}
\end{center}\cprotect\caption{Domain-mean vertical profiles of rainwater mixing ratio $q_r$ ($\mathrm{g\,kg^{-1}}$) and rain number concentration $N_r$ ($\mathrm{cm^{-3}}$), diagnosed for droplets with $r\ge25\,\mu\mathrm{m}$, at 10:00, 10:15, 10:30, 10:45, and 11:00 UTC. Black denotes SP50 and blue denotes SP50-GCCN. The panels also show $q_c$, $q_a$, and $N_a$ for context.}
\label{fig:vp_compare_qr_gkg_nr}
\end{figure*}

\begin{figure*}[t!]\begin{center}
\includegraphics[width=\textwidth]{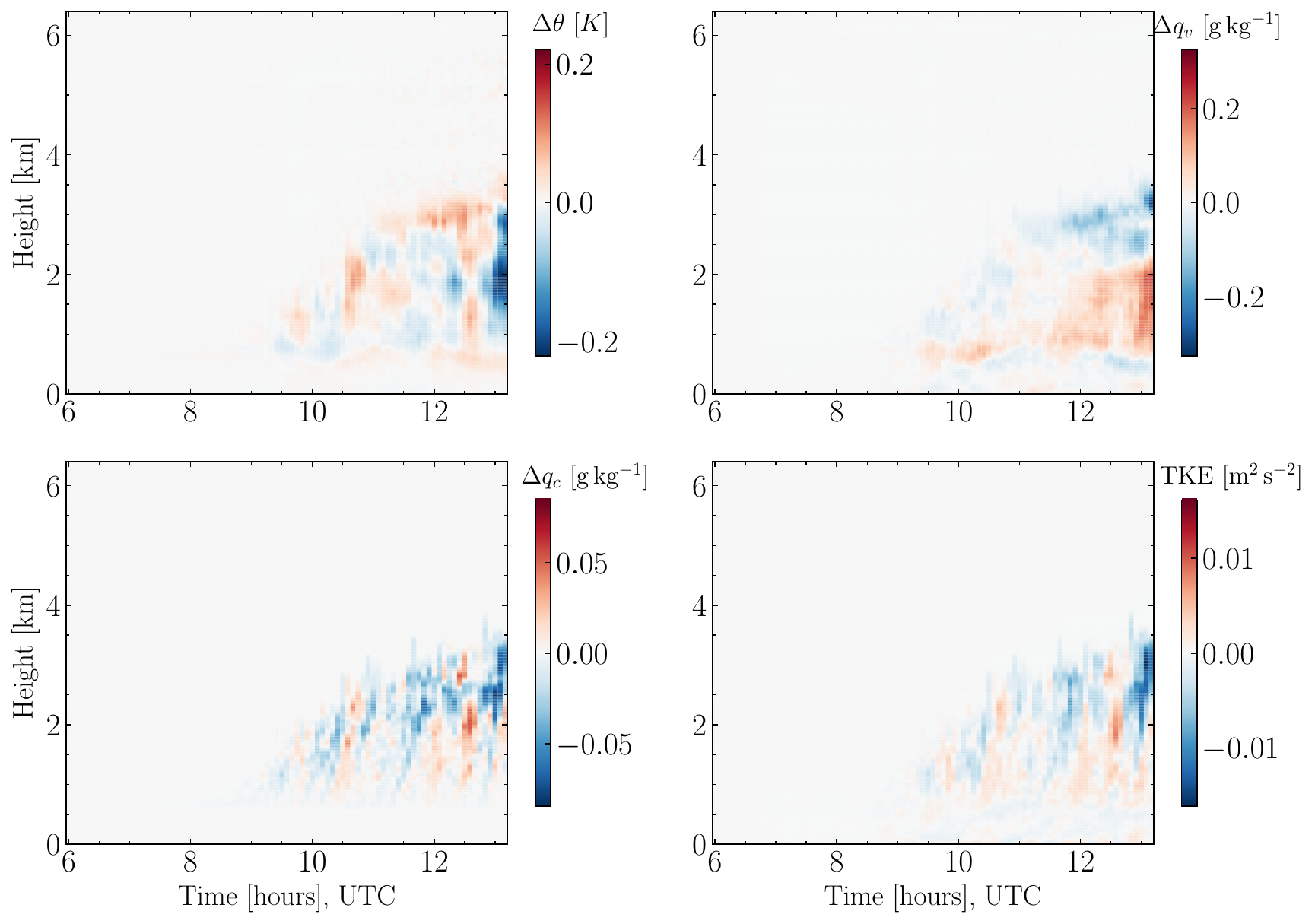}
\end{center}\caption{Evolution of differences of vertical profiles
between simulation GCCN and the Ctr simulations.
}
\label{vp_t_diff_GCCN}
\end{figure*}


\begin{figure*}[h!]\begin{center}
\begin{overpic}[width=0.48\textwidth]{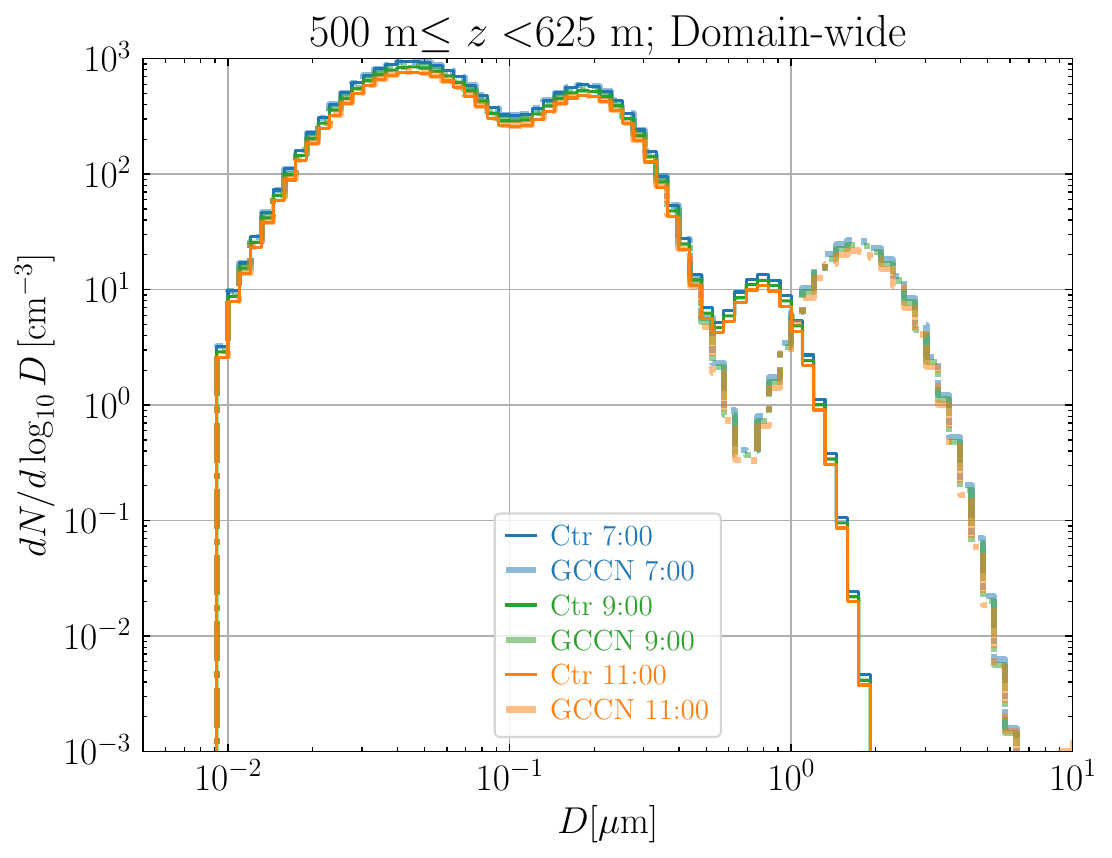}\end{overpic}
\begin{overpic}[width=0.48\textwidth]{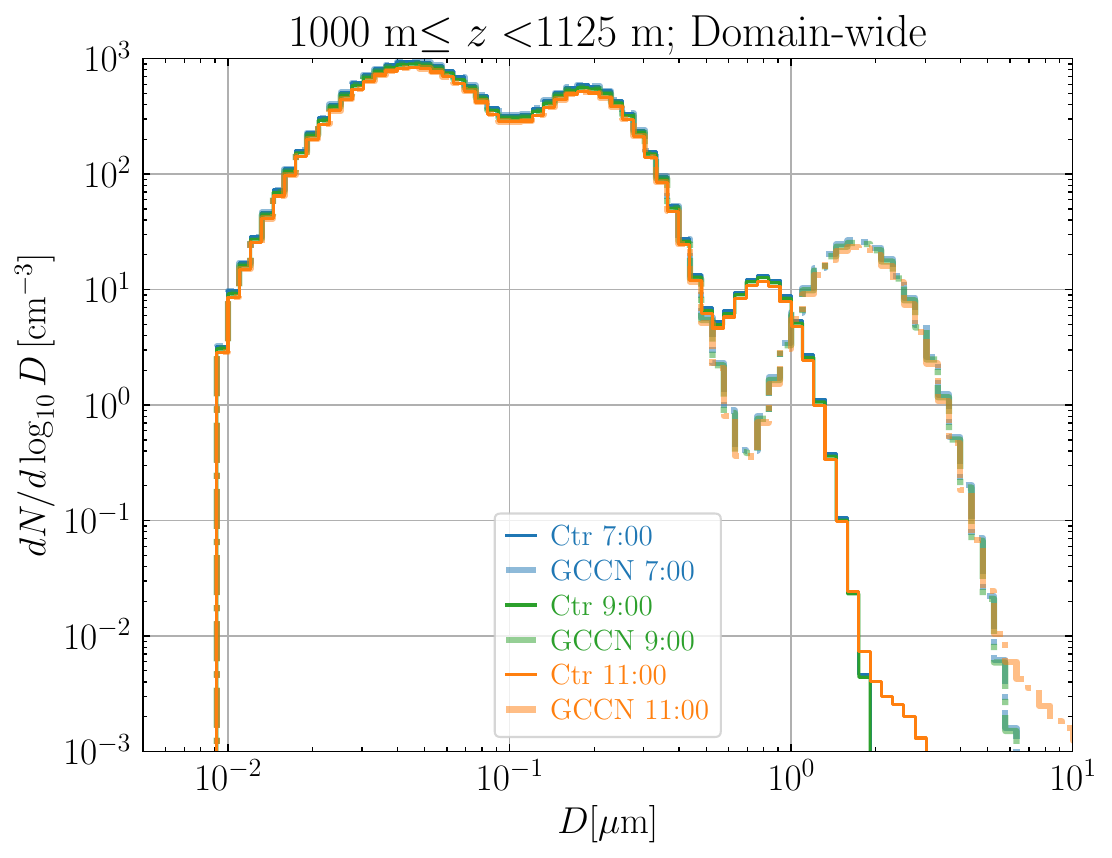}\end{overpic}
\begin{overpic}[width=0.48\textwidth]{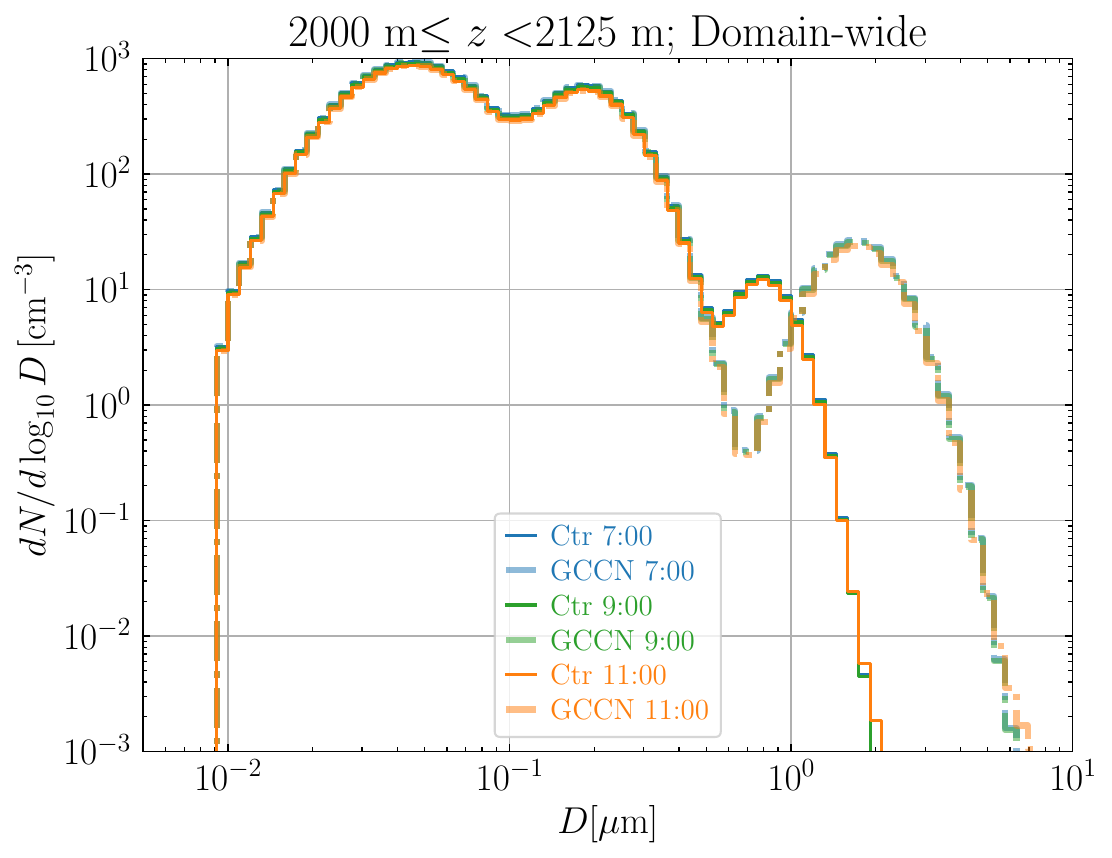}\end{overpic}
\begin{overpic}[width=0.48\textwidth]{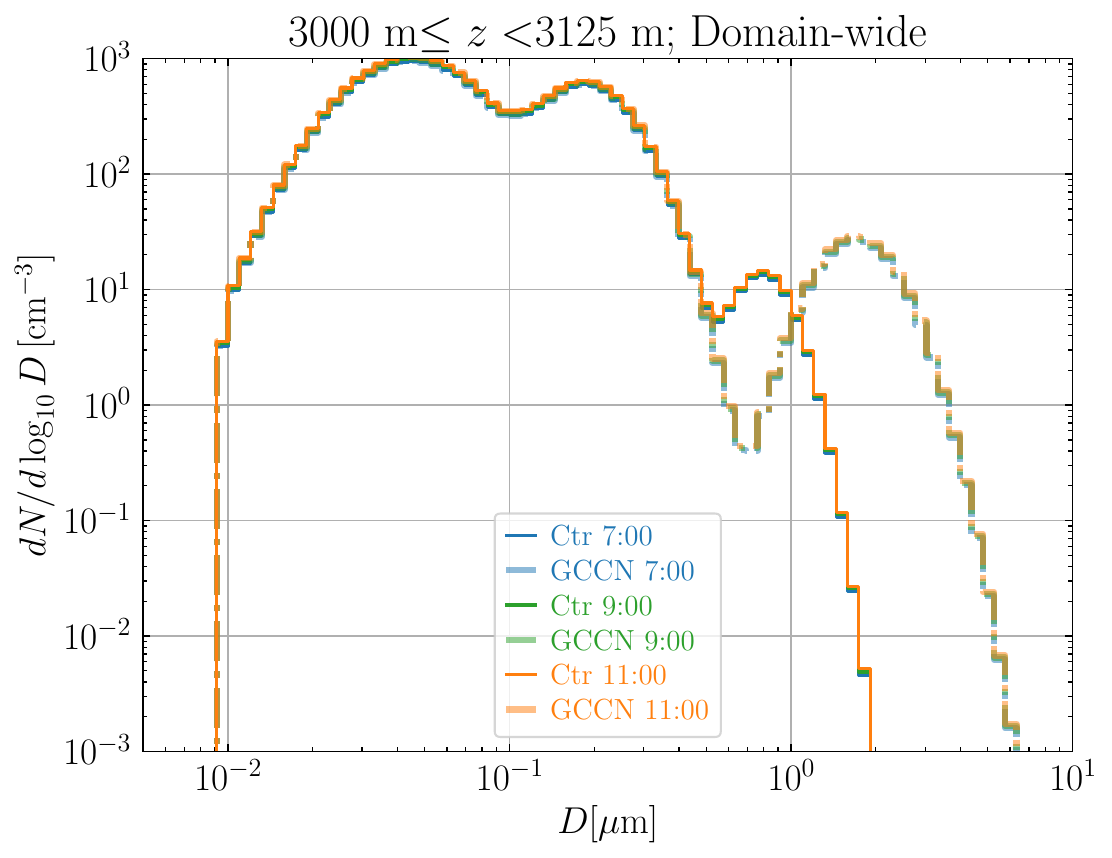}\end{overpic}
\end{center}\caption{Domain-averaged dry aerosol particle size distributions below cloud-top height (CTH) at the plotted times and height ranges. These distributions describe net changes under domain averaging and do not isolate cloudy-core scavenging or aerosol regeneration. Because these are domain averages, they are intended as a bulk constraint on net aerosol depletion and are interpreted together with the interstitial-aerosol metric in the main text rather than as a cloudy-core-only scavenging diagnostic.
}
\label{fig:asd_comp_everywhere_20210602_SP_dx50m_GCCN}
\end{figure*}

\begin{figure*}[h!]\begin{center}
\begin{overpic}[width=0.48\textwidth]{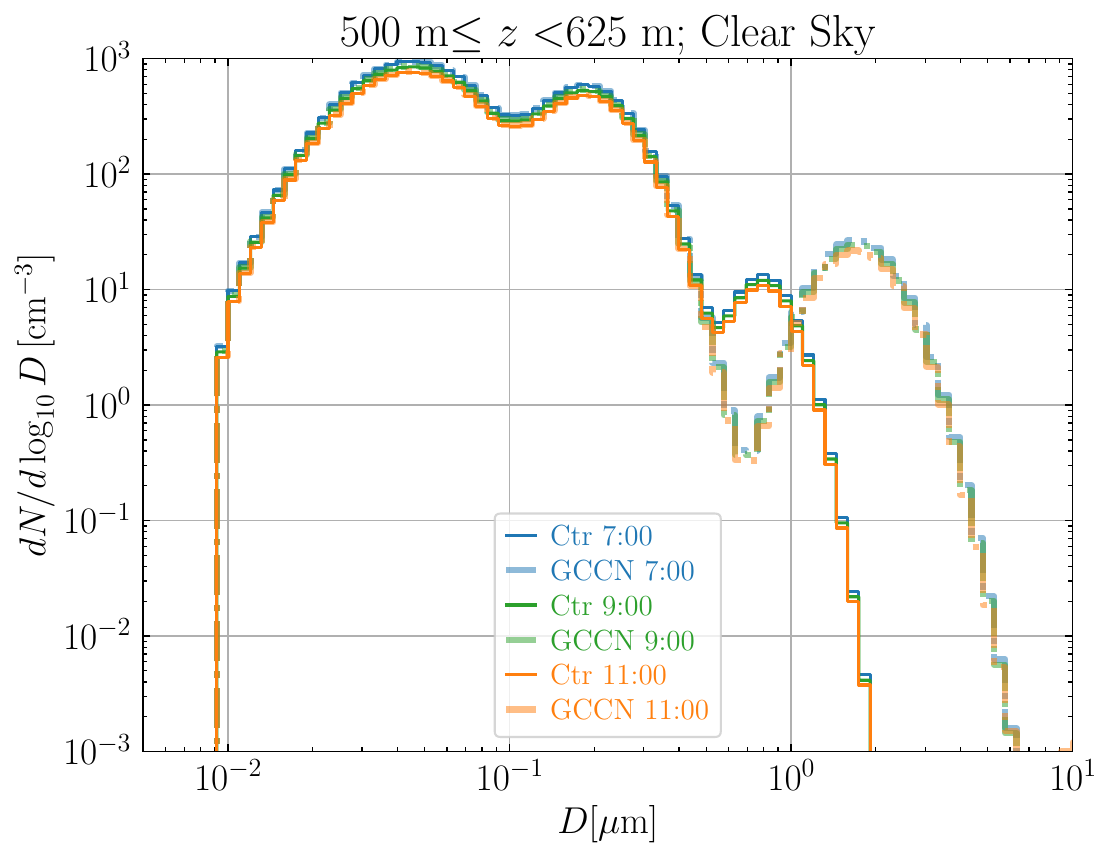}\end{overpic}
\begin{overpic}[width=0.48\textwidth]{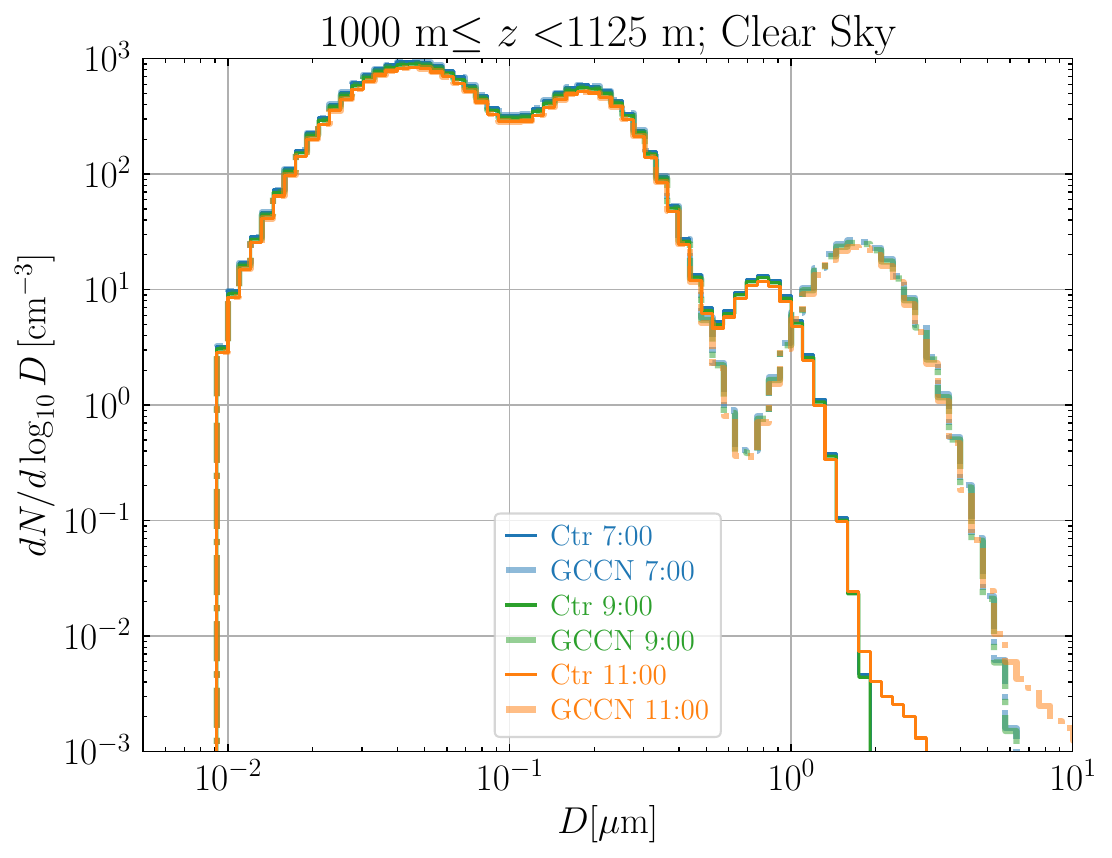}\end{overpic}
\begin{overpic}[width=0.48\textwidth]{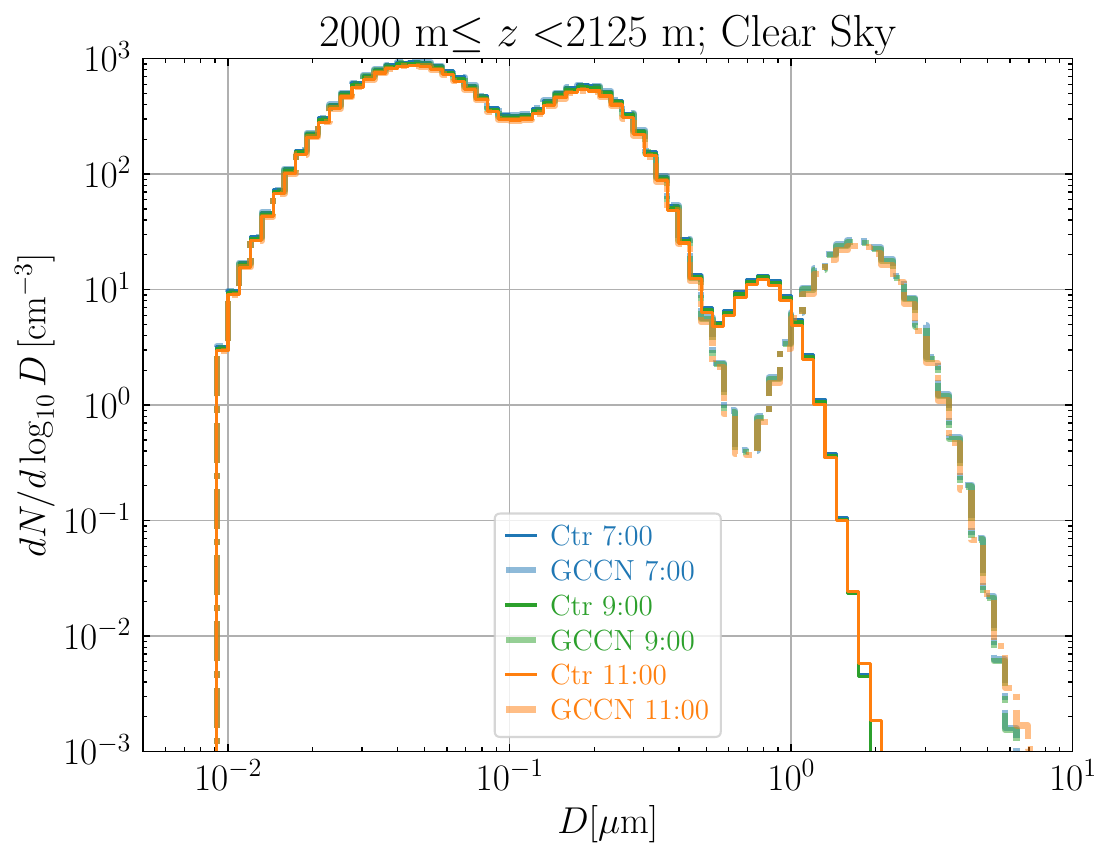}\end{overpic}
\begin{overpic}[width=0.48\textwidth]{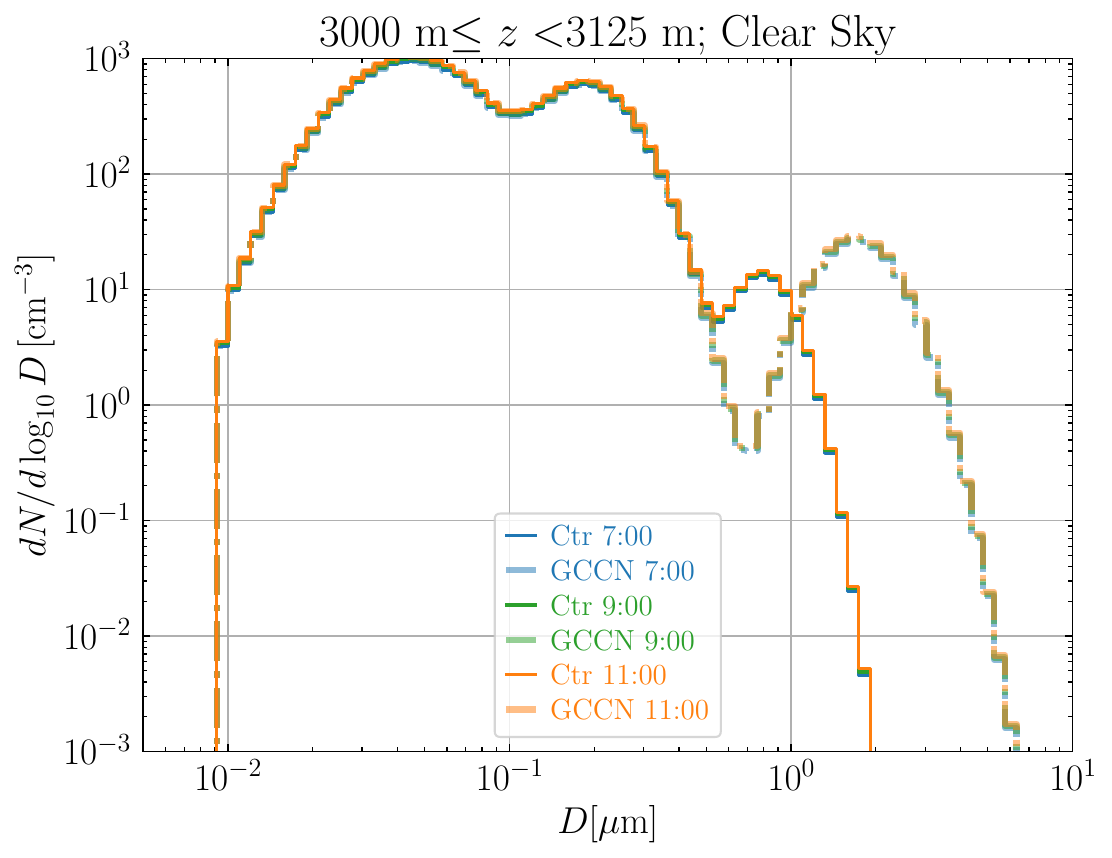}\end{overpic}
\end{center}\caption{Clear-sky-averaged dry aerosol particle size distributions below cloud-top height (CTH) at the plotted times and height ranges. These distributions do not quantify in-cloud collection or regeneration after complete droplet evaporation.
}
\label{fig:asd_comp_clear_sky_20210602_SP_dx50m_GCCN}
\end{figure*}